\documentclass[11pt]{article}
\usepackage{enumitem}
\usepackage{pdfpages}
\usepackage{multirow}
\usepackage{array}
\usepackage{graphicx}
\usepackage{subcaption}
\usepackage{latexsym}
\usepackage{pstricks}
\usepackage{pst-node}
\usepackage{pst-tree}
\usepackage{url}
\usepackage{times}
\usepackage{helvet}
\usepackage{courier}
\usepackage{algorithmic}
\usepackage[ruled,noline,linesnumbered]{algorithm2e}
\usepackage{amsthm}
\usepackage{amssymb,amsmath}
\usepackage{mathrsfs}
\usepackage{mathtools}
\usepackage{comment}
\usepackage{framed}
\usepackage{xspace}
\usepackage{xcolor}
\usepackage[T1]{fontenc}
\theoremstyle{plain} 
\newtheorem{theorem}{Theorem}
\newtheorem{lemma}[theorem]{Lemma}
\newtheorem{corollary}[theorem]{Corollary}
\newtheorem{proposition}[theorem]{Proposition}
\theoremstyle{definition}
\newtheorem{definition}{Definition}
\newtheorem{remark}{Remark}

\DeclareMathOperator{\poly}{poly}

\usepackage[hypertexnames=false,colorlinks=true,citecolor=blue,
  linkcolor=blue,urlcolor=black]{hyperref}
\usepackage{geometry}
\makeatletter
\renewcommand*{\verbatim@font}{\sffamily}
\makeatother

\SetKw{Parallel}{in parallel}
\SetKw{Return}{return}
\SetKwInput{KwRequire}{Requires}
\SetAlgoInsideSkip{smallskip}
\SetAlFnt{\small}
\SetAlCapFnt{\small\bfseries}
\SetAlCapNameFnt{\small\bfseries}
\SetAlgoNlRelativeSize{-1}
\SetAlgoNoLine

\newcounter{algorithm}
\renewcommand{\thealgorithm}{\arabic{algorithm}}

\newcommand{\algcaption}[1]{%
  \refstepcounter{algorithm}%
  \textbf{Algorithm \thealgorithm: #1}\par
  \smallskip
}

\newcommand{\diag}{\operatorname{diag}}
\newcommand{\OPT}{\operatorname{OPT}}
\newcommand{\softO}{\widetilde{O}}
\newcommand{\ones}{\mathbf{1}}

\title{Truly Sublinear Passes for Exact Maximum Weight \\ Bipartite Matching}
\author{
Bojun Liu\thanks{Shanghai Jiao Tong University, liunian23@sjtu.edu.cn.}
\and
S. Cliff Liu\thanks{Shanghai Jiao Tong University, cliffliu@sjtu.edu.cn.}
\and
Shuaibo Yang\thanks{Shanghai Jiao Tong University, ysb0315@sjtu.edu.cn.}
}
\date{}

\begin{document}
\clearpage\maketitle

\begin{abstract}
We study exact maximum weight bipartite matching in the semi-streaming
model. Given a stream of $m$ edges of a bipartite graph with $n$ vertices
and polynomially bounded non-negative integer weights,
we give two algorithms that use $\softO(n)$ space.

\begin{itemize}
    \item A randomized algorithm computes a maximum weight matching
    with high probability in
    $\min\{m^{10/21+o(1)},\,n^{2/3+o(1)}\}$ passes. This improves
    the $\softO(\sqrt{m})$ pass bound of Liu et al.\ by a polynomial
    factor in $m$ and extends the
    $n^{2/3+o(1)}$ pass bound of Hoppenworth et al.\ for maximum cardinality
    bipartite matching to polynomially bounded integer weights.

    \item A deterministic algorithm computes a maximum weight matching
    in $\softO(\sqrt{m})$ passes, matching the pass bound of the
    randomized algorithm of Liu et al.
\end{itemize}

\end{abstract}

\newpage

\tableofcontents

\newpage

\section{Introduction}
\label{sec:introduction}

We study exact maximum weight matching in bipartite graphs whose edges
arrive in adversarial order.
Given a bipartite graph with non-negative integer
edge weights, the goal is to find a set of pairwise vertex-disjoint edges
of maximum total weight. In the classical offline setting, maximum weight
bipartite matching and the closely related minimum cost assignment
problem (finding a minimum cost perfect matching) are foundational
benchmarks of combinatorial optimization. Early combinatorial methods
include the Hungarian algorithm of Kuhn and
Munkres~\cite{Kuhn55,Munkres57}, Hopcroft and Karp's augmenting path
framework for maximum cardinality bipartite matching~\cite{HK73}, and
the cost scaling algorithm of Gabow and Tarjan for assignment with integer weights~\cite{GT89}. Over the past decade, continuous optimization
transformed offline matching algorithms: Cohen et al.\ introduced an
electrical flow interior point method for unit capacity minimum cost
flow and weighted bipartite matching~\cite{CMSV}, and Chen et al.\
achieved almost linear running time for polynomially bounded integer
weights~\cite{CKLPPS22}.

These offline algorithms freely revisit individual edges as needed. In
the semi-streaming model of Feigenbaum et al.~\cite{FKMSZ05}, by
contrast, an algorithm accesses the input graph through sequential
passes over the edge stream. For a graph with $n$ vertices, the model
allows $\softO(n)$ space, commonly called \emph{semi-streaming space}, where
$\softO$ suppresses factors polylogarithmic in $n$.
This space budget suffices to store a
matching even when the graph has $\Theta(n^2)$ edges, and the central
complexity measure is the number of passes over the stream.

\subsection{Prior Work and Background}
\label{subsec:prior-work}

For \emph{approximate} matching, a single pass suffices for a
guarantee within a constant factor. A greedy algorithm gives a
$1/2$-approximation in the unweighted case, and the algorithm of Paz and
Schwartzman returns a matching of weight at least $1/(2+\varepsilon)$
times the optimum in the weighted case~\cite{PS17}. Allowing multiple passes enables
$(1-\varepsilon)$-approximations, beginning with McGregor's
algorithm with a pass bound exponential in $1/\varepsilon$~\cite{McG05} and
subsequent linear programming and primal--dual frameworks of Ahn and
Guha~\cite{AG13,AG18} as well as reductions for weighted matching using unweighted augmentations~\cite{GKMS19}. More recently, auction algorithms achieved
$O(\varepsilon^{-2})$ passes for unweighted bipartite
matching~\cite{ALT21} (with scalable weighted extensions
in~\cite{LKK23}), Assadi gave a simple primal--dual algorithm using
$O(\varepsilon^{-1}\log n)$ passes for general weighted matching~\cite{Assadi25},
and Bernstein et al.\ introduced an efficient weight reduction
framework yielding $O(\varepsilon^{-2})$ passes for weighted bipartite
matching at fixed $\varepsilon$~\cite{BCDLST25}.

Guruswami and Onak~\cite{GO16} showed that computing an \emph{exact}
maximum cardinality matching in a bipartite graph using $\softO(n)$ space
requires a superconstant number of passes. The known upper bounds on the number of passes differ
between unweighted and weighted graphs. For exact
maximum cardinality bipartite matching, a folklore algorithm based on Hopcroft--Karp uses $O(n\log n)$ passes; Assadi, Jambulapati, Jin, Sidford,
and Tian broke the barrier of linearly many passes with a randomized algorithm using
$n^{3/4+o(1)}$ passes~\cite{AJJST}, and Hoppenworth, Li,
Mahabadi, and Tarnawski subsequently improved this bound to
$n^{2/3+o(1)}$ passes by combining the augmenting-path framework
of~\cite{Liu,AJJST} with their $n^{1/3+o(1)}$-pass algorithm for
single-source reachability in directed graphs~\cite[Corollary~3]{HLM}.

For exact maximum weight bipartite
matching with polynomially bounded integer weights, Liu, Song, Zhang,
Zhang, and Zhou gave a randomized algorithm using $\softO(\sqrt{m})$
passes and $\softO(n)$ space, where $m$ is the number of
edges~\cite{Liu}. Their algorithm follows the dual central path using
$O(n)$ vertex variables, solves each Newton step via a streaming
symmetric diagonally dominant (SDD) solver, and recovers the optimal
matching via an isolation lemma that uses little space. Following~\cite{Liu},
van den Brand, Song, and Weng obtained an algorithm using $\softO(\sqrt{n})$ passes
for minimum cost flow with polynomially bounded integral data
and inverse-polynomial accuracy, though at the cost of
$\softO(n^{3/2})$ space---exceeding the semi-streaming
budget~\cite{BSW26}.

When $m = \Theta(n^2)$, the bound of Liu et al.~\cite{Liu} degrades to
$\softO(n)$ passes for weighted matching, whereas exact
maximum cardinality matching admits $n^{2/3+o(1)}$ passes~\cite{HLM}.
Moreover, the algorithm of~\cite{Liu} relies on randomization both for
random weight isolation and for its streaming linear solver. This
raises two questions about exact maximum weight bipartite matching in
the semi-streaming model. First, with randomization, can we break the $\sqrt{m}$ pass barrier by
a polynomial factor and extend the $n^{2/3+o(1)}$ pass bound to
polynomially bounded integer weights? Second, can a \emph{deterministic}
algorithm match the $\softO(\sqrt{m})$ pass bound of Liu et al.?

\subsection{Main Contribution}
\label{subsec:main-contribution}

Let $G = (L,R,E,w)$ be a simple weighted bipartite graph with $n$ vertices and
$m$ edges. We assume that the edge weights $w_e$ are polynomially bounded
non-negative integers. Write $W = \max\{w_e : e \in E\}$,
so $W = n^{O(1)}$.
Let $\OPT$ denote the maximum total weight of a matching. In the semi-streaming model, the algorithm may make multiple passes over the edge stream. Each pass reads every weighted edge of $G$ exactly once.
The edges arrive in adversarial order, which may vary from pass to pass. Space bounds are measured in bits unless explicitly stated in words. They include the output, which identifies matching edges by their endpoints. Local computation is unrestricted subject to the space bound.

\begin{theorem}[Randomized exact matching]\label{thm:fast}
Given a weighted bipartite graph $G$ with $n$ vertices, $m$ edges, and
polynomially bounded non-negative integer edge weights, there is a randomized
streaming algorithm that computes an exact maximum weight matching of
$G$ in $\min\{m^{10/21 + o(1)},\,n^{2/3 + o(1)}\}$ passes and
$\softO(n)$ space, with high probability. 
\end{theorem}

The randomized algorithm of Theorem~\ref{thm:fast}
first reduces maximum weight bipartite matching to minimum cost assignment
and then selects a branch for solving the assignment instance based on the
number of edges in the input graph. When $m\le n$, the graph fits in memory and one pass suffices;
for $n<m\le n^{7/5}$, the sparse branch uses $m^{10/21+o(1)}$ passes,
while for $m>n^{7/5}$, the dense branch uses $n^{2/3+o(1)}$ passes.

\begin{theorem}[Deterministic exact matching]\label{thm:det}
Given a weighted bipartite graph $G$ with $n$ vertices, $m$ edges, and
polynomially bounded non-negative integer edge weights, there is a deterministic
streaming algorithm that computes an exact maximum weight matching of
$G$ in $\softO(\sqrt m)$ passes and $\softO(n)$ space.
\end{theorem}

\section{Technique Overview}
\label{subsec:technique-overview}

In the semi-streaming model, storing even an integral matching takes
$\Theta(n)$ space, whereas standard interior point methods (IPMs)
maintain an explicit fractional matching or flow in $\Omega(m)$
space---prohibitive when $m \gg n$.

A unifying design principle throughout this paper is to \emph{never
store edge variables explicitly}. Every numerical stage stores only
$O(n)$ vertex variables, together
with at most a sublinear dictionary of modified edge weights in the
sparse branch. Whenever a pass streams an edge $e = uv$, the stored
variables at its endpoints immediately reconstruct its edge fraction on
the fly.

Our two main theorems exploit such implicit fractional solutions through
two complementary algorithmic paradigms:
\begin{itemize}[leftmargin=1.5em,nosep]
\item \emph{Hybrid IPM plus shortest path repair (Theorem~\ref{thm:fast}):} Stop the
numerical stage early once only a sublinear number of discrete defects
remain, and fix them one by one via the streaming directed single source
shortest paths (SSSP) algorithm of Hoppenworth et al.~\cite{HLM}
($n^{1/3+o(1)}$ passes per search). Crucially, the partial solution must
come with vertex potentials certifying optimality for its current
degrees so completions achieve maximum weight.
\item \emph{Pure IPM to exactness (Theorem~\ref{thm:det}):} Follow the dual central path all the way to
high accuracy so that the implicit fractional matching has weight
strictly above $\OPT - 1$, and then extract an exact optimal integral
matching in a single final scan.
\end{itemize}

\S~\ref{ov:randomized} outlines the randomized algorithm and
\S~\ref{ov:deterministic} the deterministic one; full proofs appear
in \S\S~\ref{sec:random}--\ref{sec:det} and
Appendices~\ref{sec:linear}--\ref{app:rounding}, with finite precision
details in Appendix~\ref{app:precision}.

\subsection{The Randomized Algorithm}
\label{ov:randomized}

\S~\ref{ov:augmentation} reduces maximum weight bipartite matching
to minimum cost assignment and describes shortest path augmentation in
the residual graph. To keep the number of SSSP calls small, we branch by
edge density: for $m > n^{7/5}$, the dense branch
(\S~\ref{ov:dense}) leaves only $O(n/K)$ vertices unmatched per
side at each cost scale ($K = \lceil n^{2/3}\rceil$); for
$n < m \le n^{7/5}$, the sparse branch (\S~\ref{ov:sparse}) rounds
a fractional flow to an integral flow with only $\softO(m^{1/7})$ units
of demand imbalance. Both branches also supply feasible residual potentials, allowing SSSP to
repair the remaining defects. When $m \le n$, the input fits in memory
in one pass.

\subsubsection{Assignment Reduction and Shortest Path Augmentation}
\label{ov:augmentation}

Augmenting directly in maximum weight matching increases matching size
by $1$ but can \emph{decrease} total weight. Reducing to the
\emph{assignment problem} (minimum cost perfect matching)~\cite{GT89}
fixes the target size so every augmentation makes unambiguous progress.

\paragraph{Gabow's reduction using two copies.}
Following Gabow~\cite{Gabow85}, we create a copy $v'$ of every vertex $v$
on the opposite side, forming an $n \times n$ bipartite graph. We add a
\emph{private edge} $vv'$ of cost $W$ for every vertex $v$, and for each input edge $uv$ we
emit the \emph{original edge} $uv$ of cost $W - w_{uv}$ and the
\emph{copy edge} $v'u'$ of cost $W$. Every perfect matching uses exactly
$n$ edges and has cost $nW - \sum_{e\in M_{\rm orig}} w_e$, where its
original edges $M_{\rm orig}$ form a matching of $G$; conversely, any
matching of $G$
extends to a perfect matching of the same cost using copy and private
edges. Minimizing assignment cost is therefore equivalent to maximizing
original weight, and one pass over $G$ streams the assignment graph on
the fly.

\paragraph{Residual optimality and shortest path augmentation.}
Orient all assignment edges from left to right with unit capacity, and
let $B$ be the vertex--arc incidence matrix, so $(Bh)_v$ is the net
outflow (\emph{divergence}) of a flow $h$ at $v$. A perfect matching is
an integral flow $h \in \{0,1\}^E$ with target divergence $\sigma$ ($+1$
on the left, $-1$ on the right). Its \emph{residual graph} replaces
edges with $h_e = 0$ by forward arcs $u \to v$ of cost $c_e$ and
edges with $h_e = 1$ by reverse arcs $v \to u$ of cost $-c_e$.

Both randomized branches rely on one optimality certificate: if vertex
potentials $\pi$ make the \emph{reduced cost}
$l_{ij} = \kappa_{ij} + \pi_i - \pi_j$ of every residual arc $i \to j$
of cost $\kappa_{ij}$ non-negative, then every residual
cycle has non-negative total cost, certifying that $h$ has \emph{minimum
cost among all flows with its current divergences $Bh$}. Running one
directed shortest path search on the non-negative lengths $l_{ij}$ from
vertices needing more outflow to vertices needing less, updating
potentials by shortest path distances, and pushing one unit along the
shortest path repairs one unit of demand discrepancy while preserving
potential feasibility~\cite{AMO93}. By~\cite{HLM}, each search takes
$n^{1/3+o(1)}$ passes and $\softO(n)$ space. Starting from scratch would require $n^{4/3+o(1)}$ passes; our
dense and sparse branches construct certified starting states needing far
fewer.

\subsubsection{Cost Scaling for Dense Graphs}
\label{ov:dense}

On dense graphs, $\sqrt{m}$ passes degrade to $\softO(n)$; here we seek
a bound depending only on $n$.

\paragraph{Outer framework: Gabow--Tarjan bit scaling and the parameter $K$.}
Following Gabow and Tarjan~\cite{GT89}, we first multiply all integer
assignment costs by a factor strictly larger than $n$, and process their
$O(\log n)$ binary bits from most to least significant. After each bit,
we maintain a \emph{scale invariant} for the current prefix costs
$c_{uv}$: a perfect matching $M_0$ and integer vertex prices $P$ with
$P_u + P_v \le c_{uv}$ everywhere and slack $c_{uv} - P_u - P_v \in \{0,1\}$
on every edge of $M_0$. After the final bit, summing these $\{0,1\}$
slacks over $M_0$ shows its cost exceeds the optimum by at most $n$; since
all scaled costs are multiples of a factor larger than $n$, $M_0$ must
be strictly optimal.

When the next bit $b_{uv} \in \{0,1\}$ arrives, the prefix cost becomes
$2c_{uv} + b_{uv}$. Subtracting $2(P_u + P_v)$ shifts every perfect
matching by the same constant and yields non-negative \emph{adjusted
costs} $C_{uv} = 2(c_{uv} - P_u - P_v) + b_{uv} \ge 0$, which are at
most $3$ on every edge of $M_0$. Fixing a tradeoff parameter
$K \in [1, n]$, we define auxiliary matching weights $z_e = K - C_e$ on
the edges $E_+ = \{e : z_e \ge 0\}$ of non-negative weight. Restricting
$M_0$ to $E_+$ earns weight at least $Kn - 3n$; conversely, since every
edge in $E_+$ has weight at most $K$, \emph{any} matching earning
$Kn - O(n)$ must contain at least $n - O(n/K)$ edges. Thus, if at each
bit we find a partial matching $M$ of size $n - O(n/K)$ together with
feasible integer duals giving every edge of $M$ slack $0$ or $1$,
discounting $M$'s edges by their $\{0,1\}$ slacks makes every edge of
$M$ \emph{tight} (zero slack, so its reverse residual arc has zero
reduced cost), and at most $O(n/K)$ shortest path augmentations complete
$M$ and restore the scale invariant.

\paragraph{Why we switch to an exponentially decaying barrier.}
At each bit we solve the matching \emph{dual} for weights $z_e$---minimizing
$\sum_v \widehat x_v$ over non-negative vertex prices $\widehat x_v$ with
edge slacks $s_e = \widehat x_u + \widehat x_v - z_e \ge 0$---because
its vertex prices naturally supply the dual potential update for the
next bit. To convert real duals $\widehat x$ into feasible \emph{integer}
duals, we round left coordinates down ($q_u = \lfloor \widehat x_u \rfloor$)
and right coordinates up ($q_v = \lceil \widehat x_v \rceil$). This
changes $\widehat x_u + \widehat x_v$ by strictly less than $1$ in
either direction, so integrality preserves feasibility across the entire
assignment graph. However, an edge is guaranteed to end up with integer
slack in $\{0,1\}$ only if its pre-rounding slack satisfies
$s_e < 1/4$; we must therefore discard every edge with $s_e \ge 1/4$
before extracting $M$.

Under the standard logarithmic barrier $-\log s$, the induced edge
fractions $1/s_e$ decay only polynomially with slack, so discarding all
edges with $s_e \ge 1/4$ could lose significant matching mass. We
instead minimize the matching dual with an \emph{exponentially decaying
barrier} of narrow width $\tau = \Theta(1/\log n)$:
\[
 F(\widehat x) = \sum_{v\in V} \widehat x_v
                 + \sum_{v\in V} \phi_\tau(\widehat x_v)
                 + \sum_{e\in E_+} \phi_\tau(s_e),
 \qquad
 \phi_\tau(s) = -\tau\log(1 - e^{-s/\tau}),
\]
whose negative derivative is
$f(s) = -\phi_\tau'(s) = (e^{s/\tau} - 1)^{-1}$. At an approximate
minimizer $\widehat x$ with gradient error $\eta_c$, setting
$y_e = f(s_e)$ makes every edge with $s_e \ge 1/4$ contribute at most
$1/\poly(n)$, so discarding all such edges loses almost zero mass.
Scaling the surviving fractions by $1/(1+\eta_c)$ restores vertex
feasibility, and the deterministic one-pass \emph{forest compression}
routine of Assadi et al.~\cite[Proposition~4.2]{AJJST} with unit rewards
cancels fractional even cycles on the fly to leave a forest of at most
$2n - 1$ edges preserving the total fractional size.\footnote{Assadi et
al.\ implement forest compression via dynamic trees~\cite{ST83}, tracing
cycle cancellation to earlier flow
algorithms~\cite{GoldbergTarjan89,FO00} and~\cite{KP15}.}
Tree dynamic programming then recovers an integral matching $M$ of size
$n - O(n/K)$ supported on $s_e < 1/4$, whose rounded duals have slacks
in $\{0,1\}$.

\paragraph{How the dense IPM works: Newton steps with box constraints.}
Why can we minimize $F(\widehat x)$ in $\softO(K)$ passes, independent
of $m$? First consider where the $\sqrt{m}$ factor arises in standard
logarithmic-barrier path following~\cite{Liu}: at an exact center $x$
for parameter $t$, increasing $t$ to $(1+\rho)t$ shifts the gradient by
$-\rho\nabla\Phi(x)$, whose local Hessian norm is bounded by
$\rho\sqrt{q}$ for a logarithmic barrier $\Phi$ with $q = O(m)$
constraints. Keeping the resulting Newton step inside the region of
local Hessian stability therefore caps $\rho$ at $O(1/\sqrt{m})$,
forcing $\softO(\sqrt{m})$ passes to traverse the central path.

Here, instead of following a central path, we minimize the fixed
convex objective $F$ using the \emph{box-constrained Newton framework}
of Cohen, M\k{a}dry, Tsipras, and Vladu~\cite{CMTV}. At the unique
minimizer $\widehat x^*$, stationarity forces the vertex and incident
edge fractions $f(s)$ at each vertex to sum to $1$, which implies both a uniform slack floor
$a = \Theta(\tau)$ and a coordinate bound $\widehat x_v^* < K + 1$.
Hence both the current iterate and $\widehat x^*$ lie inside a box
$[0, O(K)]^{2n}$ of $\ell_\infty$ width $O(K)$.

By Taylor's theorem, with $g = \nabla F(\widehat x)$, moving from
$\widehat x$ by a displacement $d$ changes the objective by
$F(\widehat x + d) - F(\widehat x) = g^\top d + \frac{1}{2} d^\top \nabla^2 F(\xi) d$
for some point $\xi$ on the segment between $\widehat x$ and
$\widehat x + d$. Because every slack starts at least $a = \Theta(\tau)$,
restricting $d$ to the $\ell_\infty$ trust cube $\|d\|_\infty \le r := \Theta(\tau)$
shifts every slack by at most $2r$, changing the second derivative
$\phi_\tau''(s)$ of the exponential barrier by only a constant factor.
Thus $\nabla^2 F(\xi)$ stays within a constant factor of
$H = \nabla^2 F(\widehat x)$ across the trust cube. As in
\S~\ref{ov:deterministic}, one deterministic pass builds a
constant-factor sparse approximation $\widetilde H \approx H$ in memory;
combining both approximations sandwiches $F(\widehat x + d) - F(\widehat x)$
across the trust cube between two quadratics for positive constants
$c_{\rm low}, c_{\rm high}$:
\[
 \underbrace{g^\top d + c_{\rm low}\, d^\top \widetilde H d}_{q_{\rm low}(d)}
 \;\le\; F(\widehat x + d) - F(\widehat x)
 \;\le\; \underbrace{g^\top d + c_{\rm high}\, d^\top \widetilde H d}_{q_{\rm high}(d)}.
\]

\begin{framed}
\small
\setlength{\parindent}{0pt}
\textbf{Dense Newton IPM with Box Constraints (Simplified)}\par
\smallskip
Maintain strictly feasible $\widehat x \in [0, O(K)]^{2n}$ with all
vertex and edge slacks at least $a = \Theta(\tau)$. Repeat $\softO(K)$
times:
\begin{enumerate}[label=\arabic*.,leftmargin=1.5em,topsep=3pt,itemsep=2pt,parsep=0pt]
\item \textbf{Compute gradient (1 pass):} Scan $E_+$ to accumulate
$g = \nabla F(\widehat x)$. Stop if $\|g\|_\infty$ is sufficiently small.
\item \textbf{Build sparse Hessian (1 pass):} Construct a sparse
approximation $\widetilde H \approx \nabla^2 F(\widehat x)$ in memory
via deterministic spectral sparsification.
\item \textbf{Solve local box subproblem (0 passes):} In memory,
minimize $q_{\rm high}(d)$ over $\|d\|_\infty \le r$ with
$\widehat x + d \in [0, O(K)]^{2n}$, and update
$\widehat x \gets \widehat x + d$.
\item \textbf{Monotone slack repair (1 pass):} Raise coordinates below
$a$ to $a$; then scan $E_+$ once to raise each left coordinate so all
incident edge slacks return to at least $a$.
\end{enumerate}
\end{framed}

This quadratic sandwich yields an $\Omega(\tau/K)$ geometric drop in the
optimality gap $G = F(\widehat x) - F(\widehat x^*)$ per iteration,
independent of $m$. Since $\widehat x$ and $\widehat x^*$ both lie in
$[0, O(K)]^{2n}$, stepping a fraction $\lambda = \Theta(\tau/K)$ toward
$\widehat x^*$ stays inside the trust cube; by convexity, this step
lowers $F$---and hence $q_{\rm low}$---by at least $\lambda G$. Scaling
it down by $t = c_{\rm low}/c_{\rm high}$ keeps it inside the trust cube
while shrinking its quadratic term by $t^2$ against its linear factor
$t$, so $q_{\rm high}$ drops by at least $t\lambda G = \Omega(\tau/K)\cdot G$.
Minimizing $q_{\rm high}$ in Step~3 thus cuts $G$ by $\Omega(\tau/K)$.
Finally, if a trial step nudges any slack below $a$, every coordinate
raised in Step~4 is incident to a slack at most $a$ (where $f(a) > 1$),
so its partial derivative stays negative throughout the raise and
Step~4 \emph{further decreases $F$}.

Since $1/\tau = O(\log n)$, centering takes $\softO(K)$ passes per bit;
balancing against $(n/K)n^{1/3+o(1)}$ augmentation passes sets
$K = \lceil n^{2/3}\rceil$ for $n^{2/3+o(1)}$ passes over all
$O(\log n)$ bits (\S~\ref{sec:dense}, Appendix~\ref{app:dense}).

\subsubsection{Electrical Flows and Demand Repair for Sparse Graphs}
\label{ov:sparse}

For $n < m \le n^{7/5}$, we work directly with the original integer
assignment costs, viewing a perfect matching as an integral unit
capacity flow $h$ with target divergence $\sigma$.

\paragraph{Outer framework: allow small demand drift, round, and repair.}
To start strictly inside $(0,1)^E$ with exact balances, we place
$h_e = 1/2$ on every arc and add a \emph{penalty vertex} $z$
($\sigma_z = 0$) linked to each vertex $v$ by enough parallel unit
capacity penalty arcs to enforce $B(\ones/2) = \sigma$. Giving penalty
arcs a huge cost $C_z$ exceeding the sum of all assignment costs ensures
no optimal integral flow with $Bh = \sigma$ uses any penalty arc. The
augmented network has $N = O(n)$ vertices and $M = O(m)$ arcs.

Given a flow $h$ and vertex potentials $\pi$, let
$r_e = c_e + \pi_u - \pi_v$ be the reduced cost of arc $e = (u,v)$.
Complementary slackness requires $h_e = 0$ when $r_e > 0$ and $h_e = 1$
when $r_e < 0$, so we measure optimality error by the weighted violation
\[
 \Gamma(h,\pi)
 = \sum_{e:\,r_e>0} r_e h_e + \sum_{e:\,r_e<0} (-r_e)(1 - h_e) .
\]
Adapting Cohen, M\k{a}dry, Sankowski, and Vladu~\cite{CMSV} to the
semi-streaming model proceeds in three stages for $0 < \eta \le 1/14$:
\begin{enumerate}[label=\arabic*.,leftmargin=1.5em,nosep]
\item \emph{Flow IPM with controlled drift:} In $\softO(M^{1/2-\eta})$
passes and $\softO(N + M^{1/2+3\eta})$ space, compute potentials $\pi$
and an implicit fractional flow $h$ with $\Gamma(h,\pi) \le M^{-10}$ and
$\ell_1$ demand error $\|Bh - \sigma\|_1 \le \softO(M^{6\eta})$.
Driving $\Gamma(h,\pi)$ to $M^{-10}$ ensures that the subsequent
rounding stage adds only $o(1)$ demand error.
\item \emph{Integral rounding:} In $O(1)$ passes, convert $(h,\pi)$ into
an integral flow $\bar h$ and feasible integer potentials $\bar\pi$,
preserving the $\softO(M^{6\eta})$ demand error and keeping the occupied
arcs small enough to fit in memory.
\item \emph{Shortest path demand repair:} Each SSSP search from a vertex
needing more outflow to one needing less decreases $\|\sigma - Bh\|_1$
by $2$ while preserving optimality, reaching a minimum cost perfect
matching in $O(\|\sigma - B\bar h\|_1)$ searches.
\end{enumerate}

\paragraph{How the sparse IPM works: streaming electrical flows with ground edges.}
We replace the unit capacity bounds $0 \le h_e \le 1$ by a weighted
logarithmic barrier, minimizing
\[
 F_\mu(h)
 = c^\top h - \mu\sum_{e\in E}\bigl(a_e\log h_e + b_e\log(1 - h_e)\bigr)
 \qquad\text{subject to}\qquad Bh = \sigma,
\]
with barrier parameter $\mu > 0$ and tunable weights $a_e, b_e \ge 1$.
Under vertex potentials $\pi$, KKT stationarity on arc $e = (u,v)$ reads
$r_e = \mu\bigl(a_e/h_e - b_e/(1 - h_e)\bigr)$. Because the right hand
side decreases strictly from $+\infty$ to $-\infty$ on $(0,1)$, each
arc's flow $h_e$ is uniquely determined on the fly from $\mu$, $\pi$,
and $(a_e, b_e)$. We therefore store only $\mu$, the $N$ potentials
$\pi$, and a sparse \emph{dictionary} of arcs whose weights differ from
their defaults. Setting $\pi = 0$, $\mu = C$ with $C \ge \max_e |c_e|$,
and default weights $a_e = 2 + c_e/(2C)$, $b_e = 2$ satisfies
stationarity at $h = \ones/2$ with an empty dictionary and total weight
$O(M)$. Stationarity also gives $\Gamma(h,\pi) \le \mu\sum_e(a_e + b_e)$,
so keeping total weight $O(M)$ and driving $\mu$ to $1/\poly(M)$ ensures
$\Gamma(h,\pi) \le M^{-10}$.

At a centered flow $h$, shrinking $\mu$ to $\mu' = (1 - \delta)\mu$
shifts the stationarity condition by $\delta r_e$ on each arc. Taking a
Newton step $h + \delta x$ minimizes the second-order Taylor
approximation of $F_{\mu'}$ around $h$:
\[
 \min_{x:\, Bx = 0}\;
 \sum_{e\in E}\left(\frac{r_e}{\mu}\,x_e + \frac{1}{2} J_e x_e^2\right),
 \qquad
 J_e = \frac{a_e}{h_e^2} + \frac{b_e}{(1 - h_e)^2}.
\]
To turn this quadratic into an electrical flow, split each arc
$e = (u,v)$ into two directed \emph{legs} $u \to w_e$ (leg $0$) and
$v \to w_e$ (leg $1$) meeting at a private midpoint $w_e$, with flows
$(f_{e,0}, f_{e,1}) = (h_e, 1 - h_e)$, weights
$(\nu_{e,0}, \nu_{e,1}) = (a_e, b_e)$, and resistances
$r_{e,i} = \nu_{e,i}/f_{e,i}^2$. Routing leg currents
$I_{e,0} = h_e + x_e$ and $I_{e,1} = (1 - h_e) - x_e$ preserves
$I_{e,0} + I_{e,1} = 1$ at $w_e$, and by stationarity half the leg
energy equals
\[
 \tfrac{1}{2} r_{e,0} I_{e,0}^2 + \tfrac{1}{2} r_{e,1} I_{e,1}^2
 = \tfrac{1}{2}(a_e + b_e) + \frac{r_e}{\mu}\,x_e + \tfrac{1}{2} J_e x_e^2,
\]
matching the Newton objective up to a constant. Rather than enforcing
$Bx = 0$ strictly, we connect each vertex $v$ to a \emph{ground} vertex
$\mathsf{g}$ at voltage $0$ by a ground edge of small conductance
$D_{vv} > 0$, allowing ground current $I_{v\mathsf{g}}$ to leak out
while keeping each vertex's total leg-plus-ground outflow equal to its
current leg outflow. Writing $f_i, \nu_i, r_i$ for a generic leg $i$, we
compute the electrical flow $(\widehat f, \widehat I_{\mathsf{g}})$
minimizing the total circuit energy
\[
 \mathcal{E}(I, I_{\mathsf{g}})
 = \sum_{i\ \text{leg}} r_i I_i^2 + \sum_{v} \frac{I_{v\mathsf{g}}^2}{D_{vv}}.
\]
Introducing vertex voltages $\phi_v$ and midpoint voltages $\psi_e$ as
Lagrange multipliers gives Ohm's law on every edge, including
$\widehat I_{v\mathsf{g}} = D_{vv}\phi_v$. Eliminating each $\psi_e$
expresses the leg currents via endpoint voltages as
$\widehat f_{e,0} = t_e + g_e(\phi_u - \phi_v)$ and
$\widehat f_{e,1} = 1 - \widehat f_{e,0}$, where
$g_e = 1/(r_{e,0} + r_{e,1})$ and $t_e = r_{e,1}/(r_{e,0} + r_{e,1})$.
Substituting into vertex balances collapses the circuit into the
$N \times N$ \emph{grounded Laplacian system}
\[
 \bigl(B\diag(g)B^\top + D\bigr)\phi = B(h - t),
\]
which Algorithm~\ref{alg:linear} (Appendix~\ref{sec:linear}) solves in
$\softO(1)$ deterministic passes and $\softO(N)$ space. Storing only
$\phi$ lets subsequent scans reconstruct every leg current
$\widehat f_i$, its \emph{congestion} $\rho_i = |\widehat f_i|/f_i$,
and the \emph{predicted flow}
$h^{\rm pred} = h + \delta(\widehat f_0 - h)$ (for leg-$0$ vector
$\widehat f_0$), changing each leg flow by a relative amount at most
$\delta(1 + \rho_i)$.

\begin{framed}
\small
\setlength{\parindent}{0pt}
\textbf{Streaming Electrical Flow IPM (Simplified)}\par
\smallskip
Initialize $\pi = 0$, $\mu = C$, and an empty weight dictionary. Repeat
in \emph{phases} of $\Theta(M^{2\eta})$ accepted steps until
$\mu = 1/\poly(M)$:
\begin{enumerate}[label=\arabic*.,leftmargin=1.5em,topsep=3pt,itemsep=2pt,parsep=0pt]
\item \textbf{Freeze ground conductances (1 pass):} For each vertex $v$,
compute its incident barrier weight $A_v = \sum_{e\ni v}(a_e + b_e)$ and
set $D_{vv} = A_v / R$ with $R = M^{2-12\eta}$.
\item \textbf{Compute electrical direction and congestion ($\softO(1)$ passes):}
Solve $(B\diag(g)B^\top + D)\phi = B(h - t)$ for $\phi$, and scan once
to accumulate the weighted cubic congestion $S_3 = \sum_i \nu_i \rho_i^3$.
\item \textbf{Accept or reject against $Q = \widetilde\Theta(M^{1/2-\eta})$:}
\begin{itemize}[leftmargin=1.2em,nosep]
\item \emph{Accept ($S_3 \le Q^3$):} Set $\mu' = (1 - \delta)\mu$
($\delta = \Theta(1/Q)$) and predicted potentials
$\pi_0 = \pi - \frac{\mu\delta}{1-\delta}\phi$, scan once for
$d_{\rm pred} = Bh^{\rm pred}$, and run $O(\log M)$ Newton recentering
steps from $\pi_0$ to update $\pi$.
\item \emph{Reject ($S_3 > Q^3$):} Keep $(\pi,\mu)$ fixed. In one scan,
for every leg with $f_i \ge M^{-1/2+3\eta}$ and
$\rho_i \ge \widetilde\Omega(M^{1/2-3\eta})$, apply the flow-preserving
paired weight update to $(a_e, b_e)$ in the dictionary.
\end{itemize}
\end{enumerate}
\end{framed}

Why these two branches? When a step is \emph{accepted} ($S_3 \le Q^3$),
this single threshold guarantees three properties: every leg has
$\rho_i \le Q$, keeping $h^{\rm pred} \in (0,1)^E$; electrical energy
drops by at most $O(\delta Q^3) = O(Q^2)$; and the predicted pair
$(h^{\rm pred}, \pi_0)$ satisfies stationarity at $\mu'$ up to a tiny
second-order error. Because we never store $h^{\rm pred}$ explicitly---and
need \emph{exact} stationarity both to reconstruct $h$ on the fly and to
maintain $\Gamma(h,\pi) \le \mu'\sum_e(a_e+b_e)$---simply keeping
$\pi_0$ would let the exact stationary flow at $(\mu',\pi_0)$ deviate
from $d_{\rm pred}$ and inflate demand error. Starting from $\pi_0$,
$O(\log M)$ grounded Laplacian Newton steps adjust $\pi$ so that the
exact stationary flow at $(\mu',\pi)$ matches $d_{\rm pred}$ up to a
tiny ground regularization term, with fast convergence ensured by the
small predictor error. When a step is \emph{rejected} ($S_3 > Q^3$), we raise congested leg resistances to
divert current. Boosting one leg's weight alone would alter $h_e$ in
stationarity and disturb vertex balances; instead, the
\emph{flow-preserving paired update} adds increments proportional to
$(h_e, 1 - h_e)$ to $(a_e, b_e)$, which cancel identically in
stationarity while at least doubling the selected leg's resistance. Skipping legs with
$f_i < M^{-1/2+3\eta}$ avoids inflating total barrier weight.

\emph{Why this circuit beats $\sqrt{M}$ passes with small space and small demand drift.}
Since the current flow with zero ground leakage has energy $\sum_i \nu_i$,
the minimum energy always satisfies $\mathcal{E} \le \mathcal{W} := \sum_i \nu_i$.
Without weight boosting, one bottleneck leg could absorb $\Theta(M)$
energy and congestion $\Theta(\sqrt{M})$, pinning $\delta = O(M^{-1/2})$
and requiring $\softO(\sqrt{M})$ passes. Taking larger steps
$\delta = \widetilde\Theta(M^{-1/2+\eta})$ cuts accepted steps to
$\softO(M^{1/2-\eta})$ across $\softO(M^{1/2-3\eta})$ phases, while
three properties control all remaining costs without circularity
(Appendix~\ref{app:flow-bounds}):
\begin{enumerate}[label=\arabic*.,leftmargin=1.5em,nosep]
\item \emph{Phase telescoping bounds total weight, energy growth, and
dictionary size:} Inductively assume total barrier weight starts a phase
at $\mathcal{W}_{\rm start} = O(M)$. Accepted steps leave $\mathcal{W}$
unchanged and lower $\mathcal{E}$ by at most $O(Q^2)$ each (any energy
increase from accepted steps only helps), totaling at most $\softO(M)$
drop over $\Theta(M^{2\eta})$ accepted steps---matching
$\mathcal{W}_{\rm start} = O(M)$ and explaining the phase length. Let
$U$ and $\Delta\mathcal{W}$ be the cumulative energy and weight
increases from all rejections in the phase. By Dirichlet's principle,
doubling selected leg resistances raises $\mathcal{E}$ by at least half
their electrical energy. With $H = M^{1/2-3\eta}$, every selected leg
has $f_i \ge H^{-1}$ and $\rho_i \ge \widetilde\Omega(H)$, so its energy gain $\widetilde\Omega(H^2\nu_i)$ vastly exceeds its
weight addition $\nu_i/f_i \le H\nu_i$, giving
$\Delta\mathcal{W} \le \softO(U/H) \le \tfrac{1}{2}U$.
Since $\mathcal{E}_{\rm start} \ge 0$ and
$\mathcal{E}_{\rm end} \le \mathcal{W}_{\rm start} + \Delta\mathcal{W}$,
telescoping $\mathcal{E}$ across the phase yields
\[
 U - \softO(M)
 \;\le\; \mathcal{E}_{\rm end} - \mathcal{E}_{\rm start}
 \;\le\; \mathcal{W}_{\rm start} + \Delta\mathcal{W}.
\]
Absorbing $\Delta\mathcal{W} \le \tfrac{1}{2}U$ into the left hand side
gives $U = \softO(M)$ per phase ($\softO(M^{3/2-3\eta})$ globally) and
$\Delta\mathcal{W} = \softO(M/H)$ per phase, summing to $o(M)$ across
all phases and closing the induction on $\mathcal{W} = O(M)$. Dividing
global $U$ by each selected leg's $\widetilde\Omega(H^2)$ energy gain
also bounds the dictionary by $\softO(M^{1/2+3\eta})$ leg updates.
\item \emph{Skipped tiny-flow legs cannot hijack rejections, bounding
rejected rounds:} On a rejection ($S_3 > Q^3$), we skip legs with
$f_i < H^{-1}$ to protect weight and memory. One might worry that
skipped legs carry most of $S_3$, leaving updates on selected legs
ineffective. However, tiny flow implies huge resistance
$r_i = \nu_i/f_i^2$, so high congestion requires a massive endpoint
voltage drop. With $\mathcal{W} = O(M)$ and per-phase $\Delta\mathcal{W}$ already
bounded by Property~1, ground energy penalizes large vertex voltages,
and voltage truncation (Corollary~\ref{thm:voltage}) proves that skipped
legs contribute only a small fraction of $S_3$. Selected
legs thus carry a constant fraction of $S_3 > Q^3$ on every rejection,
adding at least $\Omega(Q^2)$ to $U$; dividing global
$U = \softO(M^{3/2-3\eta})$ by $\Omega(Q^2)$ bounds total rejections by
$\softO(M^{1/2-\eta})$, matching accepted steps.
\item \emph{Demand drift stays $\softO(M^{6\eta})$:} Each accepted step
shifts divergences via predictor ground leakage and recentering
regularization. Because ground conductances are tiny
($1/R = M^{-2+12\eta}$) while ground energy stays $O(M)$, little current
can leak to ground, keeping total $\ell_1$ drift within $\softO(M^{6\eta})$.
\end{enumerate}

\paragraph{Integral rounding, support bound, and parameter balance.}
To feed the Flow IPM output to shortest path repair without blowing up
its $\softO(M^{6\eta})$ demand error, we test $N + 1$ evenly spaced
shifts to pick a shift $\theta$ keeping every potential at distance
$\Omega(1/N)$ from $\mathbb{Z}$, and set
$\bar\pi_v = \lfloor \pi_v + \theta \rfloor$. Every arc with nonzero
integer reduced cost $\bar r_e$ thus had $|r_e| = \Omega(1/N)$, so
$\Gamma(h,\pi) \le M^{-10}$ ensures snapping those arcs to $0$ or $1$
perturbs total flow by only $o(1)$. Remaining fractional arcs all have
$\bar r_e = 0$ and are rounded to an integral flow $\bar h$ in one pass
via directed cycle cancellation (Lemma~\ref{lem:cycle-grid}) with a
temporary vertex absorbing discrepancies, keeping demand error
$\softO(M^{6\eta})$. To ensure $\bar h$ fits in memory for SSSP repair,
comparing $\bar h$ against the private matching of edges $vv'$
decomposes their difference into residual cycles and
$\|\sigma - B\bar h\|_1 / 2$ simple paths: no cycle can use a high-cost
penalty arc and each path visits $z$ at most once, bounding occupied
arcs by $O(n + \|\sigma - B\bar h\|_1)$.

Finally, for $n < m$, balancing IPM passes $\softO(m^{1/2-\eta})$
against repair passes $\softO(m^{6\eta})\,n^{1/3+o(1)} \le m^{6\eta + 1/3 + o(1)}$
sets $\eta = 1/42$, giving $m^{10/21+o(1)}$ passes, $\softO(m^{1/7})$ demand error, and
$\softO(m^{4/7})$ dictionary entries. Equating $m^{10/21}$ with
$n^{2/3}$ fixes the cutoff at $m = n^{7/5}$, where the dictionary takes
$\softO(m^{4/7}) \le \softO(n^{4/5})$ space; SSSP searches are the only
randomized steps in both branches (\S~\ref{sec:physical-repair},
Appendix~\ref{app:flow}, \S~\ref{sec:combine}).

\subsection{The Deterministic Algorithm}
\label{ov:deterministic}

In the bipartite matching LP, the primal assigns edge fractions
$y_e \ge 0$ ($\sum_{e\ni v} y_e \le 1$) maximizing $\sum_e w_e y_e$,
while the dual assigns non-negative vertex prices $x_v \ge 0$ with edge
slacks $s_e = x_u + x_v - w_e \ge 0$ minimizing $\sum_v x_v$.

\paragraph{Where prior work needs randomness.}
Liu et al.~\cite{Liu} solve this dual LP in $\softO(\sqrt{m})$ passes
and $\softO(n)$ space, using randomness in two places:
\begin{enumerate}[label=\arabic*.,leftmargin=1.5em,nosep]
\item \emph{Turning dual prices into a primal matching:} Optimal
matching edges must be tight ($s_e = 0$), yet when many matchings are
optimal, $\omega(n)$ edges can be tight simultaneously (e.g., $x_u = 1$
on $L$ and $x_v = 0$ on $R$ in a complete bipartite graph). Liu et
al.~\cite{Liu} use the isolation lemma to randomly perturb weights and
isolate a unique optimum.
\item \emph{Solving Newton steps:} Each IPM iteration uses randomized
spectral sparsification to precondition and solve a linear system in
$\softO(n)$ space.
\end{enumerate}

\paragraph{Eliminating isolation via one-pass forest compression.}
With integer weights, we \emph{never need a unique optimum}. Streaming
\emph{any} feasible fractional matching $y$ with
$\sum_e w_e y_e > \OPT - 1$ into one-pass forest compression
(\S~\ref{ov:dense}, using original weights as rewards) and running
tree dynamic programming in memory yields an integral matching of
integer weight $> \OPT - 1$, hence equal to $\OPT$.

\paragraph{Modified logarithmic barrier and implicit primal fractions.}
To generate such a fractional matching on the fly from $O(n)$ vertex
prices, we follow the dual central path of a \emph{vertex-weighted}
logarithmic barrier:
\[
 f_t(x) = t\sum_{v\in V} x_v - \sum_{e\in E}\log s_e
          - \sum_{v\in V}\alpha_v \log x_v,
\]
with fixed weights $\alpha_v \ge 1$ and total barrier parameter
$\nu = m + \sum_v \alpha_v = O(m)$. Under the usual unweighted barrier, easy strictly feasible prices $x^0$
are not centered because reciprocal edge slack sums vary across
vertices, requiring a Phase~I. Instead, we pick strictly feasible $x^0$
and a small $t_0$ first, then set each $\alpha_v$ in one scan so that
$\partial_v f_{t_0}(x^0) = 0$, placing $x^0$ \emph{exactly} on the
central path while leaving every edge with unit barrier weight. At a minimizer of $f_t$, zero gradient at each vertex $v$ means that the
incident reciprocal slacks $y_e = 1/(t s_e)$ together with
$\alpha_v/(t x_v)$ sum to $1$, so $y$ is automatically a feasible
fractional matching computable on the fly. Pairing endpoint prices via
$x_u + x_v = w_e + s_e$ shows that the primal--dual gap between
$\sum_v x_v$ and $\sum_e w_e y_e$ equals $\nu/t$. By weak duality
($\sum_v x_v \ge \OPT$), driving $t$ to $\Theta(\nu)$ pushes the
fractional weight strictly above $\OPT - 1$; a slight scale-down handles
approximate centers (Lemma~\ref{lem:cert}).

\paragraph{Deterministic one-pass Newton steps via streaming spectral sparsification.}
To run each Newton step deterministically in one pass, we combine a
bipartite sign flip with streaming spectral sparsification
(Appendix~\ref{sec:linear}):
\begin{enumerate}[label=\arabic*.,leftmargin=1.5em,nosep]
\item \emph{Reduction to a graph Laplacian:} For any vector $z$, the
Hessian $H = \nabla^2 f_t(x)$ has quadratic form
$z^\top H z = \sum_{e=uv} s_e^{-2}(z_u + z_v)^2 + \sum_v \alpha_v x_v^{-2} z_v^2$.
Because $G$ is bipartite, flipping the signs of right-side coordinates
turns each edge term $(z_u + z_v)^2$ into a Laplacian term
$(z_u - z_v)^2$ while preserving the positive vertex diagonal, which can
be added back without losing relative spectral accuracy.
\item \emph{Lifting offline deterministic sparsification to a stream:}
Doron et al.~\cite{DMVZ} deterministically sparsify a \emph{resident}
$r$-vertex weighted graph to $\softO(r/\gamma^2)$ edges with relative
error $\gamma$ in low space. To achieve target relative error $\epsilon$ in one pass over $m$ edges
using $\softO(n)$ space, we embed this sparsifier in a binary
\emph{merge-and-reduce} tree~\cite{McGregor14} of depth
$L = \lceil\log_2(2+m)\rceil$: arriving edges enter at the leaves, and
whenever two summaries meet at a level, we merge them (summing parallel
conductances) and re-sparsify each connected component via~\cite{DMVZ}
with error $\gamma = \Theta(\epsilon/L)$.
\item \emph{Accuracy, space, and one-pass Newton solves:} Every edge
undergoes at most $L$ merges, keeping total multiplicative error
$(1 \pm \gamma)^L$ within $1 \pm \epsilon$ at the root, while storing at
most one $\softO(n L^2/\epsilon^2)$-edge summary per level uses
$\softO(n)$ space. Adding the diagonal and undoing the sign flip gives a sparse
approximation $P$ to $H$. Accumulating $g = \nabla f_t(x)$ in the same
pass and solving $Pd = -g$ in memory runs each Newton step in \emph{one
deterministic pass}, taking $\softO(\sqrt{\nu}) = \softO(\sqrt{m})$
deterministic passes overall.
\end{enumerate}

\section{Randomized Exact Matching}
\label{sec:random}

This section gives a randomized streaming algorithm for exact
maximum weight bipartite matching, proving Theorem~\ref{thm:fast}.
\S~\ref{sec:paths} reduces the problem to minimum cost perfect
matching and develops our streaming shortest path augmentation routine.
\S~\ref{subsec:matching-newton} records the matching LP and Newton
notation used below and in \S~\ref{sec:det}.
\S~\ref{sec:dense} solves dense graphs ($m > n^{7/5}$) by scaling costs one bit at a time, computing a large partial matching at each cost bit and
completing it via shortest paths. \S~\ref{sec:physical-repair}
solves sparse graphs ($n < m \le n^{7/5}$) by computing a fractional flow
with small demand drift, rounding it to an integral flow, and repairing
the remaining demand discrepancies via shortest paths.
\S~\ref{sec:combine} balances the parameters, selects the branch
from $(n, m)$, and proves Theorem~\ref{thm:fast}.

\begin{remark}[Presentation in exact arithmetic]
To keep the algorithmic ideas and mathematical arguments transparent,
\S\S~\ref{sec:random}--\ref{sec:det} and
Appendices~\ref{sec:linear}--\ref{app:rounding} present all numerical
procedures and proofs in exact real arithmetic, measuring space in
words. Appendix~\ref{app:precision} collects the complete
finite precision implementation showing that every numerical subroutine
runs within the stated $\softO(n)$ space bounds.
\end{remark}

\subsection{Assignment Reduction and shortest path Augmentation}
\label{sec:paths}

\begin{definition}[minimum cost assignment]
Let $G=(L,R,E)$ be a bipartite graph with $|L|=|R|$ and edge costs
$c_e$. An \emph{assignment} is a perfect matching of $G$, i.e., a set
$M \subseteq E$ incident to every vertex of $L \cup R$ exactly once.
The \emph{minimum cost assignment problem} asks for a perfect matching
$M$ minimizing $\sum_{e\in M} c_e$.
\end{definition}

Why reduce to minimum cost perfect matching? In maximum weight matching,
augmenting a matching by one edge can actually lower its weight. By
contrast, when every feasible solution must be a perfect matching of a
fixed size $n$, every augmenting path makes unambiguous progress toward
a fixed target. We use Gabow's reduction with two copies~\cite[\S~3]{Gabow85},
charging a baseline cost of $W$ on every edge and discounting only
original edges by their weights.

\begin{framed}
\small
\setlength{\parindent}{0pt}
\algcaption{\textsc{AssignmentStream}}
\label{alg:assign}\par
\textbf{Input:} The edge stream of $G=(L,R,E,w)$ and the weight bound
$W = \max_e w_e$.\par
\textbf{Output:} The assignment edges and their costs on sides
$L \cup R'$ and $R \cup L'$, together with the private perfect matching
$M_{\rm priv}$.\par
\smallskip
\begin{enumerate}[label=\arabic*.,ref=\arabic*,leftmargin=1.5em,topsep=3pt,itemsep=3pt,parsep=0pt]
\item Create one copy $v'$ of each vertex $v \in L \cup R$ on the
opposite side, so the left side is $L \cup R'$ and the right side is
$R \cup L'$. For every $v \in L \cup R$, emit the \emph{private edge}
$vv'$ of cost $W$. These $n$ edges form the perfect matching
$M_{\rm priv}$.
\item For each streamed edge $uv$ with $u \in L$ and $v \in R$, emit
the \emph{original edge} $uv$ of cost $W - w_{uv}$ and the
\emph{copy edge} $v'u'$ of cost $W$. Orient all emitted edges from left
to right when a directed network is needed.
\end{enumerate}
\end{framed}

Each original edge and its copy carry distinct stable labels given by
$(u, v)$ and their tag (\texttt{original} or \texttt{copy}), while each
private edge is labeled by its tag and vertex $v$. Since $G$ is simple,
every edge label fits in $O(\log n)$ bits and stays identical across
passes.

\begin{lemma}[Assignment reduction]\label{lem:assignment}
Algorithm~\ref{alg:assign} defines a bipartite graph with $n$ vertices
per side, $2m + n$ edges, and non-negative integer costs in $[0, W]$.
Generating its stream takes one input pass and $O(n)$ extra words. Its
minimum cost of a perfect assignment equals $nW - \OPT$, and the original
edges of any optimal assignment form a maximum weight matching of $G$.
\end{lemma}

\begin{proof}
Because $|L \cup R'| = |R \cup L'| = |L| + |R| = n$, every perfect
assignment $M^*$ has exactly $n$ edges. Every edge in the assignment
graph costs $W$, except original edges $e$, which cost $W - w_e$.
Hence the cost of $M^*$ is
\[
 \sum_{e\in M^*} c_e = nW - \sum_{e\in M^* \cap E_{\rm orig}} w_e .
\]
The original edges $M = M^* \cap E_{\rm orig}$ are vertex-disjoint and
therefore form a valid matching of $G$, so
$\sum_{e\in M^*} c_e \ge nW - \OPT$. Conversely, any matching $M$ of $G$
extends to a perfect assignment of cost $nW - \sum_{e\in M} w_e$ by
taking $\{uv, v'u' : uv \in M\}$ together with $\{vv' : v \text{ unmatched in } M\}$.
Thus the minimum assignment cost is exactly $nW - \OPT$, and for any
optimal assignment $M^*$, the set $M^* \cap E_{\rm orig}$ attains weight
$\OPT$.
\end{proof}

Both randomized branches view matchings as unit capacity directed flows
and repair them via shortest paths in the residual graph. We recall the
standard definitions.

\begin{definition}[Divergence, residual graph, and reduced costs]\label{def:res}
Consider a directed graph in which each arc $e = (u, v)$ has capacity
one and cost $c_e$. A flow $h \in [0,1]^E$ has total cost
$c^\top h = \sum_e c_e h_e$.
\begin{itemize}[leftmargin=1.5em,nosep]
\item \emph{Divergence.} The \emph{divergence} (net outflow) of $h$ at
vertex $v$ is
\[
 (Bh)_v = \sum_{e \text{ leaves } v} h_e - \sum_{e \text{ enters } v} h_e,
\]
where $B$ is the vertex--arc incidence matrix whose column for
$e = (u,v)$ is $\mathbf{e}_u - \mathbf{e}_v$. A flow satisfies target
demands $\sigma$ if $Bh = \sigma$.
\item \emph{Residual graph.} For an integral flow $h \in \{0,1\}^E$,
its \emph{residual graph} records the changes of one unit available on
each arc $e = (u,v)$:
  \begin{itemize}[leftmargin=1.2em,nosep]
  \item If $h_e = 0$, include the forward arc $u \to v$ of cost $c_e$
  (increasing $h_e$ from $0$ to $1$).
  \item If $h_e = 1$, include the reverse arc $v \to u$ of cost $-c_e$
  (decreasing $h_e$ from $1$ to $0$).
  \end{itemize}
In either case, the residual arc cost equals the resulting change in
total flow cost.
\item \emph{Potentials and reduced costs.} Given a real vertex
\emph{potential} $\pi_v$ at every vertex $v$, the \emph{reduced cost} of
a residual arc $i \to j$ with cost $\kappa_{ij}$ is
\[
 l_{ij} = \kappa_{ij} + \pi_i - \pi_j .
\]
The potentials $\pi$ are \emph{feasible} if $l_{ij} \ge 0$ on every
residual arc. An arc with $l_{ij} = 0$ is called \emph{tight}.
\end{itemize}
\end{definition}

We use two classical network flow facts~\cite[Chapters~3 and~9]{AMO93}:
any difference between two integral flows decomposes into residual
paths and cycles, and feasible residual potentials certify minimum cost
for the current divergences.

\begin{lemma}[Residual decomposition and optimality]
\label{lem:residual-decomposition}
Let $h$ be an integral flow in a directed network with unit capacities.
\begin{enumerate}[label=\arabic*.,leftmargin=1.5em,nosep]
\item Let $h'$ be any other integral flow in the same network, and set
$\delta = Bh' - Bh$. Keeping the residual arc that changes $h_e$ to
$h'_e$ on every arc $e$ where $h_e \ne h'_e$, these residual arcs can be
partitioned into simple directed paths and simple directed cycles such
that every path starts at a vertex with $\delta_v > 0$ and ends at a
vertex with $\delta_v < 0$. Each vertex $v$ with $\delta_v > 0$ starts
exactly $\delta_v$ paths, and each $v$ with $\delta_v < 0$ ends exactly
$-\delta_v$ paths (so there are $\|\delta\|_1 / 2$ paths in total).
\item If $h$ admits feasible residual potentials $\pi$, then $h$ has
minimum cost among all flows (even fractional ones) satisfying the capacities
$\widehat h \in [0,1]^E$ with $B\widehat h = Bh$.
\end{enumerate}
\end{lemma}

\begin{proof}
\emph{Part 1.}
Let $R$ be the set of residual arcs on which $h$ must change to become
$h'$. At any vertex $v$, an arc in $R$ leaving $v$ increases $(Bh)_v$
by $1$ (whether it adds flow to an outgoing original arc or removes flow
from an incoming original arc), whereas an arc in $R$ entering $v$
decreases $(Bh)_v$ by $1$. Therefore
\[
 \deg^+_R(v) - \deg^-_R(v) = (Bh')_v - (Bh)_v = \delta_v .
\]
Write $b_v = \deg^+_R(v) - \deg^-_R(v)$ for the current remaining set
$R$. As long as some vertex $s$ has $b_s > 0$, let $U$ be the set of
vertices reachable from $s$ in $R$. Since no arc of $R$ leaves $U$,
summing $b_v$ over $v \in U$ counts every arc inside $U$ once positively
and once negatively, while any arc entering $U$ from outside contributes
$-1$; thus $\sum_{v\in U} b_v \le 0$. Because $b_s > 0$, there must be
some $t \in U$ with $b_t < 0$. Choose a shortest (hence simple) directed
path in $R$ from $s$ to $t$ and remove its arcs from $R$. This decreases
$b_s$ by $1$, increases $b_t$ by $1$, and leaves $b_v$ unchanged for all
other vertices. Repeating until $b_v = 0$ everywhere removes exactly
$\sum_{v : \delta_v > 0} \delta_v = \|\delta\|_1 / 2$ simple paths with
the stated endpoint counts. Every vertex now has equal indegree and
outdegree in the remaining arc set, which therefore decomposes into
simple directed cycles.

\emph{Part 2.}
Let $\widehat h \in [0,1]^E$ satisfy $B\widehat h = Bh$. For each
original arc $e = (u,v)$ with $\widehat h_e \ne h_e$, the available
residual arc $a = (i,j)$ moves $h_e$ toward $\widehat h_e$ by amount
$r_a = |\widehat h_e - h_e| > 0$, contributing
$r_a \kappa_a = c_e(\widehat h_e - h_e)$ to the cost difference and
$r_a(\mathbf{e}_i - \mathbf{e}_j) = (\widehat h_e - h_e)(\mathbf{e}_u - \mathbf{e}_v)$
to the divergence difference. Using $l_a = \kappa_a + \pi_i - \pi_j$,
we group the potential terms by vertex:
\[
 \sum_{a=(i,j)} r_a(\pi_i - \pi_j)
 = \sum_{v} \pi_v \bigl(B(\widehat h - h)\bigr)_v
 = 0 .
\]
Hence
\[
 c^\top(\widehat h - h)
 = \sum_a r_a \kappa_a
 = \sum_a r_a l_a - \sum_{a=(i,j)} r_a(\pi_i - \pi_j)
 = \sum_a r_a l_a
 \ge 0 ,
\]
because $r_a > 0$ and $l_a \ge 0$ for every residual arc.
\end{proof}

To compute shortest paths in the residual graph in a stream, we invoke
the directed single source shortest path algorithm of Hoppenworth, Li,
Mahabadi, and Tarnawski~\cite{HLM}.

\begin{theorem}[{\cite[Theorem~2]{HLM}}]\label{thm:hlm}
On a directed graph with $n$ vertices and non-negative, polynomially bounded
integer arc lengths, a randomized streaming algorithm computes exact
single source distances and a shortest path tree on the reachable
vertices with high probability using $n^{1/3+o(1)}$ passes and
$\softO(n)$ space.
\end{theorem}

We enforce the stated pass and space budgets on every call and report
failure if a budget is exceeded, preserving the success probability guarantee. During a residual search, we store an integral flow $h$ by
keeping the $O(\log n)$-bit labels of its \emph{occupied arcs} (those
with $h_e = 1$). A matching in the assignment graph has at most $n$
occupied arcs, and Lemma~\ref{lem:repair} bounds the occupied count in
the sparse branch.

\begin{lemma}[One pass for a residual scan]\label{lem:physical-pass}
Suppose memory stores the $s$ occupied arc labels of an integral
unit capacity flow, the vertex potentials $\pi$, the starting set $S$,
and the data needed to generate local arcs and evaluate costs, all in
$O((n+s)\log n)$ space and held fixed throughout a shortest path call.
Then one pass over the original edge stream supplies a complete scan of
the labeled weighted residual graph, using only $O(\log n)$ additional space
beyond the stored state and the workspace of the shortest path routine.
Repeated passes emit the same labeled weighted graph.
\end{lemma}

\begin{proof}
At the start of each pass, emit from memory the sequence $A$ of local
residual arcs: those for private edges $vv'$, those for auxiliary
penalty arcs in the sparse branch (\S~\ref{sec:physical-repair}),
and (when $|S| > 1$) an arc of length zero from a new source $r$ to each
vertex in $S$.

Then read the original edge stream. For each arriving edge $e$,
Algorithm~\ref{alg:assign} produces its labeled original and copy arcs
and their costs. For each generated arc $a = (u,v)$, look up its label
in the stored occupied list: if present ($h_a = 1$), emit the reverse
arc $v \to u$ of cost $-c_a$; otherwise ($h_a = 0$), emit the forward
arc $u \to v$ of cost $c_a$. For every emitted arc $i \to j$ of cost
$\kappa_{ij}$, compute its reduced cost $\kappa_{ij} + \pi_i - \pi_j$
from the stored potentials and pass the record immediately to the
shortest path routine. Only counters, the current record, and a
constant number of labels are needed, costing $O(\log n)$ additional space.
\end{proof}

One small technicality must be handled before calling
Theorem~\ref{thm:hlm}: although the residual costs $\kappa_{ij}$ are
polynomially bounded integers, repeated updates could make the vertex
potentials $\pi_v$ drift to large values, producing arc lengths
$l_{ij} = \kappa_{ij} + \pi_i - \pi_j$ that are no longer polynomially
bounded. Step~1 of Algorithm~\ref{alg:path} prevents this cleanly by
capping every gap between consecutive sorted potentials at
$B > \max |\kappa_{ij}|$. In Algorithm~\ref{alg:path}, let $q$ denote
the number of vertices in the search graph (including the added source
and the auxiliary vertex $z$ when present), so $q \le 2n + 2$ in both
branches.

\begin{framed}
\small
\setlength{\parindent}{0pt}
\algcaption{\textsc{TightPath}}
\label{alg:path}\par
\textbf{Input:} A directed residual graph (stored in memory or streamed)
with polynomially bounded integer arc costs $\kappa_{ij}$, feasible
integer potentials $\pi$, a nonempty set $S$ of starting vertices, and
a set $T$ containing at least one vertex reachable from $S$.\par
\textbf{Output:} A labeled simple path from $S$ to $T$ and updated
feasible integer potentials $\pi^{\rm new}$ under which every arc on
the path is tight (zero reduced cost).\par
\smallskip
\begin{enumerate}[label=\arabic*.,ref=\arabic*,leftmargin=1.5em,topsep=3pt,itemsep=3pt,parsep=0pt]
\item \textbf{Normalize the potentials.}
Choose an integer $B \ge 1$ strictly larger than $|\kappa_{ij}|$ for
every residual arc (from a known polynomial bound or one scan). Sort
the vertices $v_1, v_2, \ldots$ in nondecreasing order of $\pi$.
Rebuild normalized potentials $\bar\pi$ starting from $\bar\pi_{v_1} = 0$
by capping consecutive gaps at $B$:
\[
 \bar\pi_{v_{i+1}} = \bar\pi_{v_i} + \min\{B,\, \pi_{v_{i+1}} - \pi_{v_i}\} .
\]
\item \textbf{Set arc lengths and source.}
Assign each residual arc $i \to j$ length
$l_{ij} = \kappa_{ij} + \bar\pi_i - \bar\pi_j$. If $S$ has one vertex,
let that vertex be the source $r$; otherwise add a new source $r$ with
an arc of length zero to every vertex in $S$. Let $q$ be the number of
vertices in this search graph.
\item \textbf{Compute shortest paths from $r$.}
Keep $\bar\pi$ fixed throughout the search:
\begin{itemize}[leftmargin=1.2em,nosep]
\item If the search graph fits in memory (when $m \le n$ or $n < n_0$
in Algorithm~\ref{alg:main}), run Dijkstra's algorithm locally to get
distances $d$ and a shortest path tree with arc labels.
\item Otherwise, stream the search arcs with lengths $l$ to the
algorithm of Theorem~\ref{thm:hlm} using fresh randomness. Propagate
any failure signal; otherwise retain the reported distances $d$ and
parent arc labels from its final scan~\cite[Appendix~A]{HLM}.
\end{itemize}
\item \textbf{Update potentials and return the path.}
Pick a nearest target $t \in T$ with distance $b = d(t)$ and trace its
parent pointers back to $r$ (signaling failure if no target has finite
distance or the chain does not reach $r$ within $q-1$ arcs). For every
vertex $v$ of the residual graph, set
\[
 \pi^{\rm new}_v = \bar\pi_v + \min\{d(v), b\}
 \qquad (\text{with }\min\{\infty, b\} = b).
\]
Return $\pi^{\rm new}$ and the path to $t$ (omitting the first arc if
$r$ was added).
\end{enumerate}
\end{framed}

\begin{lemma}[Update along a tight path]\label{lem:tightpath}
Suppose the shortest path search in Step~3 is correct. Then
Algorithm~\ref{alg:path} returns feasible integer potentials
$\pi^{\rm new}$ under which every arc on the returned path has reduced
cost zero (so reversing those arcs preserves feasibility). On a search
graph with $q$ vertices and polynomially bounded integer costs, a
streaming call takes $q^{1/3+o(1)}$ passes and $\softO(q)$ space.
\end{lemma}

\begin{proof}
\emph{Step~1 preserves feasibility and small reduced costs.}
Write $\pi_i$ and $\bar\pi_i$ for the original and normalized potentials
of the $i$th vertex in the sorted order. For any $i \le j$, telescoping
the recurrence gives
\[
 \bar\pi_j - \bar\pi_i
 = \sum_{k=i}^{j-1} \min\{B,\, \pi_{k+1} - \pi_k\} .
\]
Each term is non-negative and at most $\pi_{k+1} - \pi_k$, so
$\bar\pi_j - \bar\pi_i \le \pi_j - \pi_i$. Moreover, if any term in the
sum was capped at $B$, then $\bar\pi_j - \bar\pi_i \ge B$; otherwise no
term was capped and $\bar\pi_j - \bar\pi_i = \pi_j - \pi_i$. Combining
both cases gives
\begin{equation}\label{eq:gap-cap}
 \min\{B,\, \pi_j - \pi_i\} \le \bar\pi_j - \bar\pi_i \le \pi_j - \pi_i
 \qquad (i \le j).
\end{equation}
In particular, whenever $|\pi_i - \pi_j| \le B$, we have
$\bar\pi_i - \bar\pi_j = \pi_i - \pi_j$ exactly.

Now check any residual arc $u \to v$ of cost $\kappa_{uv}$, which
initially satisfies $\kappa_{uv} + \pi_u - \pi_v \ge 0$:
\begin{itemize}[leftmargin=1.5em,nosep]
\item If $\pi_u \le \pi_v$, then~\eqref{eq:gap-cap} gives
$\bar\pi_v - \bar\pi_u \le \pi_v - \pi_u$, so
$l_{uv} = \kappa_{uv} - (\bar\pi_v - \bar\pi_u) \ge \kappa_{uv} - (\pi_v - \pi_u) \ge 0$.
\item If $\pi_u > \pi_v$ and $\pi_u - \pi_v \le B$, then
$\bar\pi_u - \bar\pi_v = \pi_u - \pi_v$, so $l_{uv}$ is unchanged and
hence non-negative.
\item If $\pi_u > \pi_v$ and $\pi_u - \pi_v > B$, then~\eqref{eq:gap-cap}
gives $\bar\pi_u - \bar\pi_v \ge B$, so
$l_{uv} = \kappa_{uv} + (\bar\pi_u - \bar\pi_v) \ge \kappa_{uv} + B > 0$
because $B > |\kappa_{uv}|$.
\end{itemize}
Furthermore, if the original reduced cost $\kappa_{uv} + \pi_u - \pi_v$
is $0$ or $1$, then since $|\kappa_{uv}| \le B - 1$ (both are integers),
we have $|\pi_u - \pi_v| \le |\kappa_{uv}| + 1 \le B$, so its reduced
cost is preserved identically.

\emph{Polynomially bounded arc lengths.}
Because Step~1 sums at most $q - 1$ gaps each at most $B$, every
$\bar\pi_v$ lies in $[0, (q-1)B]$. Thus every arc length satisfies
$0 \le l_{ij} = \kappa_{ij} + \bar\pi_i - \bar\pi_j \le (B-1) + (q-1)B < qB$,
which is a non-negative, polynomially bounded integer. Step~1 runs
purely in memory, and Theorem~\ref{thm:hlm} gives the stated pass and
space bounds.

\emph{Step~4 maintains feasibility and tightens the path.}
Set $\widehat d(v) = \min\{d(v), b\}$. We claim
$\widehat d(j) \le \widehat d(i) + l_{ij}$ for every residual arc
$i \to j$:
\begin{itemize}[leftmargin=1.5em,nosep]
\item If $d(i) \ge b$, then $\widehat d(i) = b \ge \widehat d(j)$ and
$l_{ij} \ge 0$, so $\widehat d(j) \le \widehat d(i) + l_{ij}$.
\item If $d(i) < b$, then $\widehat d(i) = d(i)$ and
$\widehat d(j) \le d(j) \le d(i) + l_{ij} = \widehat d(i) + l_{ij}$.
\end{itemize}
Therefore the new reduced cost of every residual arc $i \to j$ is
\[
 \kappa_{ij} + \pi^{\rm new}_i - \pi^{\rm new}_j
 = (\kappa_{ij} + \bar\pi_i - \bar\pi_j) + \widehat d(i) - \widehat d(j)
 = l_{ij} + \widehat d(i) - \widehat d(j) \ge 0 .
\]
On the shortest path tree path from $r$ to $t$, every arc satisfies
$d(j) = d(i) + l_{ij}$, and because $l_{ij} \ge 0$, every vertex $v$ on
this path has $d(v) \le d(t) = b$, so $\widehat d(v) = d(v)$. Hence
every arc on the returned path has new reduced cost
$l_{ij} + d(i) - d(j) = 0$. Reversing such an arc negates its cost and
swaps its endpoints, so the reversed arc also has reduced cost $0$.
\end{proof}

\begin{lemma}[shortest path augmentation for assignment]
\label{lem:assignment-augmentation}
Let $M$ be a matching in an assignment instance with sides $L$ and $R$
that admits a perfect matching. Suppose $\pi$ is a feasible integer
potential vector ($c_{uv} + \pi_u - \pi_v \ge 0$ for every edge $uv$
with $u \in L, v \in R$), and every edge of $M$ is tight. Let $S$ and
$T$ be the sets of unmatched vertices in $L$ and $R$, respectively.
When $M$ is imperfect:
\begin{enumerate}[label=\arabic*.,leftmargin=1.5em,nosep]
\item The residual graph contains a directed path from $S$ to $T$.
\item A correct call to Algorithm~\ref{alg:path} from $S$ to $T$ returns
an augmenting path whose arcs are tight under $\pi^{\rm new}$; flipping
the path increases $|M|$ by one.
\item After flipping, $\pi^{\rm new}$ remains feasible and every edge of
the new matching is tight.
\end{enumerate}
Finally, (4) once $M$ is perfect, it is a minimum cost perfect matching.
\end{lemma}

\begin{proof}
\begin{enumerate}[label=\arabic*.,leftmargin=1.5em]
\item Viewing $M$ and any perfect matching $M^\star$ as unit capacity
flows $h$ and $h^\star$, we have $\delta_u = 1$ for $u \in S$,
$\delta_v = -1$ for $v \in T$, and $\delta_x = 0$ for all matched
vertices. Part~1 of Lemma~\ref{lem:residual-decomposition} immediately
gives $|S|$ vertex-disjoint residual paths from $S$ to $T$.

\item In the residual graph, unmatched edges are oriented from $L$ to
$R$ and matched edges from $R$ to $L$. Hence any path from $S \subseteq L$
to $T \subseteq R$ alternates between unmatched and matched edges,
starting and ending with an unmatched edge. Flipping the edges on the
path replaces $k$ matched edges with $k+1$ unmatched edges, increasing
$|M|$ by one. All arcs on the path are tight by Lemma~\ref{lem:tightpath}.

\item For any edge $uv \in M$ ($u \in L, v \in R$) that stays in the
matching, its reverse arc $v \to u$ has reduced cost $0$, which Step~1
of Algorithm~\ref{alg:path} preserves. Because all unmatched residual
arcs leave $L$ and all matched residual arcs enter $L$ from $R$, the
arc $v \to u$ is the \emph{unique} residual arc entering $u$; moreover
$u \notin S$, so the added source $r$ has no arc to $u$. Therefore any
path from $r$ to $u$ must end with the arc $v \to u$ of length zero, giving
$d(u) = d(v)$ (both $\infty$ if unreachable). Thus $u$ and $v$ receive
the exact same potential increment $\min\{d(v), b\}$, keeping $uv$
tight. All flipped arcs are tight and all other unmatched arcs remain
feasible by Lemma~\ref{lem:tightpath}.

\item For any perfect matching $M'$, summing $c_{uv} \ge \pi_v - \pi_u$
over all $uv \in M'$ counts every vertex once and gives
$\sum_{uv\in M'} c_{uv} \ge \sum_{v\in R} \pi_v - \sum_{u\in L} \pi_u$.
If $M$ is perfect, every edge of $M$ satisfies equality, so $M$ attains
this lower bound and is optimal.
\end{enumerate}
\end{proof}

\subsection{Matching and Newton preliminaries}
\label{subsec:matching-newton}

The primal linear program assigns a fractional value to each edge,
whereas its dual assigns a non-negative price to each vertex. Because
there are only $n$ vertices (as opposed to up to $\Theta(n^2)$ edges),
the dual variables fit comfortably in semi-streaming memory.

\begin{definition}[Bipartite matching LP and its dual]\label{def:matching-lp}
For a bipartite graph $G=(L,R,E)$ with non-negative edge weights $w_e$,
the primal and dual linear programs are
\[
\begin{aligned}
 \max_{y\ge0}\quad &\sum_{e\in E} w_e y_e
 &\qquad \text{subject to}\quad &\sum_{e\ni v}y_e\le 1 &&(v\in V),\\
 \min_{x\ge0}\quad &\sum_{v\in V} x_v
 &\qquad \text{subject to}\quad &x_u+x_v\ge w_e &&(e=uv\in E).
\end{aligned}
\]
A feasible primal vector $y$ is called a \emph{fractional matching},
and its total weight is $w^\top y = \sum_{e\in E} w_e y_e$. For any
dual vector $x$, the \emph{slack} of edge $e=uv$ is
$s_e = x_u + x_v - w_e$. We call $x$ \emph{strictly feasible} if
$x_v > 0$ for every vertex $v$ and $s_e > 0$ for every edge $e$.
An edge is \emph{tight} when $s_e = 0$.
\end{definition}

For any feasible fractional matching $y$ and any feasible dual vector $x$,
summing the edge constraints weighted by $y_e$ immediately gives weak
duality:
\[
 w^\top y
 = \sum_{e=uv} w_e y_e
 \le \sum_{e=uv} (x_u + x_v) y_e
 = \sum_{v\in V} x_v \sum_{e\ni v} y_e
 \le \sum_{v\in V} x_v .
\]
In particular, $\sum_{v\in V} x_v \ge \OPT$ for every feasible dual $x$.

The dense branch applies this LP to auxiliary edge weights at each cost
scale. We also use the following notation for the local quadratic model
of a barrier objective.

\begin{definition}[Barrier, Newton step, and Newton decrement]\label{def:newton}
A \emph{barrier} adds terms to a minimization objective that grow to
$+\infty$ as any inequality constraint approaches zero from the strictly
feasible side, keeping iterates strictly inside the feasible region.
At an interior point $x$ of a twice differentiable strictly convex
function $f$, let $g = \nabla f(x)$ be its gradient and
$H = \nabla^2 f(x)$ its Hessian (matrix of second derivatives). The local
second-order Taylor approximation
\[
 f(x + d) \approx f(x) + g^\top d + \tfrac{1}{2} d^\top H d
\]
is minimized by the \emph{Newton step} $d = -H^{-1} g$. We measure
vectors in the local norm $\|z\|_H = \sqrt{z^\top H z}$ and its dual
norm $\|z\|_{H^{-1}} = \sqrt{z^\top H^{-1} z}$. The length of the
Newton step in this norm,
\[
 \lambda = \|d\|_H = \|g\|_{H^{-1}} = \sqrt{g^\top H^{-1} g},
\]
is called the \emph{Newton decrement}. Note that minimizing the local
quadratic model reduces its value by $\frac{1}{2}\lambda^2$, so a
small Newton decrement means $x$ is close to the true minimizer.
\end{definition}

\subsection{Dense Graphs: Cost Scaling}
\label{sec:dense}

This section handles dense graphs ($m > n^{7/5}$). The assignment graph
of Algorithm~\ref{alg:assign} has $n$ vertices on each side and
$m' = 2m + n$ edges.

Starting from the empty matching and running
Lemma~\ref{lem:assignment-augmentation} $n$ times would cost
$n \cdot n^{1/3+o(1)} = n^{4/3+o(1)}$ passes. To beat this bound, we
use the bit scaling framework of Gabow and
Tarjan~\cite[\S~2]{GT89}: at each cost bit we first build a large
partial matching of size at least $n - 10n/K$ together with feasible
integer duals, and then complete the remaining at most $10n/K$ edges by
shortest path augmentations. Choosing $K = \lceil n^{2/3} \rceil$
balances the two costs to $n^{2/3+o(1)}$ passes.

\begin{definition}[Cost prefix and scale invariant]\label{def:cost-prefix}
Let $E$ be the edge set of the assignment graph with sides $L$ and $R$
and non-negative integer edge costs in $[0, W]$. Multiply every cost by
$B = 2^{\lceil\log_2(n+1)\rceil} > n$ and pad the binary representations
with leading zeros to a common bit width $B_c = O(\log(n(W+1)))$.
After reading the first $j$ most significant bits, the \emph{prefix cost}
$c_e^{(j)}$ is the integer formed by those $j$ bits (with $c_e^{(0)} = 0$).
Appending bit $b_e^{(j)} \in \{0,1\}$ gives
$c_e^{(j)} = 2c_e^{(j-1)} + b_e^{(j)}$.

For prefix costs $c_e$, the minimum cost assignment LP and its dual are
\[
\begin{array}{ll}
 \text{minimize} & \displaystyle\sum_{e\in E} c_e h_e\\
 \text{subject to} & \displaystyle\sum_{e\ni v} h_e = 1 \quad (v \in L \cup R),\\
                   & h_e \ge 0 \quad (e \in E),
\end{array}
\qquad
\begin{array}{ll}
 \text{maximize} & \displaystyle\sum_{v\in L \cup R} P_v\\
 \text{subject to} & P_u + P_v \le c_{uv} \quad (uv \in E).
\end{array}
\]
Note that changing the sign on $L$ ($\pi_u = -P_u$ for $u \in L$,
$\pi_v = P_v$ for $v \in R$) translates $P_u + P_v \le c_{uv}$ directly
into the residual potential condition $c_{uv} + \pi_u - \pi_v \ge 0$.
At the end of bit $j$, we maintain the \emph{scale invariant}: a perfect
matching $M_j$ and an integer dual vector $P^{(j)}$ feasible for
$c^{(j)}$ such that every matched edge $uv \in M_j$ has slack
$c_{uv}^{(j)} - P_u^{(j)} - P_v^{(j)} \in \{0, 1\}$. For $j = 0$, the
invariant holds trivially with $P^{(0)} = 0$ and $M_0 = M_{\rm priv}$.
\end{definition}

\paragraph{Adjusted costs for the next bit.}
When bit $b_{uv}$ arrives, the new prefix cost is $2c_{uv} + b_{uv}$.
Because every perfect matching uses each vertex exactly once,
subtracting $2(P_u + P_v)$ from every edge shifts the cost of every
perfect matching by the same constant $-2\sum_v P_v$. We therefore work
with the \emph{adjusted costs}
\[
 C_{uv} = (2c_{uv} + b_{uv}) - 2(P_u + P_v)
        = 2(c_{uv} - P_u - P_v) + b_{uv} .
\]
By the scale invariant, $C_e \ge 0$ on every edge, and on the entering
perfect matching $M_0$ we have $c_{uv} - P_u - P_v \le 1$, so
$C_e \le 3$ on every edge of $M_0$. In particular,
$\sum_{e\in M_0} C_e \le 3n$.

\paragraph{Auxiliary maximum weight matching.}
Fix an integer $1 \le K \le n$. Think of $K$ as a reward for matching
an edge, minus its adjusted cost $C_e$: define the auxiliary weight
$z_e = K - C_e$ and keep only the edges of non-negative weight
$E_+ = \{e \in E : z_e \ge 0\}$. Observe two key facts:
\begin{enumerate}[label=\arabic*.,leftmargin=1.5em,nosep]
\item Restricting $M_0$ to $E_+$ only discards edges of negative weight,
so $\sum_{e\in M_0 \cap E_+} z_e \ge \sum_{e\in M_0}(K - C_e) \ge Kn - 3n$.
\item Since every edge in $E_+$ has weight $z_e \le K$, any fractional
matching $y$ on $E_+$ with $\sum_{e\in E_+} z_e y_e \ge Kn - O(n)$ must
have total size
\[
 \sum_{e\in E_+} y_e \ge \frac{1}{K}\sum_{e\in E_+} z_e y_e \ge n - O\!\left(\frac{n}{K}\right) .
\]
\end{enumerate}
To obtain \emph{both} this large matching and feasible integer duals
for $C$, we solve a smooth barrier problem on the matching dual for
weights $z_e$.

\subsubsection{Centering and edge fractions}

At each cost scale we need the edge fractions to vanish
rapidly as the dual slack grows, so that discarding all edges of slack
$\ge 1/4$ loses almost no cardinality. We therefore replace $-\log s$
with a barrier whose derivative decays \emph{exponentially} in $s$.

\begin{definition}[Exponentially decaying barrier for one cost bit]\label{def:cost-bit-barrier}
Let $V = L \cup R$ ($|V| = 2n$) and let $\widehat x_v$ be the dual
variable for $v \in V$. Set vertex slacks $s_v = \widehat x_v$ and edge
slacks $s_e = \widehat x_u + \widehat x_v - z_e$ for $e = uv \in E_+$.
Choose a power of two $\tau = \Theta(1/\log(m' + n))$ satisfying
\begin{equation}\label{eq:tau-cond}
 \exp\!\left(\frac{1}{4\tau}\right) - 1 \ge (m' + 2n)n^3,
 \qquad
 \exp\!\left(\frac{1}{\tau}\right) - 1 > m' + 1 .
\end{equation}
Define the barrier objective over strictly positive slacks by
\[
 F(\widehat x) = \sum_{v\in V}\widehat x_v
                 + \sum_{v\in V}\phi_\tau(s_v)
                 + \sum_{e\in E_+}\phi_\tau(s_e),
 \qquad
 \phi_\tau(s) = -\tau\log\bigl(1 - e^{-s/\tau}\bigr) .
\]
Differentiating $\phi_\tau(s)$ directly gives
\[
 -\phi_\tau'(s) = f(s) := \frac{1}{e^{s/\tau} - 1},
 \qquad
 \phi_\tau''(s) = \frac{e^{s/\tau}}{\tau(e^{s/\tau} - 1)^2}
                = \frac{f(s)(1 + f(s))}{\tau} .
\]
At any strictly feasible $\widehat x$, we associate to each edge
$e \in E_+$ the fraction $y_e = f(s_e)$, which decays exponentially as
$s_e$ increases.
\end{definition}

Note that $\phi_\tau(s) > 0$ for all $s > 0$, $\phi_\tau(s) \to +\infty$
as $s \to 0^+$, and $\phi_\tau''(s) > 0$, so $F$ is strictly convex.
Appendix~\ref{app:dense} computes an approximate minimizer of $F$ in
$\softO(K)$ deterministic passes using Newton steps with box constraints.

\begin{lemma}[Computing the center at one cost bit]\label{lem:center-dense}
Let $n \ge 2$, $1 \le K \le n$, and $\eta_c = n^{-8}$. Given pass
access to the auxiliary edge stream $E_+$ with weights $0 \le z_e \le K$,
a deterministic algorithm uses $\softO(K)$ passes and $\softO(n)$ space
to return a strictly feasible vector $\widehat x \in [0, U]^{2n}$,
where $U = K + 2$, satisfying
\[
 \|\nabla F(\widehat x)\|_\infty < \eta_c .
\]
\end{lemma}

Since $\partial_v F(\widehat x) = 1 - f(s_v) - \sum_{e\ni v} f(s_e)$,
the gradient condition reads
\[
 \left|1 - f(s_v) - \sum_{e\ni v} y_e\right| < \eta_c
 \qquad (v \in V).
\]
Thus the stored $2n$ coordinates of $\widehat x$ determine all edge
fractions $y_e = f(s_e)$ on the fly during a scan.

\subsubsection{Extracting a large matching}

\begin{lemma}[Edge fractions at the approximate center]
\label{lem:dense-fractions}
Suppose $n \ge 2$, $1 \le K \le n$, and $M_0$ is a perfect matching
with $C_e \le 3$ for every $e \in M_0$. Let $\widehat x$ be the vector
returned by Lemma~\ref{lem:center-dense}. Then the edge fractions
$y_e = f(s_e)$ satisfy $\sum_{e\ni v} y_e \le 1 + \eta_c$ at every
vertex $v \in V$, and
\[
 n - \frac{5n}{K} \le \sum_{e\in E_+} y_e \le n(1 + \eta_c),
 \qquad
 \sum_{\substack{e\in E_+ \\ s_e \ge 1/4}} y_e \le n^{-3} .
\]
\end{lemma}

\begin{proof}
Write $y_v = f(s_v) > 0$ for each vertex and $g = \nabla F(\widehat x)$,
so $|g_v| < \eta_c$ for all $v$. From $g_v = 1 - y_v - \sum_{e\ni v} y_e$,
we have
\begin{equation}\label{eq:dense-vertex-eq}
 y_v + \sum_{e\ni v} y_e = 1 - g_v \le 1 + \eta_c .
\end{equation}
Dropping $y_v > 0$ gives $\sum_{e\ni v} y_e \le 1 + \eta_c$. Summing
\eqref{eq:dense-vertex-eq} over all $2n$ vertices counts each $y_v$
once and each $y_e$ twice:
\[
 \sum_{v\in V} y_v + 2\sum_{e\in E_+} y_e \le 2n(1 + \eta_c) .
\]
This immediately yields both $\sum_{e\in E_+} y_e \le n(1 + \eta_c)$
and $\sum_{v\in V} y_v + \sum_{e\in E_+} y_e \le 2n(1 + \eta_c)$.

\emph{Edges with high slack.}
Because $f$ is decreasing, any slack $s \ge 1/4$ satisfies
$f(s) \le f(1/4) = (e^{1/(4\tau)} - 1)^{-1} \le ((m' + 2n)n^3)^{-1}$ by
\eqref{eq:tau-cond}. There are at most $m' + 2n$ vertex and edge slacks
in total, so
\begin{equation}\label{eq:dense-high-slack}
 \sum_{\substack{v\in V \\ s_v \ge 1/4}} y_v
 + \sum_{\substack{e\in E_+ \\ s_e \ge 1/4}} y_e
 \le (m' + 2n) f(1/4)
 \le n^{-3} .
\end{equation}
In particular, $\sum_{e\in E_+ : s_e \ge 1/4} y_e \le n^{-3}$.

\emph{Lower bound via $M_0$.}
For every edge $uv \in M_0$, we have $C_{uv} \le 3$ and thus
$z_{uv} = K - C_{uv} \ge K - 3$. Moreover $\widehat x_u + \widehat x_v \ge z_{uv}$
holds for every $uv \in M_0$ (by strict feasibility when $uv \in E_+$,
and because $\widehat x_u, \widehat x_v > 0 > z_{uv}$ when $uv \notin E_+$).
Since $M_0$ covers each vertex of $V$ exactly once, summing over all $n$
edges of $M_0$ yields
\[
 \sum_{v\in V} \widehat x_v
 = \sum_{uv \in M_0} (\widehat x_u + \widehat x_v)
 \ge \sum_{uv \in M_0} z_{uv}
 \ge Kn - 3n .
\]
Next, substitute $z_e = \widehat x_u + \widehat x_v - s_e$ into
$\sum_{e\in E_+} z_e y_e$, collect the endpoint prices by vertex, and
replace $\sum_{e\ni v} y_e = 1 - y_v - g_v$ (and $\widehat x_v = s_v$):
\begin{align*}
 \sum_{e\in E_+} z_e y_e
 &= \sum_{v\in V} \widehat x_v \sum_{e\ni v} y_e - \sum_{e\in E_+} s_e y_e \\
 &= \sum_{v\in V} \widehat x_v (1 - y_v - g_v) - \sum_{e\in E_+} s_e y_e \\
 &= \sum_{v\in V} \widehat x_v
    - \left(\sum_{v\in V} s_v y_v + \sum_{e\in E_+} s_e y_e\right)
    - \sum_{v\in V} \widehat x_v g_v .
\end{align*}
We bound the two subtracted terms separately:
\begin{itemize}[leftmargin=1.5em,nosep]
\item For all slacks $s < 1/4$, we have $s f(s) \le \frac{1}{4} f(s)$,
so these terms sum to at most
$\frac{1}{4}(\sum_v y_v + \sum_e y_e) \le \frac{1}{2}n(1 + \eta_c)$.
\item For all slacks $s \ge 1/4$, since $\widehat x \in [0,U]^{2n}$ and
$z_e \ge 0$ on $E_+$, every slack is at most $2U$. By
\eqref{eq:dense-high-slack}, these terms sum to at most $2U n^{-3}$.
\item Finally, $|\sum_{v\in V} \widehat x_v g_v| \le 2n U \eta_c$.
\end{itemize}
Using $U = K + 2 \le n + 2 \le 2n$ and $\eta_c = n^{-8}$ (for $n \ge 2$,
$\frac{1}{2}\eta_c + 4n^{-3} + 4n^{-7} < 3/2$), the combined loss is
at most $\frac{1}{2}n(1+\eta_c) + 2Un^{-3} + 2nU\eta_c \le 2n$. Since
every $z_e \le K$, we conclude that
\[
 K\sum_{e\in E_+} y_e
 \ge \sum_{e\in E_+} z_e y_e
 \ge Kn - 3n - 2n
 = Kn - 5n .
\]
Dividing by $K$ gives $\sum_{e\in E_+} y_e \ge n - 5n/K$.
\end{proof}

\paragraph{Forest compression in one pass.}
We will apply the following theorem with unit rewards to preserve the
total size of the fractional matching on the retained edges.

\begin{theorem}[{Forest compression in one pass \cite[Proposition~4.2 and proof of Corollary~5.1]{AJJST}}]\label{thm:forest}
Let $y$ be a feasible fractional matching in a bipartite graph with $n$ vertices. Suppose each edge $e$ arrives in a stream together with its
fraction $y_e \ge 0$ and an integer reward $r_e$. In one pass using
$O(n)$ edge and vertex records, a deterministic algorithm constructs a
forest $F \subseteq \{e : y_e > 0\}$ supporting a fractional matching
with the same vertex sums as $y$ and at least its total reward. After
the scan it recovers, in the same space, an integral matching
$M \subseteq F$ such that
\[
 \sum_{e\in M} r_e \ge \sum_{e\in E} r_e y_e .
\]
\end{theorem}

The idea behind Theorem~\ref{thm:forest} is simple: as edges arrive,
keep only edges with positive fraction. Whenever the stored edges form
a cycle (which is necessarily even because the graph is bipartite),
alternately add and subtract a common value around the cycle in the
direction that does not decrease the total reward, stopping as soon as
an edge's fraction hits zero. Deleting that edge breaks the cycle
without changing any vertex sum. At the end of the scan, the surviving
edges form a forest of at most $n-1$ edges, and an integral matching of maximum reward on that forest can be computed in memory by standard
tree dynamic programming.

We now discard all edges with $s_e \ge 1/4$, scale the remaining
fractions by $1/(1+\eta_c)$ so they form a feasible fractional matching,
and feed them to forest compression with unit rewards. Rounding left
coordinates down and right coordinates up turns $\widehat x$ into
integer duals that are feasible on the \emph{entire} assignment graph
and have slack $0$ or $1$ on every matched edge.

\begin{framed}
\small
\setlength{\parindent}{0pt}
\algcaption{\textsc{RoundMatching}}
\label{alg:roundmatch}\par
\textbf{Input:} The approximate center $\widehat x$ from
Lemma~\ref{lem:center-dense}, tolerance $\eta_c = n^{-8}$, parameters
$K, \tau, n, m'$, and pass access to the adjusted assignment costs $C_e$.\par
\textbf{Output:} A partial matching $M$, integer assignment duals $p$
feasible for $C$, and cost discounts $D_e \in \{0, 1\}$ supported on $M$.\par
\smallskip
\begin{enumerate}[label=\arabic*.,ref=\arabic*,leftmargin=1.5em,topsep=3pt,itemsep=3pt,parsep=0pt]
\item \textbf{Extract a large matching using edges with low slack.}
Scan the assignment edges. For each $e = uv$, compute $z_e = K - C_e$
and keep $e$ only if $z_e \ge 0$ and
$s_e = \widehat x_u + \widehat x_v - z_e < 1/4$. Pass the fraction
$u_e = f(s_e)/(1 + \eta_c)$ with unit reward $r_e = 1$ to the forest
compression routine of Theorem~\ref{thm:forest}, storing $C_e$ alongside
each retained forest edge. Recover the integral matching $M$ after the
scan.
\item \textbf{Round the dual variables in opposite directions.}
Set $q_u = \lfloor \widehat x_u \rfloor$ for every $u \in L$ and
$q_v = \lceil \widehat x_v \rceil$ for every $v \in R$. Define the
assignment duals by $p_u = K - q_u$ ($u \in L$) and $p_v = -q_v$
($v \in R$).
\item \textbf{Record unit discounts on $M$.}
Set $D_e = C_e - p_u - p_v$ for every $e = uv \in M$, and $D_e = 0$ for
all other edges. Return $(M, p, D)$.
\end{enumerate}
\end{framed}

\begin{lemma}[Rounding the edge fractions]\label{lem:dense-partial}
Under the assumptions of Lemma~\ref{lem:dense-fractions},
Algorithm~\ref{alg:roundmatch} uses one pass and $\softO(n)$ space. It
returns a matching $M$ with $|M| \ge n - 10n/K$ and integer duals $p$
feasible for $C$ such that every edge $uv \in M$ has slack
$C_{uv} - p_u - p_v \in \{0, 1\}$. Consequently $p$ is feasible for
$\widehat C = C - D$, and every edge of $M$ is tight for $\widehat C$.
\end{lemma}

\begin{proof}
\emph{Matching size.}
By Lemma~\ref{lem:dense-fractions}, every vertex has
$\sum_{e\ni v} u_e \le \frac{1}{1+\eta_c}\sum_{e\ni v} y_e \le 1$, so
$u$ is a feasible fractional matching supported on
$S = \{e \in E_+ : s_e < 1/4\}$. How much total fraction did we lose
relative to $\sum_{e\in E_+} y_e \ge n - 5n/K$? Discarding edges
outside $S$ loses at most $n^{-3}$, and dividing by $1 + \eta_c$ loses
at most $\frac{\eta_c}{1+\eta_c}\sum_{e\in E_+} y_e \le n\eta_c$ (using
$\sum_{e\in E_+} y_e \le n(1+\eta_c)$). For $n \ge 2$ and
$\eta_c = n^{-8}$, the combined loss is $n^{-3} + n^{-7} < 1$.
Therefore Theorem~\ref{thm:forest} with unit rewards returns an integral
matching $M \subseteq S$ of size
\[
 |M| \ge \sum_{e\in S} u_e \ge n - \frac{5n}{K} - 1 \ge n - \frac{10n}{K},
\]
where the last inequality uses $K \le n$ (so $1 \le n/K$).

\emph{Dual feasibility and $\{0,1\}$ slacks on $M$.}
On \emph{every} assignment edge $uv \in E$ (including edges with
$z_{uv} < 0$), we have $\widehat x_u + \widehat x_v \ge z_{uv}$.
Because $q_u = \lfloor \widehat x_u \rfloor$ satisfies
$\widehat x_u - 1 < q_u \le \widehat x_u$ and
$q_v = \lceil \widehat x_v \rceil$ satisfies
$\widehat x_v \le q_v < \widehat x_v + 1$, adding the two inequalities
gives
\[
 \widehat x_u + \widehat x_v - 1
 < q_u + q_v
 < \widehat x_u + \widehat x_v + 1 .
\]
From the left inequality, $q_u + q_v > z_{uv} - 1$. Since both
$q_u + q_v$ and $z_{uv} = K - C_{uv}$ are integers, this forces
$q_u + q_v \ge z_{uv}$. Substituting $p_u = K - q_u$ and $p_v = -q_v$
yields
\[
 C_{uv} - p_u - p_v
 = C_{uv} - (K - q_u) + q_v
 = q_u + q_v - z_{uv} \ge 0 .
\]
Thus $p$ is feasible for $C$ on the entire assignment graph. On any
matched edge $uv \in M$, we also know
$s_{uv} = \widehat x_u + \widehat x_v - z_{uv} < 1/4$, so the right
inequality gives
\[
 C_{uv} - p_u - p_v
 = q_u + q_v - z_{uv}
 < s_{uv} + 1
 < \frac{5}{4} .
\]
Being a non-negative integer strictly below $5/4$, this slack must lie
in $\{0, 1\}$. Subtracting $D_e = C_e - p_u - p_v$ on each $e \in M$
reduces the slack of every matched edge to $0$ while leaving every
other edge untouched, so $p$ is feasible for $\widehat C = C - D$ and
every edge of $M$ is tight for $\widehat C$.

\emph{Passes and space.}
Step~1 requires a single pass and $O(n)$ records by
Theorem~\ref{thm:forest}. Since the costs $C_e$ of the matched edges
are stored with the forest, Steps~2--3 run in memory with no extra pass.
(Appendix~\ref{app:forest-dense} verifies that the implementation uses $\softO(n)$ space.)
\end{proof}

\subsubsection{Completing each cost scale}

We now hold the discounted costs $\widehat C = C - D$ fixed, augment
$M$ to a perfect matching via at most $10n/K$ calls to
Algorithm~\ref{alg:path}, and finally restore the unit discounts $D$ to
recover the scale invariant for the next bit.

\begin{framed}
\small
\setlength{\parindent}{0pt}
\algcaption{\textsc{CostScale}}
\label{alg:dense}\par
\textbf{Input:} Pass access to the assignment edge stream, its private
perfect matching $M_{\rm priv}$, and an integer $1 \le K \le n$.\par
\textbf{Output:} A minimum cost perfect assignment.\par
\smallskip
\begin{enumerate}[label=\arabic*.,ref=\arabic*,leftmargin=1.5em,topsep=3pt,itemsep=3pt,parsep=0pt]
\item \textbf{Initialize.}
Multiply all assignment costs by $B = 2^{\lceil\log_2(n+1)\rceil}$. Let
$B_c$ be the binary width of the maximum scaled cost ($B_c = 0$ if all
costs are zero), and pad all scaled costs with leading zeros to width
$B_c$. Set $c_e^{(0)} = 0$, $P^{(0)} = 0$, and $M_0 = M_{\rm priv}$.
\item \textbf{Process bits $j = 1, \ldots, B_c$ from most to least significant.}
Let $b_e^{(j)} \in \{0,1\}$ be bit $j$ of the scaled cost of $e$.
\begin{enumerate}[label=(\alph*),leftmargin=1.6em,topsep=2pt,itemsep=3pt]
\item \textbf{Build a large partial matching.}
During each scan, compute on the fly
\[
 c_e^{(j)} = 2c_e^{(j-1)} + b_e^{(j)},
 \qquad
 C_e = c_e^{(j)} - 2\bigl(P_u^{(j-1)} + P_v^{(j-1)}\bigr),
 \qquad
 z_e = K - C_e .
\]
On $E_+ = \{e : z_e \ge 0\}$, compute $\widehat x$ via
Lemma~\ref{lem:center-dense} and run \textsc{RoundMatching}
(Algorithm~\ref{alg:roundmatch}) to obtain $(M, p, D)$.
\item \textbf{Complete the matching.}
Set $\widehat C = C - D$, and convert $p$ to residual potentials by
$\pi_u = -p_u$ ($u \in L$) and $\pi_v = p_v$ ($v \in R$). While $M$ is
imperfect, run \textsc{TightPath} (Algorithm~\ref{alg:path}) from the
unmatched left vertices to the unmatched right vertices on the residual
graph with costs $\widehat C$, halting with failure before exceeding
$\min\{n, \lfloor 10n/K \rfloor\}$ searches at this bit. Flip the
returned path in $M$, keep the updated potentials $\pi$, and propagate
any failure signal.
\item \textbf{Restore the scale invariant.}
Set $M_j = M$, convert the final potentials back via $p'_u = -\pi_u$
($u \in L$) and $p'_v = \pi_v$ ($v \in R$), and update
$P^{(j)} = 2P^{(j-1)} + p'$. Normalize the signed potentials
$(-P^{(j)}_L, P^{(j)}_R)$ using the gap cap $1 + \max_e c_e^{(j)}$ as
in Step~1 of Algorithm~\ref{alg:path}, and convert back to $P^{(j)}$.
\end{enumerate}
\item Return $M_{B_c}$.
\end{enumerate}
\end{framed}

\begin{theorem}[Pass bound in terms of the number of vertices]\label{thm:dense}
For $n \ge 2$ and any integer $1 \le K \le n$, Algorithm~\ref{alg:dense}
computes a minimum cost perfect assignment with high probability using
$\softO(n)$ space and $\softO(K) + n^{4/3+o(1)}/K$ passes. In particular,
setting $K = \lceil n^{2/3} \rceil$ gives $n^{2/3+o(1)}$ passes.
\end{theorem}

\begin{proof}
\emph{Correctness assuming all shortest path calls succeed.}
We verify the scale invariant by induction on $j$. For $j = 0$,
$c^{(0)} = 0$ and $P^{(0)} = 0$, so the invariant holds on $M_0 = M_{\rm priv}$.
Assume it holds after bit $j - 1$. Then at bit $j$,
$C_e = 2(c_e^{(j-1)} - P_u^{(j-1)} - P_v^{(j-1)}) + b_e^{(j)} \ge 0$
everywhere and $C_e \le 2(1) + 1 = 3$ on $M_{j-1}$. Lemmas~\ref{lem:center-dense}
and~\ref{lem:dense-partial} therefore apply and produce $(M, p, D)$ with
$n - |M| \le 10n/K$, $D_e \in \{0,1\}$ on $M$ (and $D_e = 0$ elsewhere),
and $p$ feasible for $\widehat C = C - D$ with every edge of $M$ tight.

Since $M_{\rm priv}$ is a perfect matching,
Lemma~\ref{lem:assignment-augmentation} guarantees that each call to
Algorithm~\ref{alg:path} increases $|M|$ by one while maintaining
feasibility and tightness for $\widehat C$. Thus Step~2(b) finishes
within $\min\{n, \lfloor 10n/K \rfloor\}$ searches, yielding a perfect
matching $M_j$ and an integer dual $p'$ feasible for $\widehat C$ under
which every edge of $M_j$ is tight. For every edge $e = uv \in E$,
setting $P^{(j)} = 2P^{(j-1)} + p'$ gives
\[
 c_e^{(j)} - P_u^{(j)} - P_v^{(j)}
 = C_e - p'_u - p'_v
 = (\widehat C_e - p'_u - p'_v) + D_e .
\]
Because $\widehat C_e - p'_u - p'_v \ge 0$ and $D_e \ge 0$, $P^{(j)}$ is
feasible for $c^{(j)}$. On every edge of $M_j$, tightness gives
$\widehat C_e - p'_u - p'_v = 0$, so the slack equals $D_e \in \{0,1\}$.
In Step~2(c), the gap cap $1 + \max_e c_e^{(j)}$ strictly exceeds
$\max_e c_e^{(j)}$; hence by the proof of Lemma~\ref{lem:tightpath},
normalizing $(-P^{(j)}_L, P^{(j)}_R)$ preserves both feasibility and
the $\{0, 1\}$ slacks on $M_j$. This restores the scale invariant for
bit $j$.

At the final scale $j = B_c$, every edge has scaled cost
$c_e^{(B_c)} = B c_e^{\rm orig}$ (if $B_c = 0$, all costs are zero and
$M_0$ is already optimal). Summing the $\{0,1\}$ slacks over the $n$
edges of $M_{B_c}$ and comparing against any optimal assignment $M^*$
via weak duality yields
\[
 \sum_{e\in M_{B_c}} c_e^{(B_c)} - \sum_{e\in M^*} c_e^{(B_c)}
 \le \sum_{e\in M_{B_c}} c_e^{(B_c)} - \sum_{v\in L\cup R} P_v^{(B_c)}
 = \sum_{e\in M_{B_c}} \bigl(c_e^{(B_c)} - P_u^{(B_c)} - P_v^{(B_c)}\bigr)
 \le n < B .
\]
Since both total costs are integer multiples of $B > n$ (the
divisibility criterion of Bertsekas~\cite{Bertsekas79} and Gabow and
Tarjan~\cite[Lemma~2.1]{GT89}), they must be equal. Dividing by $B$
proves that $M_{B_c}$ is an exact minimum cost perfect assignment.

\emph{Failure probability.}
Using Theorem~\ref{thm:hlm} with failure probability at most
$n^{-a-2}$ per call~\cite[\S~3]{HLM} and fresh randomness on each
of the at most $n B_c$ calls, a union bound over the first incorrect
call gives failure probability at most $n B_c \cdot n^{-a-2} \le n^{-a}$
for sufficiently large $n$, since $B_c = O(\log n)$.

\emph{Passes and space.}
Finding $B_c$ takes one scan. Each of the $B_c = O(\log n)$ bits uses
$\softO(K)$ passes for centering (Lemma~\ref{lem:center-dense}), one
pass for rounding (Lemma~\ref{lem:dense-partial}), and at most
\begin{equation}\label{eq:dense-search-budget}
 \min\{n, \lfloor 10n/K \rfloor\}
\end{equation}
shortest path searches. Because normalization at the end of bit $j - 1$
bounds $|P_v^{(j-1)}| \le 2n(1 + \max_e c_e^{(j-1)})$, the costs $C_e$
and $\widehat C_e$ remain polynomially bounded integers. Each search
therefore takes $n^{1/3+o(1)}$ passes and $\softO(n)$ space by
Lemmas~\ref{lem:physical-pass} and~\ref{lem:tightpath}. Summing over
$B_c = O(\log n)$ bits yields
\[
 O(1) + B_c\left(\softO(K) + \min\{n, \lfloor 10n/K \rfloor\}\,n^{1/3+o(1)}\right)
 = \softO(K) + \frac{n^{4/3+o(1)}}{K}
\]
passes. Balancing the two terms with $K = \lceil n^{2/3} \rceil$ gives
$n^{2/3+o(1)}$ passes. Only the vertex variables, the current matching,
and the $O(n)$ discounts $D$ are stored between subroutines, reusing
$\softO(n)$ workspace throughout (see \S~\ref{sec:combine}
for execution limits and Appendix~\ref{app:precision} for details of the bit complexity).
\end{proof}

\subsection{Sparse Graphs: Flow IPM and Repair}
\label{sec:physical-repair}

For sparse graphs ($n < m \le n^{7/5}$), we work directly with the full
integer costs of the assignment network from \S~\ref{sec:paths},
adapting the offline electrical flow framework of Cohen, M\k{a}dry,
Sankowski, and Vladu~\cite[Algorithm~3 in the full version]{CMSV} to
the semi-streaming model. The strategy has three stages:
\begin{enumerate}[label=\arabic*.,leftmargin=1.5em,nosep]
\item Run a flow interior point method (IPM) starting from half a unit
of flow on every arc, driving the optimality error to $M^{-10}$ while
allowing vertex demands to drift by only $\softO(m^{1/7})$ units.
\item Round the potentials and fractional flow to an integral flow
$\bar h$ that is already optimal for its own divergence $B\bar h$, with
$\|\sigma - B\bar h\|_1 = \softO(m^{1/7})$ and only $O(n + m^{1/7})$
occupied arcs (which fit in memory).
\item Repair the remaining $\softO(m^{1/7})$ units of demand error one
unit at a time using shortest paths in the residual graph.
\end{enumerate}

\subsubsection{Starting with half a unit on every arc}

Let $E_0$ be the directed assignment arcs from left to right, and let
the target divergence vector $\sigma$ be $+1$ on every left vertex and
$-1$ on every right vertex. An integral unit capacity flow with
$Bh = \sigma$ is precisely a perfect matching.

\begin{definition}[Flow LP and approximation errors]\label{def:errors}
For a directed network with unit capacity arcs $E$, costs $c$,
incidence matrix $B$, and target divergences $\sigma$, the minimum cost
flow LP is
\[
 \min_{h\in[0,1]^E} c^\top h
 \qquad\text{subject to}\qquad Bh = \sigma .
\]
Given vertex potentials $\pi$, the forward reduced cost of arc
$e = (u,v)$ is $r_e = c_e + \pi_u - \pi_v$. Writing $x_+ = \max\{x, 0\}$,
we measure the feasibility and optimality errors of a pair $(h, \pi)$ by
the \emph{demand error} $D_h$ and \emph{complementary slackness error}
$\Gamma(h, \pi)$:
\[
 D_h = \|\sigma - Bh\|_1,
 \qquad
 \Gamma(h, \pi) = \sum_{e\in E}\bigl[(r_e)_+ h_e + (-r_e)_+(1 - h_e)\bigr] .
\]
\end{definition}

Why is $\Gamma(h, \pi)$ the right measure of optimality? On an arc
$e$ with $r_e > 0$, decreasing $h_e$ saves reduced cost, so an optimal
flow sets $h_e = 0$; the quantity $r_e h_e$ measures how far $h_e$ is
from $0$ weighted by its reduced cost. Similarly, when $r_e < 0$,
$(-r_e)(1 - h_e)$ measures how far $h_e$ is from $1$. When $r_e = 0$,
any $h_e \in [0, 1]$ is compatible with optimality and contributes zero
to $\Gamma$.

An interior point method needs a starting flow strictly inside $(0,1)^E$
that satisfies $Bh = \sigma$. Setting $h_e = 1/2$ on every arc places
$h$ strictly in the interior, but a vertex $v$ may then have net
outflow $(\deg^+_{E_0}(v) - \deg^-_{E_0}(v))/2 \ne \sigma_v$. We fix
all vertex balances at once by routing every discrepancy to a single
auxiliary vertex $z$ with high penalty costs.

\begin{definition}[Augmented network]\label{def:aug}
Add one auxiliary vertex $z$ with target divergence $\sigma_z = 0$.
For each assignment vertex $v$, set
\[
 k_v = 2\sigma_v - \bigl(\deg^+_{E_0}(v) - \deg^-_{E_0}(v)\bigr) .
\]
If $k_v > 0$, add $k_v$ parallel unit capacity \emph{penalty arcs}
$v \to z$; if $k_v < 0$, add $-k_v$ parallel unit capacity penalty arcs
$z \to v$. Give every penalty arc cost $C_z = 1 + \sum_{e\in E_0}|c_e|$.
(Omit $z$ if all $k_v = 0$.) Let $N$ and $M$ denote the numbers of
vertices and arcs in this augmented network.
\end{definition}

At every assignment vertex $v$, the initial flow $h = \ones/2$ has
divergence
$(\deg^+_{E_0}(v) - \deg^-_{E_0}(v))/2 + k_v/2 = \sigma_v$.
At $z$, its divergence is
$-\frac{1}{2}\sum_v k_v = -\sum_v \sigma_v + \frac{1}{2}\sum_v(\deg^+_{E_0}(v) - \deg^-_{E_0}(v)) = 0 = \sigma_z$.
Thus $B(\ones/2) = \sigma$ holds everywhere. Because $C_z$ strictly
exceeds the total cost of the feasible assignment $M_{\rm priv}$ consisting of private edges (extended by zero on all penalty arcs), no optimal
integral flow with $Bh = \sigma$ uses any penalty arc. One scan
computes all degrees and $C_z$; subsequent scans regenerate the penalty
arcs on the fly from their endpoints and copy indices. Finally,
$\sum_v |k_v| \le 2\|\sigma\|_1 + 2|E_0|$, so $N = O(n)$ and
$M = O(m + n)$.

\subsubsection{Computing a fractional flow for rounding}
\label{sec:cmsv-branch}

Starting from $h = \ones/2$, our flow IPM maintains only the vertex
potentials $\pi$, a scalar barrier parameter $\mu$, and a small
dictionary of barrier weights $(a_e, b_e)$ for arcs whose weights have
changed from their defaults. During any scan, each arriving arc's
fraction $h_e \in (0, 1)$ is uniquely determined by solving a single
monotone equation in its endpoint potentials and weights. Appendix~\ref{app:flow}
gives the complete algorithm and analysis in exact arithmetic, and
Appendix~\ref{app:flow-precision} gives its finite precision
implementation, establishing the following theorem.

\begin{theorem}[Unit capacity flows with approximate demands]\label{thm:flow}
Consider a directed network with $M \ge 2$ unit capacity arcs on $N$
nonisolated vertices and integer costs of magnitude $M^{O(1)}$, where
parallel arcs are allowed and each arc carries a stable $O(\log M)$-bit
label. Let $d^0 = B(\ones/2)$. For any parameter $0 \le \eta \le 1/14$,
a deterministic streaming algorithm uses $\softO(M^{1/2-\eta})$ passes
and $\softO(N + M^{1/2+3\eta})$ space. It returns potentials $\pi$ and a
compact representation from which each coordinate of a flow
$h \in (0,1)^M$ can be evaluated on the fly during a scan, satisfying
\begin{align}
 \|Bh - d^0\|_1 &= \softO(M^{6\eta}), \label{eq:cmsv-final-b}\\
 \Gamma(h, \pi) &\le M^{-10}. \label{eq:cmsv-final-c}
\end{align}
(The exponent $10$ may be replaced by any fixed constant.)
\end{theorem}

On our augmented network, $d^0 = \sigma$. Choosing $\eta = 1/42$ yields
$\softO(M^{10/21})$ passes, $\softO(M^{1/7})$ demand error, and a
weight dictionary of $\softO(M^{4/7})$ entries.

\subsubsection{Rounding the flow and its potentials}

We now turn the fractional flow $h$ and real potentials $\pi$ into an
integral flow $\bar h$ and \emph{integer} potentials $\bar\pi$ that are
residually feasible, without significantly increasing the demand error.

Why not simply set $h_e = 0$ whenever $r_e > 0$? If $r_e$ is tiny (say
$10^{-100}$), then $r_e h_e$ can be tiny even when $h_e = 1/2$, so
rounding $h_e$ to $0$ could perturb vertex demands substantially. We
prevent this by first shifting all potentials by a common constant
$\theta$ so that every $\pi_v + \theta$ stays at distance at least
$1/(8N)$ from every integer, and then taking floors
$\bar\pi_v = \lfloor \pi_v + \theta \rfloor$. Because a common shift
does not change potential differences, every arc with nonzero integer
reduced cost $\bar r_e = c_e + \bar\pi_u - \bar\pi_v$ is guaranteed to
have $|r_e| \ge 1/(4N)$ in the original potentials. Thus snapping
$\bar r_e > 0$ arcs to $0$ and $\bar r_e < 0$ arcs to $1$ changes total
flow by at most $4N\Gamma(h,\pi) \ll 1$.

Only arcs with $\bar r_e = 0$ still carry fractional flow. To round
them to integers without letting rounding errors pile up at a vertex,
we temporarily attach a dummy vertex $t$ absorbing every current vertex
discrepancy $d_v = \sigma_v - (Bh^0)_v$, making all divergences
integers, and then run costed cycle cancellation in one pass (with cost $1$
on temporary arcs and $0$ elsewhere). When no fractional cycles remain,
every arc must be integral, and deleting $t$ leaves demand error at
most $\sum_v |d_v|$.

\begin{framed}
\small
\setlength{\parindent}{0pt}
\algcaption{\textsc{RoundFlow}}
\label{alg:roundflow}\par
\textbf{Input:} The augmented network, target $\sigma$, potentials
$\pi$, and fractions $h_e$ computed on demand from Theorem~\ref{thm:flow}.\par
\textbf{Output:} Integer potentials $\bar\pi$ and the occupied arcs of
an integral flow $\bar h$.\par
\smallskip
\begin{enumerate}[label=\arabic*.,ref=\arabic*,leftmargin=1.5em,topsep=3pt,itemsep=2pt,parsep=0pt]
\item \textbf{Shift and round potentials.}
In memory, test $\theta_j = j/(2N)$ for $j = 0, 1, \ldots, N$. Choose
the first $\theta_j$ such that $\operatorname{dist}(\pi_v + \theta_j, \mathbb{Z}) \ge 1/(8N)$
for every vertex $v$, and set $\bar\pi_v = \lfloor \pi_v + \theta_j \rfloor$.
\item \textbf{Fix arcs with nonzero reduced cost.}
Scan the arcs. Compute $\bar r_e = c_e + \bar\pi_u - \bar\pi_v$. Set
$h_e^0 = 0$ if $\bar r_e > 0$, $h_e^0 = 1$ if $\bar r_e < 0$, and
$h_e^0 = h_e$ if $\bar r_e = 0$. Accumulate $d = \sigma - Bh^0$ in memory.
\item \textbf{Cancel fractional cycles with a temporary vertex $t$.}
Regenerate $h^0$ in a second scan, and append at the end one temporary
arc per vertex $v$: $v \to t$ with flow $d_v$ if $d_v > 0$, or $t \to v$
with flow $-d_v$ if $d_v < 0$. Give temporary arcs cost $1$ and all
other arcs cost $0$. Keep each arc between $\lfloor h^{\rm in} \rfloor$
and $\lceil h^{\rm in} \rceil$, freeze integral arcs, insert fractional
arcs into a forest, and cancel every cycle in a direction that does not
increase total temporary flow until at least one arc becomes integral.
\item \textbf{Delete $t$.}
Remove $t$ and its temporary arcs. Return $\bar\pi$ and the list of
occupied assignment and penalty arcs of the resulting integral flow
$\bar h$.
\end{enumerate}
\end{framed}

\begin{lemma}[Integral rounding with small demand error]\label{lem:repair}
On the network of Definition~\ref{def:aug}, let $(h, \pi)$ satisfy
$D_h \le D$ (for some $D \ge 1$) and $\Gamma(h, \pi) \le M^{-10}$. In $O(1)$ passes and
$\softO(N + D)$ space, Algorithm~\ref{alg:roundflow} returns integer
potentials $\bar\pi$ and an integral unit capacity flow $\bar h$ whose
residual arcs all have non-negative reduced cost under $\bar\pi$. Its
demand error satisfies $\|\sigma - B\bar h\|_1 = O(D)$, and its
number of occupied arcs is at most $N + 3\|\sigma - B\bar h\|_1 = O(N + D)$.
\end{lemma}

Appendix~\ref{app:rounding} proves Lemma~\ref{lem:repair} in full
detail, including why the number of occupied penalty and assignment
arcs stays $O(N + D)$ throughout rounding and repair. By Part~2 of
Lemma~\ref{lem:residual-decomposition}, $\bar h$ already has minimum
cost among all flows with divergence $B\bar h$.

\subsubsection{Repairing the remaining integer demands}

Let $\Delta = \sigma - Bh$ for the current integral flow (initially
$h = \bar h$). A vertex $s$ with $\Delta_s > 0$ needs more net outflow,
while a vertex $w$ with $\Delta_w < 0$ needs less. Sending one unit
along any shortest residual path from $s$ to $w$ changes only $\Delta_s$
(down by $1$) and $\Delta_w$ (up by $1$), reducing $\|\Delta\|_1$ by
exactly $2$ while preserving feasible residual potentials. Note that
$s$ and $w$ can lie on the same side of the bipartition (or be $z$).

\begin{framed}
\small
\setlength{\parindent}{0pt}
\algcaption{\textsc{RepairFlow}}
\label{alg:repair}\par
\textbf{Input:} The integral flow $\bar h$ and feasible integer
potentials $\bar\pi$ from Algorithm~\ref{alg:roundflow}.\par
\textbf{Output:} A minimum cost perfect assignment.\par
\smallskip
\begin{enumerate}[label=\arabic*.,ref=\arabic*,leftmargin=1.5em,topsep=3pt,itemsep=2pt,parsep=0pt]
\item Initialize $(h, \pi) = (\bar h, \bar\pi)$ and $\Delta = \sigma - Bh$.
Set the search budget to $T_s = \sum_v \max\{\Delta_v, 0\} = \|\Delta\|_1 / 2$.
\item If $\Delta = 0$, return the occupied arcs in $E_0$. Otherwise pick
the first vertex $s$ with $\Delta_s > 0$. If no searches remain, signal
failure; otherwise charge one search and call \textsc{TightPath}
(Algorithm~\ref{alg:path}) from $\{s\}$ to $\{w : \Delta_w < 0\}$.
Propagate any failure signal.
\item Let $w$ be the destination of the returned path. Update $\pi$ to
the returned potentials, augment $h$ by one unit along the path
(occupying forward arcs and emptying reverse arcs), decrement $\Delta_s$
by $1$, increment $\Delta_w$ by $1$, and return to Step~2.
\end{enumerate}
\end{framed}

\begin{proposition}[Exact demand repair]\label{prop:sssp}
From the state produced by Lemma~\ref{lem:repair},
Algorithm~\ref{alg:repair} recovers a minimum cost perfect assignment
with high probability in $O(D)\,N^{1/3+o(1)}$ passes and
$\softO(N + D)$ space.
\end{proposition}

\begin{proof}
Let $h^\star$ be the assignment $M_{\rm priv}$ consisting of private edges, extended
by zero on all penalty arcs. Then $B h^\star - B h = \sigma - B h = \Delta$.
By Part~1 of Lemma~\ref{lem:residual-decomposition}, the residual arcs
where $h$ and $h^\star$ differ decompose into cycles and simple paths,
with $\Delta_s > 0$ paths starting at the chosen vertex $s$ and ending
at vertices with negative $\Delta_w$. Hence a target is always reachable
from $s$.

By Lemma~\ref{lem:tightpath}, each correct call to Algorithm~\ref{alg:path}
returns a path whose arcs are tight under the updated feasible
potentials, so augmenting along the path preserves residual feasibility
and decreases $\|\Delta\|_1$ by exactly $2$. Since
$\sum_v \Delta_v = 0$, exactly $T_s = \|\sigma - B\bar h\|_1 / 2 = O(D)$
correct searches reach $\Delta = 0$ (i.e., $Bh = \sigma$). By Part~2 of
Lemma~\ref{lem:residual-decomposition}, the final flow $h$ has minimum
cost among all flows with divergence $\sigma$. Because every penalty
arc has cost $C_z > \sum_{e\in E_0} |c_e|$, no penalty arc can be
occupied in an integral optimum, so the occupied arcs of $E_0$ form a
minimum cost perfect assignment.

For parallel penalty arcs between $v$ and $z$, we store only the total
count and the occupied labels; in each scan, at most one available
forward arc and one available reverse arc (the first eligible label)
need be emitted, since all parallel copies share the same cost and
endpoints. Each residual scan takes one input pass by
Lemma~\ref{lem:physical-pass}, and the bound on the number of occupied arcs from
Appendix~\ref{app:rounding} continues to hold after every augmentation
because residual feasibility is maintained and $\|\Delta\|_1$ strictly
decreases. Thus the occupied list, path, and search workspace fit in
$\softO(N + D)$ space. All calls are correct with high probability
by the union bound in \S~\ref{sec:combine}.
\end{proof}

\begin{framed}
\small
\setlength{\parindent}{0pt}
\algcaption{\textsc{SparseAssignment}}
\label{alg:sparse}\par
\textbf{Input:} Pass access to the assignment graph, its private
matching $M_{\rm priv}$, and a parameter $0 \le \eta \le 1/14$.\par
\textbf{Output:} A minimum cost perfect assignment.\par
\smallskip
\begin{enumerate}[label=\arabic*.,ref=\arabic*,leftmargin=1.5em,topsep=3pt,itemsep=2pt,parsep=0pt]
\item In one scan, compute vertex degrees and $C_z$ to define the
augmented network of Definition~\ref{def:aug}.
\item Run the flow IPM of Theorem~\ref{thm:flow} from $h = \ones/2$,
retaining its potentials and weight dictionary.
\item Run \textsc{RoundFlow} (Algorithm~\ref{alg:roundflow}) to obtain
an integral flow $\bar h$ and feasible integer potentials $\bar\pi$.
\item Run \textsc{RepairFlow} (Algorithm~\ref{alg:repair}) and return
the resulting assignment.
\end{enumerate}
\end{framed}

\begin{corollary}[Pass and space bounds for the sparse branch]\label{cor:sparse}
On an augmented network with $N$ vertices and $M$ arcs,
Algorithm~\ref{alg:sparse} uses $\softO(N + M^{1/2+3\eta})$ space and
\[
 \softO(M^{1/2-\eta}) + \softO(M^{6\eta})\,N^{1/3+o(1)}
\]
passes, returning a minimum cost perfect assignment with high probability.
\end{corollary}

\begin{proof}
Theorem~\ref{thm:flow} gives the first pass term $\softO(M^{1/2-\eta})$
and a space bound of $\softO(N + M^{1/2+3\eta})$, with demand error
$D = \softO(M^{6\eta})$ and $\Gamma(h, \pi) \le M^{-10}$.
Lemma~\ref{lem:repair} rounds the flow in $O(1)$ passes and yields the
search budget
\begin{equation}\label{eq:sparse-search-budget}
 T_s = \tfrac{1}{2}\|\sigma - B\bar h\|_1 = \softO(M^{6\eta}) .
\end{equation}
Proposition~\ref{prop:sssp} then gives the second pass term and
optimality. Since $\eta \le 1/14$ implies $6\eta \le 1/2 + 3\eta$, the
rounding and repair steps together use $\softO(N + M^{1/2+3\eta})$
space. (Appendix~\ref{app:sparse-handoff} verifies the bounded precision
handoff from Theorem~\ref{thm:flow} to Algorithm~\ref{alg:roundflow}.)
\end{proof}

\subsection{Combining the Branches}
\label{sec:combine}

The exponents in Theorem~\ref{thm:fast} come from three elementary
linear equations:
\begin{enumerate}[label=\arabic*.,leftmargin=1.5em,nosep]
\item \emph{Dense branch (Theorem~\ref{thm:dense}):} Balancing the
centering passes $\softO(K)$ against the augmentation passes
$(n/K) n^{1/3+o(1)}$ sets $K = n^{4/3}/K$, giving $K = n^{2/3}$ and
$n^{2/3+o(1)}$ passes.
\item \emph{Sparse branch (Corollary~\ref{cor:sparse}):} When $n < m$,
we have $N = O(n) < O(m) = M$, so $N^{1/3+o(1)} \le m^{1/3+o(1)}$.
Balancing the IPM passes $\softO(m^{1/2-\eta})$ against the repair
passes $m^{6\eta + 1/3 + o(1)}$ solves
\[
 \frac{1}{2} - \eta = 6\eta + \frac{1}{3}
 \quad\Longrightarrow\quad
 7\eta = \frac{1}{6}
 \quad\Longrightarrow\quad
 \eta = \frac{1}{42},
\]
which gives pass exponent $1/2 - 1/42 = 10/21$, demand error
$\softO(m^{6/42}) = \softO(m^{1/7})$, and IPM dictionary space
$\softO(m^{1/2 + 3/42}) = \softO(m^{4/7})$.
\item \emph{Crossover between sparse and dense:} Setting
$m^{10/21} = n^{2/3}$ yields $m = n^{(2/3)(21/10)} = n^{7/5}$.
Throughout $m \le n^{7/5}$, the sparse IPM dictionary uses
$\softO(m^{4/7}) \le \softO(n^{4/5}) \le \softO(n)$ space, fitting
comfortably in semi-streaming memory.
\end{enumerate}
When $m \le n$ (or $n$ is below a fixed constant threshold $n_0$), the
entire graph fits in memory during the first scan and is solved locally
without further passes.

\begin{framed}
\small
\setlength{\parindent}{0pt}
\algcaption{\textsc{WeightedMatching}}
\label{alg:main}\par
\textbf{Input:} Pass access to the edge stream of a bipartite graph
$G = (L, R, E, w)$ with polynomially bounded non-negative integer weights.\par
\textbf{Output:} A matching of original edges, of maximum weight with
high probability.\par
\smallskip
\begin{enumerate}[label=\arabic*.,ref=\arabic*,leftmargin=1.5em,topsep=3pt,itemsep=3pt,parsep=0pt]
\item Scan once to count $m$, compute $W$, and buffer the edges. If
$n \ge n_0$ (a fixed constant cutoff chosen in the proof), discard the
buffer as soon as the edge count exceeds $n$. If $m = 0$, return
$\varnothing$.
\item Form the assignment stream $\mathcal{A}$ and private matching
$M_{\rm priv}$ via Algorithm~\ref{alg:assign} (using the buffer when
kept).
\item Select the solver for $\mathcal{A}$ and enforce the pass and
space limits from the proof below:
\begin{itemize}[leftmargin=1.2em,nosep,label={}]
\item \textbf{If $m \le n$ or $n < n_0$:} Start from the empty matching
and zero potentials, and augment locally using Dijkstra in
Algorithm~\ref{alg:path} until $M^\star$ is perfect.
\item \textbf{Else if $m^5 \le n^7$:} Set
$M^\star \gets \textsc{SparseAssignment}(\mathcal{A}, M_{\rm priv}, 1/42)$
(Algorithm~\ref{alg:sparse}).
\item \textbf{Else:} Set
$M^\star \gets \textsc{CostScale}(\mathcal{A}, M_{\rm priv}, \lceil n^{2/3} \rceil)$
(Algorithm~\ref{alg:dense}).
\end{itemize}
\item If any subroutine signals failure, return $\varnothing$. Otherwise
keep the edges of $M^\star$ tagged as original; if any two share an
endpoint, return $\varnothing$, and otherwise return this matching.
\end{enumerate}
\end{framed}

\begin{proof}[Proof of Theorem~\ref{thm:fast}]
Fix a confidence exponent $c > 0$ and a polynomial weight bound
$0 \le w_e \le n^w$ (for a fixed integer $w$ and $n \ge 2$).

\emph{Resident case ($m = 0$, $0 < m \le n$, or $n < n_0$).}
When $m = 0$, Step~1 returns $\varnothing$. When $0 < m \le n$ (or
$n < n_0$ for a fixed constant $n_0$), the entire assignment instance
and Dijkstra's algorithm fit in $\softO(n)$ space. Since all assignment
costs are non-negative, zero potentials are feasible for the empty
matching, and Lemma~\ref{lem:assignment-augmentation} yields an optimal
assignment after $n$ local augmentations in one input pass.

\emph{Streaming branches ($n \ge n_0$ and $m > n$).}
If $n < m \le n^{7/5}$, Corollary~\ref{cor:sparse} with $\eta = 1/42$
gives $\softO(m^{10/21}) + \softO(m^{1/7})\,n^{1/3+o(1)} \le m^{10/21+o(1)}$
passes (since $n < m$) and $\softO(n + m^{4/7}) = \softO(n)$ space
(since $m^{4/7} \le n^{4/5} \le n$). Because $m \le n^{7/5}$, this is
also at most $n^{2/3+o(1)}$ passes.
If $m > n^{7/5}$, Theorem~\ref{thm:dense} with $K = \lceil n^{2/3} \rceil$
gives $n^{2/3+o(1)}$ passes and $\softO(n)$ space. Because $n < m^{5/7}$,
this is also at most $m^{10/21+o(1)}$ passes. In every branch,
Lemma~\ref{lem:assignment} recovers a maximum weight matching of $G$
from the optimal assignment $M^\star$.

\emph{Enforcing pass and space bounds on every outcome.}
On any execution prefix in which all preceding shortest path calls
succeeded, let $A_0$ bound the passes outside shortest path searches
and $T_0$ bound the number of searches:
\begin{itemize}[leftmargin=1.5em,nosep]
\item Sparse branch: $A_0 = \softO(m^{10/21})$ and
$T_0 = \softO(m^{1/7})$ by Theorem~\ref{thm:flow} and
\eqref{eq:sparse-search-budget}.
\item Dense branch: $A_0 = \softO(B_c K)$ and
$T_0 \le B_c \min\{n, \lfloor 10n/K \rfloor\}$ by Theorem~\ref{thm:dense}
and \eqref{eq:dense-search-budget}.
\end{itemize}
Let $P(n) = n^{1/3+o(1)}$ bound the passes of one call to
Theorem~\ref{thm:hlm} for all search graph sizes $n \le q \le 2n + 2$,
using the common length bound and confidence parameter fixed below.
By Lemma~\ref{lem:physical-pass}, the total input passes are at most
$A_0 + T_0 P(n)$, and the total workspace is $\softO(n)$. We
enforce these explicit bounds as hard execution limits (using counters
that take no extra passes), aborting before exceeding a limit or
storing a value outside the prescribed range. Thus the pass and space bounds hold
unconditionally, even if a randomized call errs. Checking endpoint
disjointness in Step~4 guarantees that a valid matching of $G$ is
always returned.

\emph{Uniform polynomial length bound and union bound.}
We verify that every valid search graph passed to Theorem~\ref{thm:hlm}
has arc lengths bounded by a single polynomial $q^{w+9}$:
\begin{itemize}[leftmargin=1.5em,nosep]
\item In the sparse branch, there are at most $2m + n \le 2n^2$
assignment edges of cost at most $W \le n^w$, so every raw arc cost has
magnitude at most $C_z \le 1 + 2n^{w+2}$.
\item In the dense branch, $q \ge 2n$ and the scaling multiplier is
$B \le 2n \le q$, so scaled costs are bounded by
$C_{\max} \le q n^w \le q^{w+1}$. After normalization at the end of the
previous bit, each signed potential has magnitude at most
$q(1 + C_{\max})$, so $C_e = 2(c_e - P_u - P_v) + b_e$ and
$D_e \in \{0,1\}$ give $|\widehat C_e| < 4 + (4q + 2)(1 + C_{\max})$.
\end{itemize}
In either branch, gap capping in Step~1 of Algorithm~\ref{alg:path}
yields non-negative integer lengths strictly below $q$ times the raw
cost cap, which is at most $40 q^{w+3} \le q^{w+9}$ for $q \ge 2$.

For the call count, the sparse branch uses $T_0 \le O(M + N) = O(n^2)$
calls even trivially, and the dense branch uses at most $n B_c = O(n\log n)$
calls. Choose $n_0$ large enough that $T_0 \le n^3$ and the bounds of
Theorem~\ref{thm:hlm} apply with length cap $q^{w+9}$ and failure probability $q^{-h}$ per call where $h = \lceil c \rceil + 3$
\cite[\S~3]{HLM}. Conditioned on any history where the first
$j - 1$ calls succeeded and the $j$th call is reached, the search graph
is fixed and valid, so the fresh randomness of the $j$th call fails
with probability at most $q^{-h} \le n^{-h}$. Taking a union bound over
the at most $n^3$ possible positions of the first incorrect call gives
\[
 \Pr(\text{some search fails}) \le n^3 \cdot n^{-h} \le n^{-c} .
\]
When no search fails, every execution limit is respected and the
returned matching has weight $\OPT$.

Finally, for any fixed $\epsilon > 0$, writing
$P(n) = O_\epsilon(n^{1/3+\epsilon/4})$ and absorbing fixed
polylogarithmic factors into $n^{\epsilon/4}$ gives
$O_\epsilon(m^{10/21+\epsilon/2}) \le O_\epsilon(n^{2/3+\epsilon})$
passes on the sparse branch (as $m \le n^{7/5}$) and
$O_\epsilon(n^{2/3+\epsilon/2}) \le O_\epsilon(m^{10/21+\epsilon})$
passes on the dense branch (as $n < m^{5/7}$), proving the asserted
$\min\{m^{10/21+o(1)}, n^{2/3+o(1)}\}$ bound.
\end{proof}

\paragraph{A Las Vegas variant with exact output.}
We can deterministically certify optimality in one extra scan: in the
sparse branch check that $Bh = \sigma$ and every residual reduced cost
is non-negative; in the dense branch check that $M_{B_c}$ is a perfect
assignment, $P^{(B_c)}$ is feasible for the scaled costs, and the
primal--dual gap is strictly below $B$. Repeating independently on
failure turns Algorithm~\ref{alg:main} into an algorithm with zero error and
the same asymptotic expected pass bound.

\begin{corollary}[Role of directed shortest paths]
If exact shortest path trees can be computed deterministically within
the pass and space bounds of Theorem~\ref{thm:hlm}, then
Algorithm~\ref{alg:main} achieves Theorem~\ref{thm:fast}
deterministically.
\end{corollary}

\begin{proof}
Using a fixed rule for breaking ties in forest compression, tree matching recovery,
and choosing a nearest target $t \in T$, every routine outside
Theorem~\ref{thm:hlm} (including the deterministic preconditioner of
Lemma~\ref{lem:det-sparsify}) is completely deterministic.
\end{proof}

\section{Deterministic Exact Matching}
\label{sec:det}

The deterministic algorithm maintains one non-negative price $x_v$ per
vertex and follows the central path of the dual matching linear program.
At the end of the path, the final vertex prices generate a feasible
fractional matching on the fly---one edge at a time during a single scan
of the stream---whose total weight is strictly greater than $\OPT - 1$.
A final pass converts those edge fractions into an optimal integral
matching.

\S~\ref{subsec:det-liu} briefly reviews how Liu et al.~\cite{Liu} recover a matching using random
isolation. \S~\ref{subsec:det-forest} applies Theorem~\ref{thm:forest} with the original weights and gives a simple weight threshold for exact
recovery without isolation. \S~\ref{subsec:det-recovery} proves
that scaled reciprocal slacks of a sufficiently centered dual iterate
form a fractional matching exceeding that threshold.
\S~\ref{subsec:det-path} explains how to follow the central path
to the required accuracy in $\softO(\sqrt{m})$ Newton steps.
\S~\ref{subsec:det-newton} implements each Newton step in one
deterministic pass and proves Theorem~\ref{thm:det}.

\subsection{Liu et al.'s randomized algorithm}
\label{subsec:det-liu}

Liu et al.~\cite{Liu} solve the dual matching LP of
Definition~\ref{def:matching-lp} in $\softO(\sqrt{m})$ passes
using two randomized ingredients. First, they perturb the edge weights
using a random isolation oracle requiring little space so that the perturbed
instance has a unique optimal matching (which remains optimal for the
original weights). Second, they compute each Newton step along the dual
central path using randomized spectral sparsification. At the end of
the central path, on a successful isolation trial, the edges with slack
smaller than a sharp threshold $2/t_2$ are precisely the edges of the
unique optimal matching, so they can be collected in one scan and solved
in memory~\cite[Algorithm~8 and Lemma~9.1 in the revised full version]{Liu}.

To make the algorithm completely deterministic, we eliminate both
sources of randomness: we replace random isolation with a
rounding step that uses the matching value and takes one pass (Theorem~\ref{thm:forest}), and we
replace randomized sparsification with a deterministic streaming
preconditioner (Appendix~\ref{sec:linear}).

\subsection{Recovering a matching from a fractional matching in one pass}
\label{subsec:det-forest}

When edge weights are integers, we do not need to identify the edges of
a single isolated optimal matching. Any feasible fractional matching $y$
whose total weight strictly exceeds $\OPT - 1$ already suffices to
recover an exact integral optimum in one deterministic pass.

Set $r_e = w_e$ in Theorem~\ref{thm:forest}. If $w^\top y > \OPT - 1$, the returned
integral matching $M$ has integer weight satisfying
$\OPT - 1 < \sum_{e\in M} w_e \le \OPT$, and therefore
$\sum_{e\in M} w_e = \OPT$. This holds even when the graph has
exponentially many optimal matchings.

\subsection{Constructing a fractional matching from a centered dual iterate}
\label{subsec:det-recovery}

Throughout \S~\ref{sec:det}, we discard isolated vertices (which
never belong to any matching) and let $n$ denote the number of vertices
of nonzero degree, so $n \le 2m$. Logarithmic factors in the pass and
space bounds retain their dependence on the original input size and on
$\log(W+1)$.

Our path following algorithm keeps only the $n$ vertex prices $x_v$ in
memory. When an edge $e = uv$ arrives in the stream, we compute its
slack $s_e = x_u + x_v - w_e$ on the fly and assign it the primal
fraction $y_e = (1 - \theta)/(t s_e)$. We now recall the barrier
objective and show that whenever $x$ is close to its minimizer, these
reciprocal slacks automatically form a feasible fractional matching of
nearly optimal weight.

We use the Newton step, local norms, and decrement of
Definition~\ref{def:newton}. For weighted logarithmic barriers, the Hessian changes slowly inside the
unit ball $\{d : \|d\|_H < 1\}$; Lemma~\ref{lem:curv} in
Appendix~\ref{app:det-curvature} gives an elementary calculus proof of
this curvature estimate.

\begin{definition}[Logarithmic barrier for the matching dual]\label{def:matching-barrier}
Let $\ones$ be the vector of ones in $\mathbb{R}^n$, and for each edge
$e = uv$ let $a_e = \mathbf{e}_u + \mathbf{e}_v$ be its incidence vector
(with ones at $u$ and $v$ and zeros elsewhere), so
$s_e = a_e^\top x - w_e$. Given vertex barrier weights $\alpha_v \ge 1$,
define
\begin{align*}
 F(x) &= -\sum_{e\in E} \log s_e - \sum_{v\in V} \alpha_v \log x_v, \\
 f_t(x) &= t\,\ones^\top x + F(x), \qquad \nu = m + \sum_{v\in V} \alpha_v .
\end{align*}
Write $H = \nabla^2 F(x) = \nabla^2 f_t(x)$ and
$\lambda_t(x) = \|\nabla f_t(x)\|_{H^{-1}}$. Because $f_t$ is strictly
convex and tends to $+\infty$ both at the boundary and as
$\|x\|_2 \to \infty$, it has a unique strictly feasible minimizer $x^*(t)$
where $\nabla f_t(x^*(t)) = 0$. The curve $\{x^*(t) : t > 0\}$ is the
\emph{dual central path}.
\end{definition}

Why does the central path immediately yield a good fractional matching?
At an exact minimizer $x^*(t)$, setting $\partial f_t / \partial x_v = 0$
gives
\[
 \sum_{e\ni v} \frac{1}{t s_e} + \frac{\alpha_v}{t x_v} = 1
 \qquad (v \in V).
\]
Thus $y_e = 1/(t s_e)$ already satisfies $\sum_{e\ni v} y_e \le 1$.
Lemma~\ref{lem:cert} extends this exact calculation to any point $x$
whose Newton decrement $\lambda_t(x)$ is bounded by $\theta < 1$.

\begin{lemma}[A fractional matching from reciprocal slacks]\label{lem:cert}
Let $x$ be strictly feasible for the dual matching LP. If
$\lambda_t(x) \le \theta < 1$, then the vector $y$ defined by
$y_e = (1 - \theta)/(t s_e)$ is a feasible fractional matching and
satisfies
\[
 w^\top y
 \ge \frac{1 - \theta}{1 + \theta}\,\ones^\top x
     - \frac{(1 - \theta)\nu}{t} .
\]
\end{lemma}

\begin{proof}
Let $g = \nabla f_t(x)$, and for each vertex $v$ define
\[
 q_v = \frac{\alpha_v}{x_v} + \sum_{e \ni v} \frac{1}{s_e} .
\]
Differentiating $f_t(x) = t\sum_v x_v - \sum_e \log(a_e^\top x - w_e) - \sum_v \alpha_v \log x_v$
once and twice with respect to $x_v$ gives
\[
 g_v = t - q_v,
 \qquad
 H_{vv} = \frac{\alpha_v}{x_v^2} + \sum_{e \ni v} \frac{1}{s_e^2} .
\]
For any non-negative numbers $c_1,\dots,c_k$, squaring both sides shows
$\sqrt{\sum_i c_i^2} \le \sum_i c_i$. Applying this to $H_{vv}$ and
using $\alpha_v \ge 1$ (so $\sqrt{\alpha_v} \le \alpha_v$), we obtain
\[
 \sqrt{H_{vv}}
 \le \frac{\sqrt{\alpha_v}}{x_v} + \sum_{e \ni v} \frac{1}{s_e}
 \le \frac{\alpha_v}{x_v} + \sum_{e \ni v} \frac{1}{s_e}
 = q_v .
\]
Let $\mathbf{e}_v$ be the $v$th standard basis vector. Note that
$\|H^{1/2}\mathbf{e}_v\|_2 = \sqrt{\mathbf{e}_v^\top H \mathbf{e}_v} = \sqrt{H_{vv}}$
and $\|H^{-1/2} g\|_2 = \|g\|_{H^{-1}} = \lambda_t(x)$. Applying the
Cauchy--Schwarz inequality gives
\[
 |t - q_v|
 = |\mathbf{e}_v^\top g|
 = \bigl|(H^{1/2}\mathbf{e}_v)^\top (H^{-1/2} g)\bigr|
 \le \sqrt{H_{vv}}\,\|g\|_{H^{-1}}
 \le \theta q_v .
\]
The inequality $-\theta q_v \le t - q_v \le \theta q_v$ rearranges to
$(1-\theta)q_v \le t \le (1+\theta)q_v$, i.e.,
\begin{equation}\label{eq:qv-sandwich}
 \frac{t}{1 + \theta} \le q_v \le \frac{t}{1 - \theta}
 \qquad (v \in V).
\end{equation}

\emph{Feasibility.}
Since $t > 0$, $s_e > 0$, and $\theta < 1$, every entry $y_e = (1-\theta)/(t s_e)$
is positive. At each vertex $v$, dropping the positive term $\alpha_v/x_v$
and applying the upper bound of~\eqref{eq:qv-sandwich} gives
\[
 \sum_{e \ni v} y_e
 = \frac{1 - \theta}{t} \sum_{e \ni v} \frac{1}{s_e}
 \le \frac{1 - \theta}{t}\, q_v
 \le 1 .
\]
Hence $y$ is a feasible fractional matching.

\emph{Weight lower bound.}
Multiply $q_v$ by $x_v$ and sum over all vertices. Each edge $e = uv$
appears once in the sum for $u$ and once in the sum for $v$, contributing
$(x_u + x_v)/s_e$. Using $x_u + x_v = s_e + w_e$ and
$\nu = m + \sum_v \alpha_v$, we obtain the exact identity
\[
 \sum_{v\in V} x_v q_v
 = \sum_{v\in V} \alpha_v + \sum_{e=uv} \frac{x_u + x_v}{s_e}
 = \sum_{v\in V} \alpha_v + \sum_{e\in E} \left(1 + \frac{w_e}{s_e}\right)
 = \nu + \sum_{e\in E} \frac{w_e}{s_e} .
\]
Solving for $\sum_e w_e / s_e$, multiplying by $(1-\theta)/t$, and
applying the lower bound of~\eqref{eq:qv-sandwich} (since $x_v > 0$)
yields
\[
 w^\top y
 = \frac{1 - \theta}{t}\left(\sum_{v\in V} x_v q_v - \nu\right)
 \ge \frac{1 - \theta}{t}\left(\frac{t}{1 + \theta}\,\ones^\top x - \nu\right)
 = \frac{1 - \theta}{1 + \theta}\,\ones^\top x - \frac{(1 - \theta)\nu}{t} .
\]
\end{proof}

\begin{corollary}[Integral recovery in one pass]\label{cor:det-round}
Set $\bar\nu = 5m + 2n$, $T = 16\bar\nu$, and $\eta_0 = 1/[32n(W+1)]$.
Given a stored strictly feasible dual iterate $x$ with $\nu \le \bar\nu$
and $\lambda_T(x) \le \eta_0$, one additional pass over the edge stream
deterministically outputs an optimal integral matching.
\end{corollary}

\begin{proof}
Apply Lemma~\ref{lem:cert} with $t = T$ and $\theta = \eta_0$. We obtain
a feasible fractional matching $y$ with $y_e = (1 - \eta_0)/(T s_e)$.
By weak duality (\S~\ref{subsec:det-liu}), $\ones^\top x \ge \OPT$.
Substituting this into Lemma~\ref{lem:cert} and noting that
$1 - \frac{1-\eta_0}{1+\eta_0} = \frac{2\eta_0}{1+\eta_0} \le 2\eta_0$
gives
\[
 \OPT - w^\top y
 \le \left(1 - \frac{1 - \eta_0}{1 + \eta_0}\right)\OPT
     + \frac{(1 - \eta_0)\nu}{T}
 \le 2\eta_0\,\OPT + \frac{\nu}{T} .
\]
Since any matching has at most $n$ edges (in fact at most $n/2$) of
weight at most $W$, we have $\OPT \le nW$, and therefore
\[
 2\eta_0\,\OPT \le \frac{2nW}{32n(W+1)} < \frac{1}{16},
 \qquad
 \frac{\nu}{T} \le \frac{\bar\nu}{16\bar\nu} = \frac{1}{16} .
\]
Adding the two bounds yields
\begin{equation}\label{eq:det-fraction-weight}
 w^\top y \ge \OPT - \frac{1}{8} > \OPT - 1 .
\end{equation}
In a single pass over the edge stream, each arriving edge $e = uv$
determines $s_e = x_u + x_v - w_e$ and thus $y_e = (1-\eta_0)/(T s_e)$
from the stored endpoint prices. Feeding $(y_e, w_e)$ directly to the
forest compression algorithm of Theorem~\ref{thm:forest} produces an
integral matching of weight at least $w^\top y > \OPT - 1$, which must
equal $\OPT$ because edge weights are integers.
\end{proof}

This argument also clarifies why centering is essential rather than
merely finding an optimal dual vertex cover. Even a graph with a unique
optimal matching can admit a dual optimum where quadratically many edges
are tight: on the edges $u_i v_j$ of unit weight with $1 \le i \le j \le k$,
the diagonal is the unique perfect matching, yet $x_{u_i} = 1$,
$x_{v_j} = 0$ makes all $\binom{k+1}{2}$ edges tight. Corollary~\ref{cor:det-round}
uses the quantitative magnitudes of the strictly positive slacks at a
centered iterate instead of testing which edges are tight.

\subsection{Following the dual central path}
\label{subsec:det-path}

Corollary~\ref{cor:det-round} asks for a strictly feasible iterate $x$
at $t = T$ with Newton decrement $\lambda_T(x) \le \eta_0$. We reach
this point in three phases:
\begin{enumerate}[label=\arabic*.,leftmargin=1.5em,nosep]
\item \emph{Explicit start:} Choose explicit initial prices $x^0$ and a
small parameter $t_0$, and pick the vertex barrier weights $\alpha_v$ so
that $x^0$ is \emph{already} the exact minimizer of $f_{t_0}$
($\lambda_{t_0}(x^0) = 0$). This avoids any auxiliary phase I path.
\item \emph{Path following:} With the weights $\alpha_v$ fixed, increase
$t$ from $t_0$ to $T$ in small multiplicative steps of factor
$1 + O(1/\sqrt{\bar\nu})$. After each increase, one approximate Newton
step restores the invariant $\lambda_t(x) \le 1/20$.
\item \emph{Final polishing:} Keep $t = T$ fixed and take
$O(\log(1/\eta_0))$ further approximate Newton steps to shrink the
decrement from $1/20$ down to $\eta_0$.
\end{enumerate}

\begin{framed}
\small
\setlength{\parindent}{0pt}
\algcaption{\textsc{FollowDualCentralPath}}
\label{alg:det-central-path}\par
\textbf{Input:} Pass access to the nonempty edge stream, its counts
$n, m$, vertex degrees $d_v \ge 1$, the weight bound $W$, and a routine
that computes an approximate Newton direction satisfying the bound of
Lemma~\ref{lem:det-follow}.\par
\textbf{Output:} A strictly feasible dual iterate $x$ with
$\lambda_T(x) \le \eta_0$ for the initialized barrier.\par
\smallskip
\begin{enumerate}[label=\arabic*.,ref=\arabic*,leftmargin=1.5em,topsep=3pt,itemsep=3pt,parsep=0pt]
\item \textbf{Initialize on the central path.}
Set $M_0 = W + 1$, $t_0 = 2/M_0$, and $x_v^0 = M_0(d_v + 1)$ for every
vertex $v$. In one scan over the edge stream, compute the vertex barrier
weights
\[
 \alpha_v = t_0 x_v^0 - \sum_{e \ni v} \frac{x_v^0}{s_e(x^0)}
          = 2(d_v + 1) - \sum_{e \ni v} \frac{x_v^0}{s_e(x^0)} .
\]
Keep these weights $\alpha_v$ fixed throughout the rest of the
algorithm, and initialize $x \gets x^0$, $t \gets t_0$.
\item \textbf{Increase $t$ to $T$.}
Use $\bar\nu, T, \eta_0$ from Corollary~\ref{cor:det-round}. Let $D$ be
the least power of two satisfying $D \ge 1024\sqrt{\bar\nu}$. For
$j = 0, 1, \ldots$ while $b_j = 2^j t_0 < T$, step through the targets
$t' = \min\{T, b_j(1 + i/D)\}$ for $i = 1, \ldots, D$. At each target,
compute an approximate Newton direction $d$ at $(x, t')$ and update
$x \gets x + d$ and $t \gets t'$. Stop this loop as soon as $t = T$.
\item \textbf{Polish at $t = T$.}
Repeat $\lceil \log_2(1/\eta_0) \rceil + 2$ times at $t = T$: compute
an approximate Newton direction $d$ at $(x, T)$ and set $x \gets x + d$.
Return $x$.
\end{enumerate}
\end{framed}

\begin{lemma}[Correctness of central path following]\label{lem:det-follow}
Suppose that whenever the direction routine is called at a strictly
feasible iterate $x$ and parameter $t$ with $\lambda = \lambda_t(x) \le 1/10$,
it returns a direction $d$ satisfying
\begin{equation}\label{eq:det-dir-req}
 \|d + H^{-1}\nabla f_t(x)\|_H \le \frac{\lambda}{32} + \frac{\eta_0}{1024},
 \qquad H = \nabla^2 F(x).
\end{equation}
Then Algorithm~\ref{alg:det-central-path} initializes a barrier with
$\alpha_v \ge 1$ and $\nu \le \bar\nu$. Every iterate remains strictly
feasible, every call to the direction routine satisfies
$\lambda_t(x) \le 1/10$, and the returned iterate satisfies
$\lambda_T(x) \le \eta_0$ after at most
\[
 D\lceil\log_2(T/t_0)\rceil + \lceil\log_2(1/\eta_0)\rceil + 2
 = O\bigl(\sqrt{\bar\nu}\log(2T/t_0) + \log(1/\eta_0)\bigr)
\]
Newton corrections.
\end{lemma}

\begin{proof}
We check the four stages of the argument in detail.

\emph{1. Initialization.}
Because $d_v \ge 1$ and $M_0 = W + 1$, every initial vertex price
satisfies $x_v^0 = M_0(d_v + 1) \ge 2(W+1) > W$. Hence for every edge
$e = uv$, since $w_e \le W$,
\[
 s_e(x^0) = x_u^0 + x_v^0 - w_e > x_u^0 \quad\text{and}\quad s_e(x^0) > x_v^0 .
\]
Thus $x^0$ is strictly feasible and every ratio satisfies
$0 < x_v^0 / s_e(x^0) < 1$. Summing over the $d_v$ edges incident to $v$
gives $0 < \sum_{e\ni v} x_v^0 / s_e(x^0) < d_v$, so
\[
 d_v + 2 < \alpha_v < 2(d_v + 1).
\]
In particular $\alpha_v \ge 1$ for every vertex, and summing over all
vertices (using $\sum_v d_v = 2m$) bounds the total barrier parameter by
\[
 \nu = m + \sum_{v\in V} \alpha_v
 \le m + 2\sum_{v\in V}(d_v + 1)
 = 5m + 2n = \bar\nu .
\]
Moreover, by definition of $\alpha_v$, the $v$th coordinate of
$\nabla f_{t_0}(x^0)$ is
\[
 t_0 - \frac{\alpha_v}{x_v^0} - \sum_{e\ni v}\frac{1}{s_e(x^0)} = 0 ,
\]
so $\lambda_{t_0}(x^0) = 0 \le 1/20$.

\emph{2. One approximate Newton correction at fixed $t$.}
Write $\varepsilon = \eta_0 / 1024$ (note $\varepsilon \le 1/1024$ since
$\eta_0 \le 1$), $g = \nabla f_t(x)$, and $H = \nabla^2 F(x)$, and
assume $\lambda = \lambda_t(x) \le 1/10$. Let $d$ satisfy
\eqref{eq:det-dir-req}, and put $r = \|d\|_H$. Since
$\|-H^{-1}g\|_H = \|g\|_{H^{-1}} = \lambda$, the triangle inequality
gives
\[
 r = \|d\|_H
 \le \|H^{-1}g\|_H + \|d + H^{-1}g\|_H
 \le \lambda + \frac{\lambda}{32} + \varepsilon
 = \frac{33}{32}\lambda + \varepsilon
 \le \frac{33}{320} + \frac{1}{1024} < \frac{1}{9} .
\]
Because $r < 1$, Lemma~\ref{lem:curv} (Appendix~\ref{app:det-curvature})
ensures that $x + d$ is strictly feasible and that the new Hessian
$H_{\rm new} = \nabla^2 F(x+d)$ satisfies
$(1 - r)^2 H \preceq H_{\rm new}$, which implies
$H_{\rm new}^{-1} \preceq (1-r)^{-2} H^{-1}$ and therefore
$\|z\|_{H_{\rm new}^{-1}} \le \frac{1}{1-r}\|z\|_{H^{-1}}$ for every
vector $z$. Decompose the new gradient as
\[
 \nabla f_t(x + d)
 = (g + Hd) + \bigl(\nabla F(x + d) - \nabla F(x) - Hd\bigr),
\]
using that $\nabla f_t(x+d) - \nabla f_t(x) = \nabla F(x+d) - \nabla F(x)$.
For the first term,
$\|g + Hd\|_{H^{-1}} = \|H^{-1}g + d\|_H \le \lambda/32 + \varepsilon$.
For the second term, the gradient remainder bound in
Corollary~\ref{cor:barrier-grad-rem} (Appendix~\ref{app:det-curvature})
gives $\|\nabla F(x+d) - \nabla F(x) - Hd\|_{H^{-1}} \le r^2/(1-r)$.
Combining these estimates with $r < 1/9$ (so $1/(1-r) < 9/8$ and
$r/(1-r) < 1/8$) and $r \le \frac{33}{32}\lambda + \varepsilon$, we
obtain
\begin{align}
 \lambda_t(x + d)
 &\le \frac{1}{1 - r}\left(\frac{\lambda}{32} + \varepsilon + \frac{r^2}{1 - r}\right)
  \le \frac{9}{8}\left(\frac{\lambda}{32} + \varepsilon + \frac{r}{8}\right) \notag\\
 &\le \frac{9}{8}\left(\frac{\lambda}{32} + \varepsilon
       + \frac{33\lambda/32 + \varepsilon}{8}\right)
  = \frac{369}{2048}\lambda + \frac{81}{64}\varepsilon
  \le \frac{\lambda}{2} + 4\varepsilon . \label{eq:det-contraction}
\end{align}
Thus every correction at a fixed parameter cuts the decrement in half, up to
the tiny additive error $4\varepsilon$.

\emph{3. Increasing the parameter $t$.}
We maintain the invariant that at the start of every parameter increase,
$x$ is strictly feasible and $\lambda_t(x) \le 1/20$. Initialization
establishes this invariant. Holding $x$ fixed while changing $t$ to
$t' = (1 + \rho)t$ leaves $H = \nabla^2 F(x)$ unchanged, and
\[
 \nabla f_{t'}(x)
 = (1+\rho)t\ones + \nabla F(x)
 = (1+\rho)\bigl(t\ones + \nabla F(x)\bigr) - \rho\nabla F(x)
 = (1+\rho)\nabla f_t(x) - \rho\nabla F(x).
\]
By the triangle inequality and the barrier gradient bound
$\|\nabla F(x)\|_{H^{-1}} \le \sqrt{\nu}$
(Corollary~\ref{cor:barrier-grad-rem}),
\[
 \lambda_{t'}(x)
 \le (1 + \rho)\lambda_t(x) + \rho\sqrt{\nu} .
\]
Inside the $j$th doubling block starting at $b_j = 2^j t_0$, each
step increases the parameter by at most $b_j / D$ (including the last
step when clipped at $T$), while the current parameter satisfies
$t \ge b_j$. Hence $\rho = (t' - t)/t \le 1/D$. Using
$\lambda_t(x) \le 1/20$, $\nu \le \bar\nu$, and $D \ge 1024\sqrt{\bar\nu}$,
we get
\[
 \lambda_{t'}(x)
 \le \frac{1}{20} + \frac{1/20 + \sqrt{\bar\nu}}{1024\sqrt{\bar\nu}}
 < \frac{3}{50} < \frac{1}{10} .
\]
So the call to the direction routine at $(x, t')$ is valid. Applying the
contraction estimate~\eqref{eq:det-contraction} at $t'$ yields a
strictly feasible next iterate with
\[
 \lambda_{t'}(x + d)
 \le \frac{1}{2}\cdot\frac{3}{50} + 4\varepsilon
 = \frac{3}{100} + \frac{\eta_0}{256}
 < \frac{1}{20},
\]
restoring the invariant after every parameter increase, including the
one that reaches $t = T$.

\emph{4. Final polishing and step count.}
Once $t = T$, we start with $\lambda_T(x) \le 1/20$. Applying
\eqref{eq:det-contraction} repeatedly preserves $\lambda_T(x) \le 1/20$
at every step (so every call is valid), and after $k$ corrections gives
\[
 \lambda_T(x)
 \le \frac{2^{-k}}{20} + 4\varepsilon\sum_{i=0}^{k-1} 2^{-i}
 \le \frac{2^{-k}}{20} + 8\varepsilon .
\]
Choosing $k = \lceil \log_2(1/\eta_0) \rceil + 2$ ensures
$2^{-k} \le \eta_0 / 4$, so
\[
 \lambda_T(x)
 \le \frac{\eta_0}{80} + \frac{8\eta_0}{1024}
 < \eta_0 .
\]
Finally, since $t_0 = 2/(W+1) \le 2 < 16\bar\nu = T$, each completed
block in Step~2 doubles $t$, so there are at most
$\lceil \log_2(T/t_0) \rceil$ blocks, each taking at most $D$ steps.
Since $D$ is the least power of two at least $1024\sqrt{\bar\nu}$, we
have $D < 2048\sqrt{\bar\nu}$. Adding the $k$ polishing steps gives the
stated count.
\end{proof}

\subsection{The complete deterministic algorithm}
\label{subsec:det-newton}

To implement each Newton step in a single pass, observe how the Hessian
$H = \nabla^2 F(x)$ acts on any vector $z \in \mathbb{R}^n$:
\[
 z^\top H z
 = \sum_{e=uv} \frac{1}{s_e^2}(z_u + z_v)^2
   + \sum_{v\in V} \frac{\alpha_v}{x_v^2} z_v^2 .
\]
Because $G = (L, R, E)$ is bipartite, flipping the sign of every
coordinate on the right ($z_v \mapsto -z_v$ for $v \in R$) turns each edge
term $(z_u + z_v)^2$ into a Laplacian term $(z_u - z_v)^2$ while leaving
the positive diagonal term unchanged. Applying the deterministic
spectral sparsifier built in one pass as in Appendix~\ref{sec:linear}
(Lemma~\ref{lem:det-sparsify}) with relative error $1/100$ to this edge
Laplacian, adding back the diagonal, and undoing the sign flip produces
in one pass a sparse matrix $P$ stored in memory satisfying
\begin{equation}\label{eq:det-precond-exact}
 (1 - 1/100) H \preceq P \preceq (1 + 1/100) H .
\end{equation}
In the same pass we accumulate the gradient $g = \nabla f_t(x)$ in
memory. Solving $P d = -g$ locally in memory requires no further passes
and gives an approximate Newton direction that satisfies
\eqref{eq:det-dir-req}:

\begin{lemma}[Approximate Newton direction in one pass]\label{lem:det-newton-exact}
At any strictly feasible iterate $x$ and parameter $t$, one deterministic
pass over the edge stream and $\softO(n)$ words suffice to
construct a direction $d = -P^{-1} g$ satisfying
\[
 \|d + H^{-1} g\|_H \le \frac{\lambda_t(x)}{99} < \frac{\lambda_t(x)}{32},
 \qquad g = \nabla f_t(x), \quad H = \nabla^2 F(x).
\]
\end{lemma}

\begin{proof}
Construct $P$ satisfying \eqref{eq:det-precond-exact} and accumulate $g$
in one pass using Lemma~\ref{lem:det-sparsify}. Multiplying
\eqref{eq:det-precond-exact} on both sides by $H^{-1/2}$ shows that all
eigenvalues of $H^{-1/2} P H^{-1/2}$ lie in $[99/100, 101/100]$. Taking
inverses, all eigenvalues of $H^{1/2} P^{-1} H^{1/2}$ lie in
$[100/101, 100/99]$, so the matrix $H^{1/2} P^{-1} H^{1/2} - I$ has
spectral norm at most $\max\{1 - 100/101,\, 100/99 - 1\} = 1/99$.
Therefore, with $d = -P^{-1} g$,
\begin{align*}
 \|d + H^{-1} g\|_H
 &= \|(H^{-1} - P^{-1}) g\|_H
  = \bigl\|H^{1/2}(H^{-1} - P^{-1}) H^{1/2} (H^{-1/2} g)\bigr\|_2 \\
 &= \bigl\|(I - H^{1/2} P^{-1} H^{1/2}) (H^{-1/2} g)\bigr\|_2
  \le \frac{1}{99}\|H^{-1/2} g\|_2
  = \frac{\lambda_t(x)}{99}.
\end{align*}
\end{proof}

\begin{framed}
\small
\setlength{\parindent}{0pt}
\algcaption{\textsc{DeterministicMatching}}
\label{alg:deterministic}\par
\textbf{Input:} Pass access to a bipartite graph $G=(L,R,E,w)$ with
polynomially bounded non-negative integer edge weights.\par
\textbf{Output:} A maximum weight matching of $G$.\par
\smallskip
\begin{enumerate}[label=\arabic*.,ref=\arabic*,leftmargin=1.5em,topsep=3pt,itemsep=3pt,parsep=0pt]
\item Scan the edges once to count $m$, compute the vertex degrees $d_v$,
and find $W = \max_e w_e$. If $m = 0$, return the empty matching.
\item Run \textsc{FollowDualCentralPath} (Algorithm~\ref{alg:det-central-path})
on the vertices of nonzero degree, using Lemma~\ref{lem:det-newton-exact}
for each Newton direction. Let $x$ be the returned iterate at $t = T$.
\item In one final scan, compute the fraction obtained from the reciprocal slack
$y_e = (1 - \eta_0)/(T s_e(x))$ for each arriving edge $e$ and pass
$(y_e, w_e)$ to the forest compression routine of
Theorem~\ref{thm:forest}. Return the resulting integral matching.
\end{enumerate}
\end{framed}

\begin{proof}[Proof of Theorem~\ref{thm:det}]
By Lemma~\ref{lem:det-newton-exact}, every call to the direction routine
satisfies hypothesis~\eqref{eq:det-dir-req} of Lemma~\ref{lem:det-follow}.
Hence Step~2 terminates with a strictly feasible iterate $x$ satisfying
$\lambda_T(x) \le \eta_0$ for a barrier with $\nu \le \bar\nu$.
Corollary~\ref{cor:det-round} then guarantees that Step~3 outputs an
exact maximum weight matching in one additional pass.

The initial degree scan, barrier initialization, and final recovery each
use one pass. Each Newton correction uses one pass by
Lemma~\ref{lem:det-newton-exact}. Because $\bar\nu = 5m + 2n = O(m)$ on
the active graph and both $T/t_0 = 8\bar\nu(W+1)$ and
$1/\eta_0 = 32n(W+1)$ are polynomially bounded in $n$, the total number
of passes given by Lemma~\ref{lem:det-follow} is $\softO(\sqrt{m})$.
Every step is deterministic and uses $\softO(n)$ words.
Appendix~\ref{app:det-precision}
implements the same algorithm in finite precision using $\softO(n)$ space.
\end{proof}

\section{AI Disclosure}

In accordance with emerging transparency practices for AI-assisted
research in theoretical computer science and mathematics, we disclose
the role of generative AI systems in the development of this paper:
\begin{itemize}[leftmargin=1.5em,nosep]
\item \emph{Algorithmic design and proof ideation:} GPT-6.2 Astra
generated the overall algorithmic framework, the central technical
ideas behind both algorithms---including the design of the dense cost
scaling and sparse electrical flow branches paired with shortest path
augmentations in the randomized algorithm, and the use of forest
compression in one pass to remove random isolation in the deterministic
algorithm---and initial proof outlines.
\item \emph{Drafting and exposition:} GPT-6.2 Sol and Gemini assisted
in drafting, restructuring, and polishing the manuscript, including
reorganizing the technical overview and isolating finite precision
details in Appendix~\ref{app:precision}.
\item \emph{Human verification and responsibility:} No AI system is
listed as an author. The human authors independently audited, checked,
and verified every theorem statement, proof step, algorithmic detail,
and bibliographic citation, revised the exposition for clarity and
completeness, and take full scholarly responsibility for the final
manuscript.
\end{itemize}

\appendix

\section{Streaming Linear Algebra and Barrier Curvature}
\label{sec:linear}

This appendix provides the three analytical tools shared across our
algorithms, presented in exact arithmetic:
(1) a deterministic spectral sparsifier for graph Laplacians built in one pass,
(2) a solver using $\softO(1)$ passes for Laplacian systems with a positive
diagonal, and
(3) an elementary proof of how slowly the Hessian of a logarithmic
barrier changes inside a unit Hessian ball.
The dense branch uses the sparsifier to build its quadratic model in
Appendix~\ref{app:dense}. The sparse branch uses the grounded solver for
its electrical flows and Newton corrections in Appendix~\ref{app:flow}.
\S~\ref{subsec:det-newton} uses the sparsifier for the Newton step
of the deterministic matching algorithm.
The implementations of these tools in finite precision and their bit complexity bounds are
given in Appendix~\ref{app:precision}.

\subsection{A deterministic streaming preconditioner}

\begin{definition}[Graph Laplacian and spectral approximation]
Given an undirected graph $G$ with positive edge weights $g_{uv}$
(called \emph{conductances}), its \emph{Laplacian} $L_G$ is the
symmetric positive semidefinite matrix defined by the quadratic form
\[
 z^\top L_G z = \sum_{uv \in E} g_{uv}(z_u - z_v)^2
 \qquad (z \in \mathbb{R}^n).
\]
Equivalently, choosing an arbitrary orientation for each edge and
letting $B$ be the vertex--arc incidence matrix, $L_G = B\diag(g)B^\top$.
For symmetric matrices $A, C$, we write $A \preceq C$ if
$z^\top A z \le z^\top C z$ for all $z$. A matrix $P$ is a
\emph{relative $\epsilon$ spectral approximation} of $A$ if
$(1 - \epsilon)A \preceq P \preceq (1 + \epsilon)A$.
Adding a positive diagonal matrix $D$ gives the \emph{grounded Laplacian}
$L_G + D$, whose energy is
$\sum_{uv} g_{uv}(z_u - z_v)^2 + \sum_v D_{vv} z_v^2$ (representing an
extra edge of conductance $D_{vv}$ from each vertex $v$ to a grounded
vertex fixed at value $0$).
\end{definition}

\begin{theorem}[{\cite[Theorem~5.1]{DMVZ}}]\label{thm:dmvz}
Given a connected weighted undirected graph on $r$ vertices in read-only
memory with polynomially bounded weight ratio, an even integer $k$, and
$0 < \epsilon < 1$, a deterministic algorithm outputs a weighted
subgraph with $O(r^{1 + 2/k}\log(2r)/\epsilon^2)$ reweighted edges
approximating its Laplacian to relative error $\epsilon$. For
$k = O(\log r)$ and inverse-polynomial or larger $\epsilon$, the
auxiliary workspace is polylogarithmic in the input bit length.
\end{theorem}

Combining Theorem~\ref{thm:dmvz} with the standard streaming
merge-and-reduce tree~\cite[\S~2.2]{McGregor14} gives a deterministic streaming preconditioner in one pass. Throughout this appendix, $n$
and $m$ denote upper bounds on the number of vertices and edge records
in a scan (counting parallel arcs separately).

\begin{lemma}[Deterministic streaming preconditioner]\label{lem:det-sparsify}
Given a stream of at most $m$ undirected edges on $n$ vertices with
positive conductances of polynomial ratio, and any fixed relative error
$0 < \epsilon < 1$, one deterministic pass constructs a relative
$\epsilon$ spectral approximation $P$ of the Laplacian using
$\softO(n)$ words (with polylogarithmic factors in $n + m$). Any
separately given non-negative diagonal $D$ may be added without loss in
relative accuracy.
\end{lemma}

\begin{proof}
Treat the arriving edges as leaves of a binary merge tree of depth
$L = \lceil \log_2(2 + m) \rceil$, storing at most one sparsified graph
(\emph{summary}) per level. Whenever two summaries occupy the same
level, take their union (summing conductances of parallel edges, which
adds their Laplacians exactly) and sparsify each connected component of
size $r$ in memory via Theorem~\ref{thm:dmvz} with error parameter
$\gamma = \epsilon/(4L)$ and even $k = \Theta(\log(2r))$ (keeping
components of constant size unchanged).

Because each merge introduces a multiplicative error in
$[1 - \gamma,\, 1 + \gamma]$ and every edge participates in at most $L$
merges, the final root summary approximates the full Laplacian within
factors $(1 - \gamma)^L$ and $(1 + \gamma)^L$. Using
$(1 - \gamma)^L \ge 1 - \gamma L = 1 - \epsilon/4 > 1 - \epsilon$ and
$(1 + \gamma)^L \le e^{\gamma L} = e^{\epsilon/4} \le 1 + \epsilon$
for $0 < \epsilon < 1$, the root is a relative $\epsilon$ spectral
approximation. Adding a non-negative diagonal $D$ preserves both
inequalities because $z^\top D z \ge 0$ implies
$(1-\epsilon)(L_G + D) \preceq P + D \preceq (1+\epsilon)(L_G + D)$.

For space, since $k = \Theta(\log(2r))$ makes $r^{2/k} = O(1)$,
Theorem~\ref{thm:dmvz} outputs $O(r \log(2r)/\gamma^2)$ edges per
component, summing to $O(n \log(2n)/\gamma^2) = O(n L^2 \log(2n)/\epsilon^2)$
edges at each of the $L$ levels, i.e., $\softO(n)$ words in total.
(Appendix~\ref{app:prec-linalg} shows how to keep all reweighted
conductances on a common binary grid in $\softO(n)$ space.)
\end{proof}

\subsection{Solving a grounded Laplacian system}
\label{app:grounded-solve}

When we need a highly accurate solution to $L v = b$ for a streamed
grounded Laplacian $L = B\diag(g)B^\top + D$, we build a constant-factor
preconditioner $P$ in one pass and run preconditioned Richardson
iteration~\cite[\S~2.3]{Liu}, using one pass
per iteration to measure the exact residual $b - Lv$.

\begin{framed}
\small
\setlength{\parindent}{0pt}
\algcaption{\textsc{GroundedSolve}}
\label{alg:linear}\par
\textbf{Input:} Pass access to non-negative edge conductances $g_e$, a
positive diagonal $D$, a vertex vector $b$, and a tolerance
$\epsilon > 0$. Write $L = B\diag(g)B^\top + D$.\par
\textbf{Output:} A vertex vector $v$ with $\|b - Lv\|_2 \le \epsilon$.\par
\smallskip
\begin{enumerate}[label=\arabic*.,ref=\arabic*,leftmargin=1.5em,topsep=3pt,itemsep=3pt,parsep=0pt]
\item \textbf{Build the preconditioner.}
In one scan, construct a relative $1/10$ spectral approximation of the
edge Laplacian via Lemma~\ref{lem:det-sparsify} and add $D$ to obtain
$P$ in memory. Initialize $v = 0$.
\item \textbf{Measure the residual.}
Set $s = b - Dv$ in memory. Scan the stream: for each edge $e = ij$,
subtract $g_e(v_i - v_j)(\mathbf{e}_i - \mathbf{e}_j)$ from $s$. At the
end of the scan, $s = b - Lv$. If $\|s\|_2 \le \epsilon$, return $v$.
\item \textbf{Apply the preconditioner.}
In memory, solve $P u = s$, update $v \gets v + u$, and return to Step~2.
\end{enumerate}
\end{framed}

\begin{lemma}[Solving a grounded Laplacian system]\label{lem:grounded}
Suppose $g_e \ge 0$, $D_{vv} > 0$, and $b_v$ have magnitudes and
condition numbers polynomially bounded in $n + m$. For any
inverse-polynomial tolerance $\epsilon > 0$, Algorithm~\ref{alg:linear}
returns a vector $v$ with $\|b - Lv\|_2 \le \epsilon$ in $\softO(1)$
passes and $\softO(n)$ words.
\end{lemma}

\begin{proof}
Let $v^\star = L^{-1} b$ be the exact solution and write $e = v - v^\star$
for the current error, so the residual is $s = b - Lv = -Le$. After
updating $v_{\rm next} = v + P^{-1} s$, the new error is
\[
 e_{\rm next} = e - P^{-1} L e = (I - P^{-1} L) e .
\]
Multiplying on the left by $L^{1/2}$ expresses the error in the
$L$-norm:
\[
 L^{1/2} e_{\rm next}
 = (I - L^{1/2} P^{-1} L^{1/2})(L^{1/2} e) .
\]
Because $0.9 L \preceq P \preceq 1.1 L$, the eigenvalues of
$L^{-1/2} P L^{-1/2}$ lie in $[0.9,\, 1.1]$, so the eigenvalues of its
inverse $L^{1/2} P^{-1} L^{1/2}$ lie in $[1/1.1,\, 1/0.9]$. Hence every
eigenvalue of $I - L^{1/2} P^{-1} L^{1/2}$ has absolute value at most
$\max\{1 - 1/1.1,\, 1/0.9 - 1\} = 1/9$. Therefore each scan contracts
the $L$-norm error by a factor of at least $9$:
\[
 \|e_{\rm next}\|_L \le \frac{1}{9}\|e\|_L .
\]
Starting from $v = 0$ ($e_0 = -v^\star$), after $j$ iterations the
residual satisfies
\[
 \|b - Lv_j\|_2
 = \|L e_j\|_2
 \le \sqrt{\|L\|_2}\,\|e_j\|_L
 \le 9^{-j}\sqrt{\|L\|_2}\,\|v^\star\|_L .
\]
Because $\|L\|_2 \le 2\sum_e g_e + \max_v D_{vv}$,
$\|L^{-1}\|_2 \le 1/\min_v D_{vv}$, and $\|b\|_2$ are all polynomially
bounded in $n + m$, taking $j = O(\log(n+m))$
passes reduces $\|b - Lv_j\|_2$ below $\epsilon$. Only $P$ and a
constant number of $n$-dimensional vectors are stored between scans,
using $\softO(n)$ words. (Appendix~\ref{app:prec-linalg} implements
Step~3 in $\softO(n)$ space using rounded local iterations.)
\end{proof}

\subsection{Local curvature of logarithmic barriers}
\label{app:det-curvature}

Both our sparse flow IPM (Appendix~\ref{app:flow}) and our
deterministic matching algorithm (\S~\ref{sec:det}) rely on the same basic
fact: for a weighted logarithmic barrier with weights $\alpha_i \ge 1$,
moving by a step of length $u < 1$ in the local Hessian norm changes
the Hessian by at most a factor of $(1 - u)^{\pm 2}$. Although this is
a standard consequence of self-concordance~\cite[Theorems~4.1.5--4.1.6]{Nesterov04},
we give a completely elementary, self-contained calculus proof below so
that no background in self-concordant barrier theory is needed.

\begin{lemma}[Local change of curvature]\label{lem:curv}
Let $F$ be a function of either of the following two forms:
\begin{enumerate}[label=(\alph*),leftmargin=1.8em,nosep]
\item A weighted logarithmic barrier plus a convex quadratic:
\[
 F(y) = -\sum_i \alpha_i \log s_i(y) + \tfrac{1}{2} y^\top Q y + c^\top y,
\]
where each $s_i(y) = a_i^\top y - \beta_i > 0$ is a positive affine
function, $\alpha_i \ge 1$, and $Q \succeq 0$.
\item A dual centering objective of the form
\[
 \Psi(q) = \sum_e f_e^*\bigl((B^\top q)_e\bigr) - d^\top q
           + \tfrac{1}{2}(q - q_0)^\top D(q - q_0),
\]
where $D \succeq 0$ and each $f_e^*(z) = \sup_{v\in(0,1)} (z v - f_e(v))$
is the one-dimensional convex conjugate of
$f_e(v) = c_e v - a_e \log v - b_e \log(1 - v)$ with $a_e, b_e \ge 1$.
\end{enumerate}
Write $H = \nabla^2 F(y)$ (or $\nabla^2 \Psi(q)$). If a step $d$
satisfies $u = \|d\|_H < 1$, then the segment from $y$ to $y + d$ stays
strictly inside the domain and the Hessian at $y + d$ satisfies
\[
 (1 - u)^2 H \preceq \nabla^2 F(y + d) \preceq (1 - u)^{-2} H .
\]
\end{lemma}

\begin{proof}
\emph{Part (a): Weighted logarithmic barriers.}
Differentiating $F$ twice gives
\[
 H = \nabla^2 F(y) = \sum_i \frac{\alpha_i}{s_i(y)^2}\, a_i a_i^\top + Q .
\]
For each term $i$, write $u_i = |a_i^\top d| / s_i(y)$ for the relative
change in slack $s_i$. Then
\[
 u^2 = d^\top H d = \sum_i \alpha_i u_i^2 + d^\top Q d \ge \alpha_i u_i^2 \ge u_i^2 ,
\]
where the last step uses $\alpha_i \ge 1$ and $Q \succeq 0$. Hence
$u_i \le u < 1$ for \emph{every} $i$ simultaneously. For any $t \in [0, 1]$,
this implies
\[
 (1 - u) s_i(y) \le s_i(y) + t\,a_i^\top d = s_i(y + td) \le (1 + u) s_i(y) .
\]
In particular, every slack stays strictly positive along the segment.
At $t = 1$, noting that $1 + u \le (1 - u)^{-1}$ (since
$(1-u)(1+u) = 1 - u^2 \le 1$), squaring and taking reciprocals gives
\[
 (1 - u)^2 \frac{1}{s_i(y)^2}
 \le \frac{1}{s_i(y + d)^2}
 \le (1 - u)^{-2} \frac{1}{s_i(y)^2} .
\]
Also $(1 - u)^2 Q \preceq Q \preceq (1 - u)^{-2} Q$ since $Q \succeq 0$
and $0 < 1 - u \le 1$. Multiplying each positive semidefinite
matrix $\alpha_i a_i a_i^\top$ of rank one by the scalar inequality above and
summing over all $i$ (plus $Q$) immediately yields
$(1 - u)^2 H \preceq \nabla^2 F(y + d) \preceq (1 - u)^{-2} H$.

\emph{Part (b): One-dimensional convex conjugates.}
For a single scalar function $f_e(v) = c_e v - a_e \log v - b_e \log(1-v)$
on $(0, 1)$, its derivatives are
\[
 f_e'(v) = c_e - \frac{a_e}{v} + \frac{b_e}{1-v},
 \qquad
 f_e''(v) = \frac{a_e}{v^2} + \frac{b_e}{(1-v)^2} > 0,
 \qquad
 f_e'''(v) = -\frac{2a_e}{v^3} + \frac{2b_e}{(1-v)^3} .
\]
Because $f_e'$ increases strictly from $-\infty$ to $+\infty$ on
$(0, 1)$, for every $z \in \mathbb{R}$ the supremum
$f_e^*(z) = \sup_{v\in(0,1)}(zv - f_e(v))$ is attained at the unique
root $v(z) \in (0, 1)$ of $f_e'(v(z)) = z$. Differentiating
$f_e^*(z) = z v(z) - f_e(v(z))$ gives $(f_e^*)'(z) = v(z)$ and, by the
chain rule on $f_e'(v(z)) = z$,
\[
 (f_e^*)''(z) = v'(z) = \frac{1}{f_e''(v(z))} > 0 .
\]
Now compute the derivative of the scalar function
$\phi_e(z) := \bigl((f_e^*)''(z)\bigr)^{-1/2} = \sqrt{f_e''(v(z))}$:
\[
 \phi_e'(z)
 = \frac{f_e'''(v(z))}{2\sqrt{f_e''(v(z))}}\, v'(z)
 = \frac{f_e'''(v(z))}{2\bigl(f_e''(v(z))\bigr)^{3/2}} .
\]
Because $a_e, b_e \ge 1$, we have
$\frac{1}{v} \le \sqrt{\frac{a_e}{v^2}} \le \sqrt{f_e''(v)}$ and
$\frac{1}{1-v} \le \sqrt{\frac{b_e}{(1-v)^2}} \le \sqrt{f_e''(v)}$.
Therefore
\[
 |f_e'''(v)|
 \le 2\left(\frac{a_e}{v^3} + \frac{b_e}{(1-v)^3}\right)
 \le 2\max\left\{\frac{1}{v},\frac{1}{1-v}\right\}
      \left(\frac{a_e}{v^2} + \frac{b_e}{(1-v)^2}\right)
 \le 2\bigl(f_e''(v)\bigr)^{3/2},
\]
which means $|\phi_e'(z)| \le 1$ for all $z \in \mathbb{R}$.

Now let $z_e = (B^\top q)_e$ and $\Delta z_e = (B^\top d)_e$. The
Hessian of $\Psi$ at $q$ is
$H = \sum_e (f_e^*)''(z_e) b_e b_e^\top + D$, where $b_e$ is column $e$
of $B$. Thus for every $e$,
\[
 u_e := \sqrt{(f_e^*)''(z_e)}\,|\Delta z_e|
 \le \sqrt{d^\top H d} = u < 1 .
\]
Integrating $|\phi_e'| \le 1$ from $z_e$ to $z_e + \Delta z_e$ gives
$|\phi_e(z_e + \Delta z_e) - \phi_e(z_e)| \le |\Delta z_e|$. Dividing
both sides by $\phi_e(z_e) = \bigl((f_e^*)''(z_e)\bigr)^{-1/2}$ yields
\[
 \left|\sqrt{\frac{(f_e^*)''(z_e)}{(f_e^*)''(z_e + \Delta z_e)}} - 1\right|
 \le \sqrt{(f_e^*)''(z_e)}\,|\Delta z_e| = u_e \le u .
\]
Hence $1 - u \le \sqrt{(f_e^*)''(z_e)/(f_e^*)''(z_e + \Delta z_e)} \le 1 + u \le (1-u)^{-1}$.
Squaring and inverting gives
\[
 (1 - u)^2 (f_e^*)''(z_e)
 \le (f_e^*)''(z_e + \Delta z_e)
 \le (1 - u)^{-2} (f_e^*)''(z_e) .
\]
Summing over all $e$ together with $(1-u)^2 D \preceq D \preceq (1-u)^{-2} D$
proves $(1 - u)^2 H \preceq \nabla^2 \Psi(q + d) \preceq (1 - u)^{-2} H$.
\end{proof}

From Lemma~\ref{lem:curv}, two immediate consequences follow by short
calculations (used in Lemma~\ref{lem:det-follow} and
Appendix~\ref{app:flow-precision}).

\begin{corollary}[Barrier gradient and Taylor remainder]\label{cor:barrier-grad-rem}
Under the hypotheses of Lemma~\ref{lem:curv}, assuming $H$ is positive
definite:
\begin{enumerate}[label=\arabic*.,leftmargin=1.5em,nosep]
\item \emph{(Gradient remainder)} For any step $d$ with $u = \|d\|_H < 1$,
\[
 \|\nabla F(y + d) - \nabla F(y) - Hd\|_{H^{-1}}
 \le \frac{u^2}{1 - u} ,
\]
and the same inequality holds for $\Psi(q)$.
\item \emph{(Pure log barrier gradient norm)} For the pure logarithmic
barrier $F(y) = -\sum_i \alpha_i \log s_i(y)$ with $\alpha_i \ge 1$ and
$\nu = \sum_i \alpha_i$, we have $\|\nabla F(y)\|_{H^{-1}} \le \sqrt{\nu}$.
\end{enumerate}
\end{corollary}

\begin{proof}
\emph{Part 1.}
Write $H_t = \nabla^2 F(y + td)$ for $t \in [0, 1]$. By the fundamental
theorem of calculus,
\[
 \nabla F(y + d) - \nabla F(y) - Hd
 = \int_0^1 (H_t - H) d \, dt .
\]
At each $t$, the step $td$ has norm $tu < 1$, so Lemma~\ref{lem:curv}
gives $(1 - tu)^2 H \preceq H_t \preceq (1 - tu)^{-2} H$. Multiplying
on both sides by $H^{-1/2}$ shows that every eigenvalue of
$H^{-1/2}(H_t - H)H^{-1/2}$ lies in
$[(1 - tu)^2 - 1,\; (1 - tu)^{-2} - 1]$. Because
$1 - (1 - tu)^2 = (2tu - t^2u^2) \le \frac{2tu - t^2u^2}{(1-tu)^2} = (1-tu)^{-2} - 1$,
the spectral norm of $H^{-1/2}(H_t - H)H^{-1/2}$ is at most
$(1 - tu)^{-2} - 1$. Therefore
\[
 \|(H_t - H)d\|_{H^{-1}}
 = \bigl\|H^{-1/2}(H_t - H)H^{-1/2}(H^{1/2}d)\bigr\|_2
 \le \bigl((1 - tu)^{-2} - 1\bigr) u .
\]
Integrating from $t = 0$ to $1$ yields
\[
 \|\nabla F(y + d) - \nabla F(y) - Hd\|_{H^{-1}}
 \le \int_0^1 u\bigl((1 - tu)^{-2} - 1\bigr)\,dt
 = \left[\frac{1}{1 - tu} - tu\right]_{t=0}^{t=1}
 = \frac{1}{1 - u} - 1 - u
 = \frac{u^2}{1 - u} .
\]

\emph{Part 2.}
For any nonzero vector $d$, the directional derivative of
$F(y) = -\sum_i \alpha_i \log s_i(y)$ is
$\nabla F(y)^\top d = -\sum_i \alpha_i \frac{a_i^\top d}{s_i(y)}$.
Writing $\alpha_i \frac{a_i^\top d}{s_i(y)} = \sqrt{\alpha_i} \cdot \left(\sqrt{\alpha_i}\frac{a_i^\top d}{s_i(y)}\right)$
and applying Cauchy--Schwarz gives
\[
 |\nabla F(y)^\top d|
 \le \sqrt{\sum_i \alpha_i}\,
     \sqrt{\sum_i \alpha_i \left(\frac{a_i^\top d}{s_i(y)}\right)^2}
 = \sqrt{\nu}\,\|d\|_H .
\]
Substituting $d = H^{-1}\nabla F(y)$ yields
$\|\nabla F(y)\|_{H^{-1}}^2 \le \sqrt{\nu}\,\|\nabla F(y)\|_{H^{-1}}$,
hence $\|\nabla F(y)\|_{H^{-1}} \le \sqrt{\nu}$.
\end{proof}

\section{Computing the Center at a Cost Scale}
\label{app:dense}

Throughout this appendix, fix one cost bit in \S~\ref{sec:dense},
so the auxiliary graph $E_+$ and its integer edge weights
$0 \le z_e \le K$ remain fixed. We prove Lemma~\ref{lem:center-dense}
for the exponentially decaying barrier objective
\[
 F(\widehat x) = \sum_{v\in V}\widehat x_v
                 + \sum_{v\in V}\phi_\tau(s_v)
                 + \sum_{e\in E_+}\phi_\tau(s_e),
 \qquad
 \phi_\tau(s) = -\tau\log(1 - e^{-s/\tau}),
\]
following the framework for Newton steps with box constraints due to Cohen, M\k{a}dry,
Tsipras, and Vladu~\cite[Theorem~4]{CMTV}.

Why does this take only $\softO(K)$ passes? The argument has four
elementary pieces:
\begin{enumerate}[label=\arabic*.,leftmargin=1.5em,nosep]
\item The unique minimizer $\widehat x^*$ lies inside the bounded box
$[0, U]^{2n}$ ($U = K + 2$) with every slack at least $a = \tau/2$
(Lemma~\ref{lem:dense-center-box}).
\item Inside an $\ell_\infty$ trust box of radius $r = a/8 = \tau/16$,
every slack changes by at most $\tau/8$, so the Hessian $H$ varies by
at most a constant factor $e^{\pm 3/4}$ (Lemma~\ref{lem:dense-trial}).
\item Moving a fraction $\lambda = r / U = \Theta(\tau/K)$ toward
$\widehat x^*$ stays inside the trust box and cuts the objective gap
$F(\widehat x) - F(\widehat x^*)$ by a factor $1 - \lambda$; therefore
minimizing a constant-factor sparse quadratic upper bound over the
trust box cuts the gap by $1 - \Omega(\tau/K)$ per step, needing only
$O((K/\tau)\log n) = \softO(K)$ iterations (Lemma~\ref{lem:dense-iterations}).
\item After each step, any slack that dipped below $a$ is repaired back
to $a$ in one scan without ever increasing $F$
(Lemma~\ref{lem:dense-slack-repair}).
\end{enumerate}

\subsection{The centering iteration and its convergence}
\label{app:dense-iteration}

\begin{lemma}[Location of the center]\label{lem:dense-center-box}
$F$ has a unique strictly feasible minimizer $\widehat x^*$. At
$\widehat x^*$, every vertex and edge slack is at least $\tau\log 2$,
and every coordinate satisfies $\widehat x_v^* < K + 1$. In particular,
$\widehat x^* \in [0, U]^{2n}$ with $U = K + 2$, and every slack at
$\widehat x^*$ exceeds $a = \tau/2$.
\end{lemma}

\begin{proof}
The point $\widehat x_v = K + 2$ for all $v$ is strictly feasible
(every vertex slack is $K + 2$ and every edge slack is
$2K + 4 - z_e \ge K + 4$). Because $\phi_\tau''(s) > 0$ on every
vertex slack $s_v = \widehat x_v$, $F$ is strictly convex. Since
$\phi_\tau(s) > 0$, $F(\widehat x) \to +\infty$ whenever any coordinate
goes to $+\infty$ or any slack approaches $0$. Hence $F$ attains its
global minimum at a unique strictly feasible point $\widehat x^*$,
where every partial derivative vanishes:
\[
 0 = \partial_v F(\widehat x^*)
   = 1 - f(s_v) - \sum_{e\ni v} f(s_e)
 \qquad (v \in V).
\]
Because all terms $f(s) = (e^{s/\tau} - 1)^{-1}$ are positive and sum
to $1$, every individual slack satisfies $f(s) \le 1$, i.e.,
$e^{s/\tau} - 1 \ge 1 \implies s \ge \tau \log 2 > \tau/2 = a$.

Finally, suppose for contradiction that $\widehat x_v^* \ge K + 1$ for
some vertex $v$. Then $s_v = \widehat x_v^* \ge 1$, and on every
incident edge $uv \in E_+$ we have
$s_{uv} = \widehat x_u^* + \widehat x_v^* - z_{uv} \ge 0 + (K + 1) - K = 1$.
Since $f$ is decreasing and $v$ has at most $m'$ incident edges,
\[
 f(s_v) + \sum_{e\ni v} f(s_e) \le (m' + 1) f(1) = \frac{m' + 1}{e^{1/\tau} - 1} < 1
\]
by~\eqref{eq:tau-cond}, contradicting $\partial_v F(\widehat x^*) = 0$.
Thus $\widehat x_v^* < K + 1 < U$ for every $v$.
\end{proof}

We initialize every coordinate to $U = K + 2$. At the start of each
iteration, $\widehat x \in [0, U]^{2n}$ and all slacks are at least
$a = \tau/2$. Write $g = \nabla F(\widehat x)$ and
$H = \nabla^2 F(\widehat x)$, so for any displacement $d \in \mathbb{R}^{2n}$,
\[
 d^\top H d = \sum_{v\in V} \phi_\tau''(s_v) d_v^2
              + \sum_{uv \in E_+} \phi_\tau''(s_{uv}) (d_u + d_v)^2 .
\]
Set $r = a/8 = \tau/16$ and define the local trust box
\[
 \mathcal{D}(\widehat x) = \bigl\{d \in \mathbb{R}^{2n} :
   \|d\|_\infty \le r \text{ and } \widehat x + d \in [0, U]^{2n}\bigr\} .
\]

\begin{lemma}[Objective change along a trial step]\label{lem:dense-trial}
For every $d \in \mathcal{D}(\widehat x)$, the entire segment from
$\widehat x$ to $\widehat x + d$ is strictly feasible and satisfies
\begin{equation}\label{eq:dense-taylor}
 g^\top d + \tfrac{1}{2} e^{-3/4}\, d^\top H d
 \le F(\widehat x + d) - F(\widehat x)
 \le g^\top d + \tfrac{1}{2} e^{3/4}\, d^\top H d .
\end{equation}
\end{lemma}

\begin{proof}
Along the segment $\widehat x + td$ ($t \in [0,1]$), each vertex slack
changes by $t d_v$ and each edge slack changes by $t(d_u + d_v)$. Since
$\|d\|_\infty \le r = \tau/16$, every slack changes by at most
$2r = \tau/8$ in magnitude, and thus remains at least
$a - 2r = \tau/2 - \tau/8 = 3\tau/8 > 0$.

Now examine how quickly $\log \phi_\tau''(s)$ can change for
$s \ge 3\tau/8$. From
$\phi_\tau''(s) = \frac{1}{\tau}\frac{e^{s/\tau}}{(e^{s/\tau}-1)^2}$,
taking logarithms and differentiating gives
\[
 \frac{d}{ds}\log \phi_\tau''(s)
 = \frac{1}{\tau} - \frac{2 e^{s/\tau}}{\tau(e^{s/\tau} - 1)}
 = -\frac{e^{s/\tau} + 1}{\tau(e^{s/\tau} - 1)} .
\]
Since $(e^z + 1)/(e^z - 1)$ decreases with $z > 0$, at
$z = s/\tau \ge 3/8$ we have
\[
 \left|\frac{d}{ds}\log \phi_\tau''(s)\right|
 \le \frac{e^{3/8} + 1}{\tau(e^{3/8} - 1)}
 < \frac{6}{\tau}
 \qquad \text{(as } e^{3/8} \approx 1.455\text{)}.
\]
Integrating this bound over a slack change of length at most $\tau/8$
shows that $|\log \phi_\tau''(s(t)) - \log \phi_\tau''(s(0))| \le (6/\tau)(\tau/8) = 3/4$,
so
\[
 e^{-3/4}\phi_\tau''(s(0)) \le \phi_\tau''(s(t)) \le e^{3/4}\phi_\tau''(s(0))
\]
for every vertex and edge slack. Because each term in $\nabla^2 F$ is a
fixed positive semidefinite matrix of rank one times its scalar curvature
$\phi_\tau''(s)$, summing gives
$e^{-3/4} H \preceq \nabla^2 F(\widehat x + td) \preceq e^{3/4} H$ for
all $t \in [0, 1]$. Substituting into Taylor's theorem with integral
remainder,
\[
 F(\widehat x + d) - F(\widehat x)
 = g^\top d + \int_0^1 (1 - t)\, d^\top \nabla^2 F(\widehat x + td) d \, dt,
\]
and using $\int_0^1 (1 - t)\,dt = 1/2$ yields~\eqref{eq:dense-taylor}.
\end{proof}

By flipping the signs of the coordinates on the right and applying the
spectral sparsifier computed in one pass by Lemma~\ref{lem:det-sparsify} with
relative error $1/10$ to the edge terms (then undoing the sign flip and
adding the exact vertex diagonal), we construct in one pass a sparse
matrix $\widetilde H$ in memory satisfying
$0.9 H \preceq \widetilde H \preceq 1.1 H$. Setting $\ell = 1/8$ and
$h = 2$, observe that
$1.1\ell = 0.1375 < e^{-3/4}/2 \approx 0.236$ and
$0.9 h = 1.8 > e^{3/4}/2 \approx 1.059$. Therefore, defining the lower
and upper quadratic models
\[
 q_j(d) = g^\top d + j\, d^\top \widetilde H d
 \qquad (j \in \{\ell, h\}),
\]
Lemma~\ref{lem:dense-trial} immediately implies that for every
$d \in \mathcal{D}(\widehat x)$,
\begin{equation}\label{eq:dense-model}
 q_\ell(d) \le F(\widehat x + d) - F(\widehat x) \le q_h(d) .
\end{equation}
We minimize $q_h(d)$ over $d \in \mathcal{D}(\widehat x)$ locally in
memory to choose the trial step. After taking the step, some slacks may
lie in $[3a/4, a)$. The next lemma restores all slacks to at least $a$
in a single pass without increasing $F$.

\begin{lemma}[Restoring the slacks after a trial step]\label{lem:dense-slack-repair}
From any trial point $x = \widehat x + d$ with $d \in \mathcal{D}(\widehat x)$,
one scan produces a point $x^+ \in [0, U]^{2n}$ with all vertex and
edge slacks at least $a$ and $F(x^+) \le F(x)$.
\end{lemma}

\begin{proof}
First, raise every coordinate $x_v < a$ up to $a$. While $x_v \le a$,
its vertex slack satisfies $s_v \le a = \tau/2$, so
$f(s_v) \ge f(\tau/2) = 1/(e^{1/2} - 1) > 1.54 > 1$. Hence the partial
derivative is strictly negative throughout the raise:
\[
 \partial_v F = 1 - f(s_v) - \sum_{e\ni v} f(s_e) \le 1 - f(a) < 0 .
\]
Raising these coordinates therefore decreases $F$, keeps every
coordinate in $[a, U]$, and can only increase incident edge slacks.

Next, hold all coordinates on the right fixed. In one scan over $E_+$,
compute for each left vertex $u \in L$ its largest edge slack deficit
\[
 \delta_u = \max\bigl(\{0\} \cup \{a - s_{uv} : uv \in E_+\}\bigr),
\]
and replace $x_u$ by $x_u + \delta_u$. Since every edge connects $L$ to
$R$, raising left coordinates affects disjoint edge sets and increases
every slack at $u$ by exactly $\delta_u$, ensuring all edge slacks at
$u$ are at least $a$. Whenever $\delta_u > 0$, some edge $uv$ attains
the maximum deficit, so $s_{uv} \le a$ throughout the entire raise of
$x_u$; thus $\partial_u F \le 1 - f(s_{uv}) \le 1 - f(a) < 0$
throughout, guaranteeing that $F$ decreases. Finally, at the end of the
raise this attaining edge has $s_{uv} = a$, so the new value of $x_u$
is $a + z_{uv} - x_v \le z_{uv} \le K < U$ (because $x_v \ge a$). Thus
$x^+ \in [0, U]^{2n}$ and $F(x^+) \le F(x)$.
\end{proof}

\begin{framed}
\small
\setlength{\parindent}{0pt}
\algcaption{\textsc{BarrierCenter}}
\label{alg:center}\par
\textbf{Input:} Pass access to the auxiliary edge stream $E_+$ with
weights $0 \le z_e \le K$, side size $n \ge 2$, assignment edge count
$m'$, and $1 \le K \le n$.\par
\textbf{Output:} Strictly feasible $\widehat x \in [0, U]^{2n}$ with
$\|\nabla F(\widehat x)\|_\infty < \eta_c = n^{-8}$.\par
\smallskip
\begin{enumerate}[label=\arabic*.,leftmargin=1.5em,topsep=3pt,itemsep=3pt,parsep=0pt]
\item Set $A = m' + 2n$ and start with $b = 1$; double $b$ until
$2^b \ge 2 + A n^3$. Set $\tau = 1/(4b)$, $\eta_c = n^{-8}$,
$U = K + 2$, $a = \tau/2$, and $r = a/8$. Initialize every coordinate
$\widehat x_v = U$.
\item Scan $E_+$ to compute the gradient $g = \nabla F(\widehat x)$.
If $\|g\|_\infty < \eta_c$, return $\widehat x$.
\item In one scan, construct the relative $1/10$ sparse Hessian
approximation $\widetilde H$ via Lemma~\ref{lem:det-sparsify}. In
memory, compute a minimizer $w \in \mathcal{D}(\widehat x)$ of the
upper quadratic model $q_h(d) = g^\top d + 2\, d^\top \widetilde H d$.
\item Set $\widehat x \gets \widehat x + w$, raise every coordinate
below $a$ to $a$, and scan $E_+$ once to raise each left coordinate $u$
by $\max(\{0\} \cup \{a - s_{uv} : uv \in E_+\})$ (as in
Lemma~\ref{lem:dense-slack-repair}). Return to Step~2.
\end{enumerate}
\end{framed}

Notice that Step~1's doubling loop terminates with
$\log_2(2 + A n^3) \le b < 2\log_2(2 + A n^3)$, so $\tau = 1/(4b)$ is a
power of two with $1/\tau = \Theta(\log(m' + n))$. Moreover
$e^{1/(4\tau)} = e^b > 2^b \ge 2 + A n^3$, which immediately verifies
both inequalities in~\eqref{eq:tau-cond}.

\begin{lemma}[Convergence to the gradient tolerance]\label{lem:dense-iterations}
Algorithm~\ref{alg:center} terminates after $O((U/\tau)\log n)$
iterations and returns a point $\widehat x \in [0, U]^{2n}$ with
$\|\nabla F(\widehat x)\|_\infty < \eta_c$.
\end{lemma}

\begin{proof}
At any gradient test in Step~2, let $G = F(\widehat x) - F(\widehat x^*) \ge 0$
be the remaining objective gap to the unknown center $\widehat x^*$.

\emph{Step 1: One update cuts $G$ by a factor $1 - \beta$.}
Set $\lambda = r/U$ and consider the comparison displacement
$d_0 = \lambda(\widehat x^* - \widehat x)$. Because both $\widehat x$
and $\widehat x^*$ lie in $[0, U]^{2n}$ (by the iterate invariant and
Lemma~\ref{lem:dense-center-box}), every coordinate of
$\widehat x^* - \widehat x$ has magnitude at most $U$, so
$\|d_0\|_\infty \le \lambda U = r$ and $\widehat x + d_0 \in [0, U]^{2n}$.
Thus $d_0 \in \mathcal{D}(\widehat x)$. By convexity of $F$,
\[
 F(\widehat x + d_0) - F(\widehat x)
 \le (1 - \lambda)F(\widehat x) + \lambda F(\widehat x^*) - F(\widehat x)
 = -\lambda G .
\]
Combining this with the lower quadratic bound in~\eqref{eq:dense-model}
gives $q_\ell(d_0) \le -\lambda G$. Now scale $d_0$ down by
$t = \ell / h = 1/16 \in (0, 1)$. Since $0$ and $d_0$ belong to the
convex set $\mathcal{D}(\widehat x)$, the shorter step $t d_0$ also
lies in $\mathcal{D}(\widehat x)$. Its linear term scales by $t$ and
its quadratic term scales by $t^2$, so
\[
 q_h(t d_0)
 = t\, g^\top d_0 + h t^2\, d_0^\top \widetilde H d_0
 = t\bigl(g^\top d_0 + \ell\, d_0^\top \widetilde H d_0\bigr)
 = t\, q_\ell(d_0)
 \le -t\lambda G .
\]
Because $w$ minimizes $q_h$ over $\mathcal{D}(\widehat x)$, we have
$q_h(w) \le q_h(t d_0) \le -t\lambda G$. Applying the upper bound
in~\eqref{eq:dense-model} to $w$ and Lemma~\ref{lem:dense-slack-repair}
to the slack repair gives, with $\beta = t\lambda = r/(16U)$,
\[
 G_{\rm next} \le F(\widehat x + w) - F(\widehat x^*)
 \le G + q_h(w) \le (1 - \beta) G .
\]

\emph{Step 2: Small gap forces the gradient test to pass.}
If some coordinate derivative still had $|g_v| \ge \eta_c$, moving
coordinate $v$ alone downhill would decrease $F$ appreciably. Along any
move of length at most $r$ along one coordinate, every slack stays at
least $3\tau/8$, where $f(3\tau/8) = 1/(e^{3/8} - 1) < 2.2$ and hence
$\phi_\tau''(s) = f(s)(1+f(s))/\tau < 10/\tau < 100/\tau$. Since at
most $A = m' + 2n$ barrier terms depend on $\widehat x_v$, the second
derivative of $F$ along coordinate $v$ is at most $L = 100 A/\tau$.
Moving coordinate $v$ downhill by $b_0 = \eta_c / L$ (note
$b_0 = \eta_c \tau / (100 A) < \tau/16 = r$) keeps all slacks strictly
positive and decreases $F$ by at least
\[
 b_0 |g_v| - \tfrac{1}{2} L b_0^2
 \ge \frac{\eta_c^2}{L} - \frac{\eta_c^2}{2L}
 = \frac{\eta_c^2}{2L} .
\]
Because the moved point has strictly positive slacks, its objective is
at least the global minimum $F(\widehat x^*)$. Therefore, whenever
$G < G_{\rm stop} := \eta_c^2/(2L)$, every coordinate must satisfy
$|g_v| < \eta_c$ and Step~2 terminates.

\emph{Step 3: Counting iterations.}
At initialization ($\widehat x_v = U$), every slack exceeds $a = \tau/2$,
so each of the at most $A$ barrier terms is at most
$\phi_\tau(\tau/2) = -\tau\log(1 - e^{-1/2}) < \tau$. Since
$F(\widehat x^*) > 0$, the initial gap is at most
$B_0 = 2nU + A\tau$. After $j$ updates,
\[
 G \le (1 - \beta)^j B_0 \le e^{-j\beta} B_0 .
\]
Choosing $j = \lceil \beta^{-1} \log(2 B_0 / G_{\rm stop}) \rceil$
forces $G < G_{\rm stop}$. Since $\beta^{-1} = 16U/r = 256U/\tau$ and
$B_0 / G_{\rm stop}$ is polynomial in $n$, the algorithm terminates in
$O((U/\tau)\log n)$ iterations.
\end{proof}

\begin{proof}[Proof of Lemma~\ref{lem:center-dense}]
Each iteration of Algorithm~\ref{alg:center} takes three deterministic
passes (gradient scan, Hessian sparsification, and slack repair) and
$\softO(n)$ words. By Lemma~\ref{lem:dense-iterations}, there are
$O((U/\tau)\log n) = \softO(K)$ iterations since $U = K + 2$ and
$1/\tau = O(\log n)$. Appendix~\ref{app:dense-model} implements
the same iteration in finite precision using $\softO(n)$ space, with a
small additive model tolerance $\epsilon$ that preserves the exact same
$\softO(K)$ pass bound.
\end{proof}

\section{Analysis of the Flow IPM}
\label{app:flow}

This appendix develops and analyzes the streaming flow interior point
method (IPM) of Theorem~\ref{thm:flow} in exact real arithmetic,
following the electrical flow framework of Cohen, M\k{a}dry, Sankowski,
and Vladu~\cite{CMSV}.
Appendix~\ref{app:flow-start} introduces the barrier and explains how
every arc flow is reconstructed on the fly from the stored vertex
potentials and barrier weights. Appendices~\ref{app:flow-dir}
and~\ref{app:flow-update} present one iteration (computing an
electrical direction, testing congestion, and either taking a progress
step or increasing barrier weights). Appendix~\ref{app:flow-bounds}
proves the demand drift, memory, and pass bounds of
Theorem~\ref{thm:flow}. The bounded precision implementation in
$\softO(N + M^{1/2+3\eta})$ space is given in
Appendix~\ref{app:flow-precision}.

\subsection{The barrier and the initial state}
\label{app:flow-start}

Let $d^0 = B(\ones/2)$ be the prescribed net outflow vector (which
equals $\sigma$ on our augmented assignment network). We want to solve
the unit capacity minimum cost flow LP
\[
 \min_{h\in[0,1]^E} c^\top h
 \qquad\text{subject to}\qquad Bh = d^0 .
\]
To keep every arc flow strictly inside $(0, 1)$, we place a weighted
logarithmic barrier on both endpoints ($h_e > 0$ and $1 - h_e > 0$).
Given barrier weights $a_e, b_e \ge 1$ on each arc and a scalar barrier
parameter $\mu > 0$, consider
\[
 \min_{0 < h < \ones}\;
 \underbrace{c^\top h - \mu\sum_{e\in E}\bigl(a_e\log h_e + b_e\log(1 - h_e)\bigr)}_{F_\mu(h)}
 \qquad\text{subject to}\qquad Bh = d^0 .
\]

\paragraph{Implicit flow representation via vertex potentials.}
Introducing a Lagrange multiplier (potential) $\pi_v$ for each vertex
balance equation $(Bh)_v = d^0_v$ gives the Lagrangian
\[
 L(h, \pi) = F_\mu(h) + \sum_{v} \pi_v\bigl((Bh)_v - d^0_v\bigr) .
\]
For an arc $e = (u, v)$, increasing $h_e$ increases $(Bh)_u$ by $1$ and
decreases $(Bh)_v$ by $1$, so $\partial L / \partial h_e = 0$ reads
\begin{equation}\label{eq:cmsv-root}
 r_e := c_e + \pi_u - \pi_v
 = c_e + (B^\top \pi)_e
 = \mu\left(\frac{a_e}{h_e} - \frac{b_e}{1 - h_e}\right) .
\end{equation}
For fixed $\mu > 0$ and $a_e, b_e > 0$, the right hand side of
\eqref{eq:cmsv-root} is strictly decreasing from $+\infty$ to $-\infty$
as $h_e$ ranges over $(0, 1)$. Therefore, given $\mu$, $\pi$, and the
arc's weight pair $(a_e, b_e)$, equation~\eqref{eq:cmsv-root} uniquely
determines $h_e \in (0, 1)$. In the streaming model, we never store the
$M$-dimensional flow vector $h$; we store only $\mu$, the $N$ vertex
potentials $\pi_v$, and a dictionary of weight pairs $(a_e, b_e)$ that
have changed from their defaults. Whenever an arc arrives in a scan, we
recover $h_e$ on the fly from~\eqref{eq:cmsv-root}.

\paragraph{Initial state and automatic complementary slackness.}
Pick a cost bound $C \ge \max\{1, \max_e |c_e|\}$ (a power of two).
Set $\pi = 0$, $\mu = C$, and default arc weights
\[
 a_e = 2 + \frac{c_e}{2C}, \qquad b_e = 2 .
\]
Notice that $a_e \in [3/2, 5/2]$ and $b_e = 2$ (so $a_e, b_e \ge 1$ and
initial total weight $\sum_e (a_e + b_e) \le \frac{9}{2}M$), and at
$h_e = 1/2$ the right hand side of~\eqref{eq:cmsv-root} is
$C(2a_e - 2b_e) = c_e = r_e$. Thus $h = \ones/2$ satisfies both
$Bh = d^0$ and~\eqref{eq:cmsv-root} with an empty weight dictionary.

Moreover, as long as $h$ is defined by~\eqref{eq:cmsv-root}, we get an
immediate bound on the complementary slackness error $\Gamma(h, \pi)$:
\begin{itemize}[leftmargin=1.5em,nosep]
\item If $r_e > 0$, multiplying~\eqref{eq:cmsv-root} by $h_e > 0$ gives
$r_e h_e = \mu a_e - \mu b_e \frac{h_e}{1-h_e} \le \mu a_e$.
\item If $r_e < 0$, multiplying~\eqref{eq:cmsv-root} by $-(1-h_e) < 0$
gives $(-r_e)(1 - h_e) = \mu b_e - \mu a_e \frac{1-h_e}{h_e} \le \mu b_e$.
\end{itemize}
Summing over all arcs yields
\begin{equation}\label{eq:cmsv-gamma-mu}
 \Gamma(h, \pi) \le \mu\sum_{e\in E}(a_e + b_e) .
\end{equation}
Thus, as long as the total weight stays $O(M)$, lowering $\mu$ below
$M^{-12}/100$ automatically guarantees $\Gamma(h, \pi) \le M^{-10}$.

\subsection{Electrical directions and predictor steps}
\label{app:flow-dir}

Suppose the current flow $h$ satisfies~\eqref{eq:cmsv-root} at
parameter $\mu$, and we wish to reduce $\mu$ to $(1 - \delta)\mu$. To
see how $h$ should move to $h + \delta x$, expand the barrier objective
at parameter $(1 - \delta)\mu$: keeping $\pi$ and weights fixed, the
first derivative at $h_e$ is
\[
 r_e - (1 - \delta)\mu\left(\frac{a_e}{h_e} - \frac{b_e}{1 - h_e}\right)
 = \delta r_e
\]
by~\eqref{eq:cmsv-root}, and the second derivative is $\mu J_e$ (to
leading order), where
\[
 J_e = \frac{a_e}{h_e^2} + \frac{b_e}{(1 - h_e)^2} .
\]
For a direction satisfying $Bx = 0$, the second-order Taylor
change in $F_{(1-\delta)\mu}(h + \delta x)$ is
$\delta^2\sum_e r_e x_e + \frac{1}{2}\mu\delta^2\sum_e J_e x_e^2$.
Dividing by $\mu\delta^2$ gives the local quadratic minimization
\begin{equation}\label{eq:cmsv-quad}
 \min_{Bx = 0}\; \sum_{e\in E}\left(\frac{r_e}{\mu} x_e + \tfrac{1}{2} J_e x_e^2\right) .
\end{equation}

\paragraph{Rewriting \eqref{eq:cmsv-quad} as a resistor network.}
Split each arc $e = (u, v)$ by introducing a private vertex $w_e$ and
two directed edges, called \emph{legs}, $u \to w_e$ (leg $0$) and
$v \to w_e$ (leg $1$), with current flows, weights, and resistances
\[
 (f_{e,0}, f_{e,1}) = (h_e, 1 - h_e),
 \qquad
 (\nu_{e,0}, \nu_{e,1}) = (a_e, b_e),
 \qquad
 r_{e,i} = \frac{\nu_{e,i}}{f_{e,i}^2} \quad (i \in \{0,1\}).
\]
(We use $r_i$ for a leg resistance and $r_e = c_e + (B^\top\pi)_e$ for
an arc reduced cost.) Observe that $r_{e,0} f_{e,0} - r_{e,1} f_{e,1} = a_e/h_e - b_e/(1-h_e) = r_e/\mu$
and $r_{e,0} + r_{e,1} = J_e$. If we route currents
$I_{e,0} = f_{e,0} + x_e$ and $I_{e,1} = f_{e,1} - x_e$ on the two
legs, then $w_e$ still receives $I_{e,0} + I_{e,1} = 1$, net outflow
changes by $+x_e$ at $u$ and $-x_e$ at $v$, and half the electrical
energy of the pair is
\[
 \tfrac{1}{2} r_{e,0}(f_{e,0} + x_e)^2 + \tfrac{1}{2} r_{e,1}(f_{e,1} - x_e)^2
 = \tfrac{1}{2}(a_e + b_e) + \frac{r_e}{\mu} x_e + \tfrac{1}{2} J_e x_e^2 .
\]
Thus minimizing electrical energy over the leg network solves
\eqref{eq:cmsv-quad} identically.

\paragraph{Adding ground edges to allow controlled demand drift.}
To prevent a few legs carrying little flow from creating huge voltage spikes (which
would force tiny step sizes $\delta$), we allow a small amount of
current to leak to a single extra vertex $\mathsf{g}$, called
\emph{ground}. Connect every network vertex $v$ to $\mathsf{g}$ by a
ground edge $v \to \mathsf{g}$ of resistance $1/D_{vv}$ (conductance
$D_{vv} > 0$), collecting the values $D_{vv}$ into a diagonal matrix
$D$. Sending current $I_{v\mathsf{g}}$ to ground costs
$I_{v\mathsf{g}}^2 / D_{vv}$ in energy and shifts the divergence at $v$
by $-I_{v\mathsf{g}}$.

\begin{definition}[The electrical flow for one step]\label{def:flow-electrical}
Let $\mathcal{I}(v)$ be the set of legs leaving network vertex $v$, and
let $d_v^{\rm leg} = \sum_{i\in\mathcal{I}(v)} f_i$ be the current
outflow of $v$ on those legs. A candidate current assigns real numbers
$I_i$ to all $2M$ legs and $I_{v\mathsf{g}}$ to all $N$ ground edges
such that
\[
 \sum_{i\in\mathcal{I}(v)} I_i + I_{v\mathsf{g}} = d_v^{\rm leg}
 \quad (\text{every network vertex } v),
 \qquad
 I_{e,0} + I_{e,1} = 1
 \quad (\text{every private vertex } w_e).
\]
The \emph{electrical flow} $(\widehat f, \widehat I_{\mathsf{g}})$ is
the unique feasible current minimizing the strictly convex electrical
energy
\[
 \mathcal{E}(I) = \sum_{i\ \text{leg}} r_i I_i^2
                  + \sum_{v} \frac{I_{v\mathsf{g}}^2}{D_{vv}} .
\]
\end{definition}

Note that $I_i = f_i$, $I_{v\mathsf{g}} = 0$ is always feasible and has
energy $\sum_i r_i f_i^2 = \sum_i \nu_i$, so the minimum energy
satisfies $\mathcal{E} \le \sum_i \nu_i$.

\paragraph{Ohm's law and eliminating the private vertices.}
To find $\widehat f$ using only $N$ vertex variables (instead of
$N + M$), introduce Lagrange multipliers (\emph{voltages}) $\phi_v$ at
network vertices $v$ and $\psi_e$ at private vertices $w_e$ (fixing the
reference voltage at ground $\mathsf{g}$ to $0$). Differentiating the
Lagrangian
\[
 \tfrac{1}{2}\mathcal{E}(I)
 + \sum_v \phi_v\left(d_v^{\rm leg} - \sum_{i\in\mathcal{I}(v)} I_i - I_{v\mathsf{g}}\right)
 + \sum_e \psi_e(I_{e,0} + I_{e,1} - 1)
\]
with respect to the currents gives Ohm's law on every edge:
\[
 r_{e,0}\widehat f_{e,0} = \phi_u - \psi_e,
 \qquad
 r_{e,1}\widehat f_{e,1} = \phi_v - \psi_e,
 \qquad
 \widehat I_{v\mathsf{g}} = D_{vv}\phi_v .
\]
Subtracting the second equation from the first and substituting
$\widehat f_{e,1} = 1 - \widehat f_{e,0}$ eliminates $\psi_e$:
\[
 (r_{e,0} + r_{e,1})\widehat f_{e,0} - r_{e,1} = \phi_u - \phi_v .
\]
Define the series conductance $g_e = 1/(r_{e,0} + r_{e,1})$ and the
split $t_e = r_{e,1}/(r_{e,0} + r_{e,1})$ at zero voltage difference, so
$\widehat f_{e,0} = t_e + g_e(\phi_u - \phi_v)$. Next, observe how the
leg balance at each network vertex $x$ relates to $B$: on arc $e=(u,v)$,
the leg outflow changes by $\widehat f_{e,0} - h_e$ at $u$ and by
$(1 - \widehat f_{e,0}) - (1 - h_e) = -(\widehat f_{e,0} - h_e)$ at $v$.
Summing over all arcs gives $B(\widehat f_0 - h) + D\phi = 0$, where
$\widehat f_0 = (\widehat f_{e,0})_e$. Substituting
$\widehat f_0 = t + \diag(g)B^\top\phi$ produces an $N \times N$
grounded Laplacian system for the voltages $\phi$:
\begin{equation}\label{eq:cmsv-kron}
 \bigl(B\diag(g)B^\top + D\bigr)\phi = B(h - t),
 \qquad
 \widehat f_{e,0} = t_e + g_e(\phi_u - \phi_v),
 \qquad
 \widehat f_{e,1} = 1 - \widehat f_{e,0} .
\end{equation}
Algorithm~\ref{alg:linear} solves~\eqref{eq:cmsv-kron} in $\softO(1)$
passes and $\softO(N)$ space. Once $\phi$ is stored in memory, any scan
recovers $\widehat f_{e,0}$ and $\widehat f_{e,1}$ on the fly.

\paragraph{Congestion test and parameter choices.}
Moving a fraction $\delta$ toward $\widehat f$ gives the predicted flow
$h^{\rm pred} = h + \delta(\widehat f_0 - h)$ with divergence change
$B h^{\rm pred} - Bh = \delta B(\widehat f_0 - h) = -\delta D\phi$.
To keep every leg flow $h_i^{\rm pred} = (1-\delta)f_i + \delta\widehat f_i$
safely positive and the quadratic approximation accurate, we measure
the relative size of the electrical current on each leg.

\begin{definition}[Congestion of an electrical direction]\label{def:flow-congestion}
The \emph{congestion} of leg $i$ is $\rho_i = |\widehat f_i| / f_i$.
For $p \ge 1$, define the weighted $\ell_p$ norm over all $2M$ legs by
$\|y\|_{\nu,p} = (\sum_i \nu_i |y_i|^p)^{1/p}$. The step acceptance
test uses the cubic sum $S_3 = \|\rho\|_{\nu,3}^3 = \sum_i \nu_i \rho_i^3$.
\end{definition}

Note that the energy bound $\mathcal{E} \le \sum_i \nu_i$ translates
directly into
\begin{equation}\label{eq:cmsv-energy-bound}
 \mathcal{E}
 = \sum_{i} \nu_i \rho_i^2 + \phi^\top D \phi
 \le \sum_{i} \nu_i .
\end{equation}
For $0 \le \eta \le 1/14$ and $\ell$ a sufficiently large universal
constant times $1 + \log(MC)$, we set the four analysis parameters:
\begin{equation}\label{eq:cmsv-params}
 Q = \ell^4 M^{1/2-\eta},
 \qquad
 \delta = (1000 Q)^{-1},
 \qquad
 H = M^{1/2-3\eta},
 \qquad
 R = H^4 = M^{2-12\eta} .
\end{equation}
We group $\lceil M^{2\eta} \rceil$ accepted steps into a \emph{phase}.
At the start of each phase, set $A_v = \sum_{e\ni v}(a_e + b_e)$ and
freeze the ground conductances $D_{vv} = A_v / R$ for the duration of
the phase. (Every vertex is nonisolated and $a_e, b_e \ge 1$, so
$D_{vv} \ge 1/R$ and $\operatorname{tr} D = 2\sum_e(a_e + b_e)/R = O(M/R)$
whenever total barrier weight is $O(M)$.)

\emph{Intuition for the exponents in~\eqref{eq:cmsv-params}.}
Each accepted step shrinks $\mu$ by $1 - \delta$, so reaching
$\mu \le M^{-12}/100$ takes $\softO(1/\delta) = \softO(Q) = \softO(M^{1/2-\eta})$
accepted steps, split into $\softO(Q / M^{2\eta}) = \softO(M^{1/2-3\eta})$
phases. Each accepted step drops electrical energy by at most $O(Q^2)$,
so one phase of $M^{2\eta}$ steps drops energy by at most
$O(M^{2\eta} Q^2) = \softO(M)$, matching the total energy ceiling
$O(M)$. Across all phases, the total energy budget available for
rounds that increase weights is $\softO(M^{3/2-3\eta})$. Every rejected
round increases energy by $\Omega(Q^2)$, bounding rejected rounds by
$\softO(M^{3/2-3\eta}/Q^2) = \softO(M^{1/2-\eta})$. Every individual
weight update increases energy by $\Omega(H^2)$, bounding the weight
dictionary size by $\softO(M^{3/2-3\eta}/H^2) = \softO(M^{1/2+3\eta})$.
Finally, total ground leakage is $\softO(M/\sqrt{R}) = \softO(M^{6\eta})$.

\begin{framed}
\small
\setlength{\parindent}{0pt}
\algcaption{\textsc{FlowIPM}}
\label{alg:flow}\par
\textbf{Input:} Pass access to a stream of $M$ unit capacity arcs on
$N$ nonisolated vertices, cost bound $C \ge \max\{1, \max_e |c_e|\}$,
and $0 \le \eta \le 1/14$.\par
\textbf{Output:} Potentials $\pi$, final barrier parameter $\mu$, and a
dictionary of changed weights defining the flow $h$ of
Theorem~\ref{thm:flow}.\par
\smallskip
\begin{enumerate}[label=\arabic*.,ref=\arabic*,leftmargin=1.5em,topsep=3pt,itemsep=2pt,parsep=0pt]
\item \textbf{Initialize.} Round $C$ up to a power of two. Set
$\pi = 0$, $\mu = C$, and start with an empty weight dictionary
(default arc weights $(2 + c_e/(2C), 2)$).
\item \textbf{Start a phase.} In one scan, compute
$D_{vv} = R^{-1}\sum_{e\ni v}(a_e + b_e)$ for every vertex $v$. Freeze
$D$ and reset the counter for accepted steps in the phase to $0$.
\item \textbf{Compute and test an electrical direction.} Call
\textsc{ElectricalDirection} (Algorithm~\ref{alg:electric}) to obtain
voltages $\phi$ and cubic congestion sum $S_3$.
\begin{itemize}[leftmargin=1.2em,nosep]
\item \emph{Accept ($S_3 \le Q^3$):} Call \textsc{Progress}
(Algorithm~\ref{alg:progress}) to update $(\pi, \mu)$ and increment the
phase counter.
\item \emph{Reject ($S_3 > Q^3$):} Keep $\pi$ and $\mu$ fixed. In one
scan, select all legs $i$ satisfying $f_i \ge 1/H$ and
$\rho_i \ge \ell^8 H$. For each selected leg $i$, add
$(\nu_i/f_i)(f_0, f_1)$ to its arc's weight pair $(a_e, b_e)$ (using
the arc's weights at the start of the scan if both legs are selected)
and update the dictionary.
\end{itemize}
\item \textbf{Check termination.} If $\mu \le M^{-12}/100$, return
$(\pi, \mu)$ and the dictionary. If the phase counter reaches
$\lceil M^{2\eta} \rceil$, start a new phase at Step~2; otherwise
repeat Step~3 with the same $D$.
\end{enumerate}
\end{framed}

\begin{framed}
\small
\setlength{\parindent}{0pt}
\algcaption{\textsc{ElectricalDirection}}
\label{alg:electric}\par
\textbf{Input:} Pass access to the arc stream, current $(\pi, \mu)$,
weight dictionary, and frozen diagonal $D$.\par
\textbf{Output:} Voltages $\phi$ solving~\eqref{eq:cmsv-kron} and cubic
congestion sum $S_3$.\par
\smallskip
\begin{enumerate}[label=\arabic*.,ref=\arabic*,leftmargin=1.5em,topsep=3pt,itemsep=2pt,parsep=0pt]
\item \textbf{Build the system.} In one scan, recover $h_e$ from
\eqref{eq:cmsv-root}, compute $g_e, t_e$, and accumulate $B(h - t)$ in
memory.
\item \textbf{Solve for $\phi$.} Solve
$(B\diag(g)B^\top + D)\phi = B(h - t)$ via \textsc{GroundedSolve}
(Algorithm~\ref{alg:linear}).
\item \textbf{Measure congestion.} In one scan, recover
$\widehat f_{e,0} = t_e + g_e(\phi_u - \phi_v)$ and
$\widehat f_{e,1} = 1 - \widehat f_{e,0}$, and accumulate
$S_3 = \sum_e(\nu_{e,0}\rho_{e,0}^3 + \nu_{e,1}\rho_{e,1}^3)$. Return
$(\phi, S_3)$.
\end{enumerate}
\end{framed}

\subsection{Taking a progress step and increasing weights}
\label{app:flow-update}

On an accepted step ($S_3 \le Q^3$), we set $\mu' = (1 - \delta)\mu$.
The predicted flow $h^{\rm pred} = h + \delta(\widehat f_0 - h)$ is
close to satisfying~\eqref{eq:cmsv-root} at $\mu'$, but not exact; we
therefore compute updated vertex potentials $\pi' = -\mu' q_*$ so that
the flow $h'$ reconstructed from~\eqref{eq:cmsv-root} has divergence
very close to $d_{\rm pred} = B h^{\rm pred}$. Specifically, writing
$q = -\pi/\mu'$ and denoting by $v(q)$ the vector of roots of
\eqref{eq:cmsv-root} at potential $-\mu' q$ and parameter $\mu'$, we
solve the $N$-variable centering equation
\begin{equation}\label{eq:cmsv-center-eq}
 B v(q) - d_{\rm pred} + D(q - q_0) = 0,
 \qquad\text{where}\qquad
 \pi_0 = \pi - \frac{\mu\delta}{1 - \delta}\phi, \quad q_0 = -\frac{\pi_0}{\mu'} .
\end{equation}
Why is this easy to solve by Newton's method? Implicitly differentiating
$c_e/\mu' - (B^\top q)_e = a_e/v_e - b_e/(1 - v_e)$ with respect to
$q$ gives $\frac{\partial v_e}{\partial (B^\top q)_e} = 1/j_e$, where
$j_e = a_e/v_e^2 + b_e/(1 - v_e)^2$. Hence the Jacobian of the
left hand side of~\eqref{eq:cmsv-center-eq} is the grounded Laplacian
$B\diag(j^{-1})B^\top + D$, which Algorithm~\ref{alg:linear} solves in
$\softO(1)$ passes. As shown in Lemma~\ref{lem:drift}, $q_0$ starts
well inside the region of quadratic convergence of Newton's method, so
$O(\log(MC))$ Newton steps converge to $q_*$.

\begin{framed}
\small
\setlength{\parindent}{0pt}
\algcaption{\textsc{Progress}}
\label{alg:progress}\par
\textbf{Input:} Current $(\pi, \mu)$ and weights $(a, b)$, diagonal
$D$, step size $\delta$, and voltages $\phi$ from an accepted direction.\par
\textbf{Output:} Updated potentials $\pi'$ and parameter $\mu'$.\par
\smallskip
\begin{enumerate}[label=\arabic*.,ref=\arabic*,leftmargin=1.5em,topsep=3pt,itemsep=2pt,parsep=0pt]
\item \textbf{Predict target divergence.}
Set $\mu' = (1 - \delta)\mu$, $\pi_0 = \pi - \frac{\mu\delta}{1-\delta}\phi$,
and $q_0 = -\pi_0/\mu'$. In one scan, compute
$h_e^{\rm pred} = (1 - \delta)h_e + \delta\widehat f_{e,0}$ and
accumulate $d_{\rm pred} = B h^{\rm pred}$ in memory. Initialize
$q = q_0$.
\item \textbf{Center by Newton's method.}
Repeat until the residual $s_c = B v(q) - d_{\rm pred} + D(q - q_0)$
vanishes: in one scan reconstruct $v_e = v_e(q)$ from~\eqref{eq:cmsv-root} at potential
$-\mu' q$ and parameter $\mu'$, accumulate $s_c$, and solve the
grounded Laplacian system
\[
 \bigl(B\diag(j^{-1})B^\top + D\bigr)\Delta q = -s_c,
 \qquad j_e = \frac{a_e}{v_e^2} + \frac{b_e}{(1 - v_e)^2},
\]
via Algorithm~\ref{alg:linear}; update $q \gets q + \Delta q$. Return
$\pi' = -\mu' q$ and $\mu'$.
\end{enumerate}
\end{framed}

On a rejected step ($S_3 > Q^3$), we keep $(\pi, \mu)$ fixed and select
all legs satisfying
\begin{equation}\label{eq:cmsv-selection}
 f_i \ge H^{-1}, \qquad \rho_i \ge \ell^8 H .
\end{equation}
For each selected leg $i$ on arc $e$, we add $(\nu_i/f_i)(f_0, f_1)$ to
$(a_e, b_e)$. Notice two immediate properties:
\begin{itemize}[leftmargin=1.5em,nosep]
\item \emph{Flow invariance:} The increments satisfy
$\Delta a_e / h_e = \nu_i/f_i = \Delta b_e / (1 - h_e)$, so they cancel
identically in~\eqref{eq:cmsv-root}, leaving the current flow $h_e$
unchanged.
\item \emph{Resistance doubling:} On the selected leg $i$, the weight
increment is $(\nu_i/f_i) f_i = \nu_i$, so its weight and resistance
$r_i = \nu_i/f_i^2$ at least double, while its partner leg's weight
strictly increases.
\end{itemize}

\subsection{Bounding divergence, memory, and passes}
\label{app:flow-bounds}

We now prove the three core analytical bounds in exact arithmetic:
Lemma~\ref{lem:drift} bounds the total demand drift across all accepted
steps; Lemma~\ref{lem:energy} proves that total barrier weight stays
$O(M)$ and bounds the weight dictionary size; Corollary~\ref{thm:voltage}
and Lemma~\ref{lem:rounds} bound the number of rejected rounds.

\begin{lemma}[Total change in divergence]\label{lem:drift}
Suppose the total barrier weight stays $O(M)$ throughout
Algorithm~\ref{alg:flow}. Writing $h$ and $h'$ for the flows before and
after each accepted step, we have
\[
 \sum_{\rm accepted} \|Bh' - Bh\|_1 = \softO(M^{6\eta}) .
\]
\end{lemma}

\begin{proof}
\emph{1. Predictor feasibility and divergence change.}
Because every weight satisfies $\nu_i \ge 1$, the acceptance test
$S_3 = \sum_i \nu_i \rho_i^3 \le Q^3$ implies $\max_i \rho_i \le Q$,
and hence
\[
 \|\rho\|_{\nu,4}^4
 = \sum_i \nu_i \rho_i^4
 \le (\max_i \rho_i)\sum_i \nu_i \rho_i^3
 \le Q \cdot Q^3 = Q^4,
 \quad\text{i.e.,}\quad
 \|\rho\|_{\nu,4} \le \|\rho\|_{\nu,3} \le Q .
\]
With $\delta = (1000 Q)^{-1}$, every predicted leg flow satisfies
$h_i^{\rm pred} = (1-\delta)f_i + \delta\widehat f_i \ge f_i(1 - \delta - \delta\rho_i) \ge 0.998 f_i > 0$,
and $h_{e,0}^{\rm pred} + h_{e,1}^{\rm pred} = 1$. Moreover,
$d_{\rm pred} - Bh = B(h^{\rm pred} - h) = \delta B(\widehat f_0 - h) = -\delta D\phi$.

\emph{2. Accuracy of the predictor at parameter $\mu'$.}
Define the strictly convex separable function and its diagonal Hessian
\[
 F(v) = \sum_{e\in E}\bigl[c_e v_e/\mu' - a_e\log v_e - b_e\log(1 - v_e)\bigr],
 \qquad
 J(v) = \nabla^2 F(v) = \diag\!\left(\frac{a_e}{v_e^2} + \frac{b_e}{(1 - v_e)^2}\right) .
\]
We claim that the predictor residual against multiplier $q_0 = -\pi_0/\mu'$
satisfies
\begin{equation}\label{eq:cmsv-decrement}
 \theta := \|\nabla F(h^{\rm pred}) - B^\top q_0\|_{J(h^{\rm pred})^{-1}}
 \le \frac{\delta^2}{(1 - \delta)^2}\|\rho\|_{\nu,4}^2 .
\end{equation}
To verify~\eqref{eq:cmsv-decrement} explicitly, set
$\kappa = \delta/(1-\delta)$, $p_i = h_i^{\rm pred}$,
$s_i = \mu \nu_i / f_i$, and
$s'_i = s_i - \mu\kappa r_i \widehat f_i = \frac{\mu\nu_i}{f_i}(1 - \kappa\widehat f_i/f_i)$.
Because $p_i = (1-\delta)f_i(1 + \kappa\widehat f_i/f_i)$ and
$\mu' = (1-\delta)\mu$, multiplying $p_i$ and $s'_i$ gives the clean
identity for the difference of two squares
\[
 \frac{p_i s'_i}{\mu'\nu_i}
 = \left(1 + \kappa\frac{\widehat f_i}{f_i}\right)\!\left(1 - \kappa\frac{\widehat f_i}{f_i}\right)
 = 1 - \kappa^2 \rho_i^2,
\]
and therefore
\[
 \frac{s'_i}{\mu'} - \frac{\nu_i}{p_i}
 = \frac{p_i s'_i/\mu' - \nu_i}{p_i}
 = -\frac{\kappa^2 \nu_i \rho_i^2}{p_i} .
\]
Now check the difference $s'_{e,0} - s'_{e,1}$ on arc $e = (u, v)$: by
\eqref{eq:cmsv-root} we have $s_{e,0} - s_{e,1} = c_e + (B^\top\pi)_e$,
and by Ohm's law we have
$r_{e,0}\widehat f_{e,0} - r_{e,1}\widehat f_{e,1} = (\phi_u - \psi_e) - (\phi_v - \psi_e) = (B^\top\phi)_e$.
Thus
\[
 s'_{e,0} - s'_{e,1}
 = c_e + (B^\top\pi)_e - \mu\kappa(B^\top\phi)_e
 = c_e + (B^\top\pi_0)_e
 = c_e - \mu'(B^\top q_0)_e .
\]
Dividing by $\mu'$ and subtracting $\nu_{e,0}/p_{e,0} - \nu_{e,1}/p_{e,1}$
shows that the $e$th coordinate of $\nabla F(h^{\rm pred}) - B^\top q_0$
is precisely
\[
 \left(\frac{s'_{e,0}}{\mu'} - \frac{\nu_{e,0}}{p_{e,0}}\right)
 - \left(\frac{s'_{e,1}}{\mu'} - \frac{\nu_{e,1}}{p_{e,1}}\right)
 = -\kappa^2\left(\frac{\nu_{e,0}\rho_{e,0}^2}{p_{e,0}}
                  - \frac{\nu_{e,1}\rho_{e,1}^2}{p_{e,1}}\right) .
\]
Writing $\frac{\nu_i\rho_i^2}{p_i} = \frac{\sqrt{\nu_i}}{p_i}\cdot(\sqrt{\nu_i}\rho_i^2)$
and applying Cauchy--Schwarz to the two legs of arc $e$ gives
\[
 \bigl(\nabla F(h^{\rm pred}) - B^\top q_0\bigr)_e^2
 \le \kappa^4\underbrace{\left(\frac{\nu_{e,0}}{p_{e,0}^2} + \frac{\nu_{e,1}}{p_{e,1}^2}\right)}_{J_{ee}(h^{\rm pred})}
     \bigl(\nu_{e,0}\rho_{e,0}^4 + \nu_{e,1}\rho_{e,1}^4\bigr) .
\]
Dividing by $J_{ee}(h^{\rm pred})$, summing over all $e \in E$, and
taking square roots proves~\eqref{eq:cmsv-decrement}. Note that
$\theta \le \frac{\delta^2}{(1-\delta)^2}Q^2 < 2 \times 10^{-6} < 10^{-4}$.

\emph{3. Correction displacement via primal--dual optimality.}
Consider the strictly convex primal problem in variables $(v, z)$:
\[
 \min_{v\in(0,1)^E,\, z\in\mathbb{R}^N}\;
 \Phi(v, z) := F(v) + q_0^\top z + \tfrac{1}{2} z^\top D^{-1} z
 \qquad\text{subject to}\qquad Bv + z = d_{\rm pred} .
\]
Its Lagrangian with multiplier $q \in \mathbb{R}^N$ is
$F(v) + q_0^\top z + \frac{1}{2}z^\top D^{-1} z + q^\top(d_{\rm pred} - Bv - z)$.
Minimizing over $v$ gives $-F^*(B^\top q)$ (where $F^*(y) = \sup_v (y^\top v - F(v))$
satisfies $\nabla F^*(y) = v$ iff $\nabla F(v) = y$), and minimizing
over $z$ sets $z = D(q - q_0)$, yielding $-\frac{1}{2}\|q - q_0\|_D^2$.
Thus the dual problem minimizes the unconstrained function
\begin{equation}\label{eq:cmsv-dual-center}
 \Psi(q) = F^*(B^\top q) - d_{\rm pred}^\top q + \tfrac{1}{2}\|q - q_0\|_D^2 ,
\end{equation}
whose stationarity equation $\nabla\Psi(q_*) = 0$ is
precisely~\eqref{eq:cmsv-center-eq}. At the primal--dual optimum
$(h', z_*, q_*)$, we have $\nabla F(h') = B^\top q_*$ (so $h'$ solves
\eqref{eq:cmsv-root} at $\pi' = -\mu' q_*$), $z_* = D(q_* - q_0)$, and
$Bh' + z_* = d_{\rm pred}$.

Now measure how far $(h', z_*)$ can move from the feasible starting
point $(h^{\rm pred}, 0)$. The Hessian of $\Phi$ at $(h^{\rm pred}, 0)$
is $H_0 = \diag(J(h^{\rm pred}), D^{-1})$. For any feasible direction
$(\Delta v, \Delta z)$ satisfying $B\Delta v + \Delta z = 0$ and unit
norm $\|(\Delta v, \Delta z)\|_{H_0} = 1$, the initial directional
derivative of $\Phi$ is
\[
 \nabla F(h^{\rm pred})^\top \Delta v + q_0^\top \Delta z
 = \bigl(\nabla F(h^{\rm pred}) - B^\top q_0\bigr)^\top \Delta v
 \ge -\theta\,\|\Delta v\|_{J(h^{\rm pred})}
 \ge -\theta .
\]
Along the ray $(h^{\rm pred}, 0) + t(\Delta v, \Delta z)$ ($0 \le t < 1$),
Lemma~\ref{lem:curv}(a) guarantees that the second derivative of $\Phi$
is at least $(1 - t)^2$. Hence at distance $t = 2\theta$ (when
$\theta > 0$), the outward directional derivative is at least
\[
 -\theta + \int_0^{2\theta} (1 - t)^2\,dt
 \ge -\theta + 2\theta(1 - 2\theta)^2 > 0
 \qquad (\text{since }\theta < 10^{-4}) .
\]
By convexity, the unique minimizer $(h', z_*)$ must lie inside the
$H_0$-ball of radius $2\theta$ around $(h^{\rm pred}, 0)$ (trivially
also when $\theta = 0$). Since
$\|z_*\|_{D^{-1}} = \|D(q_* - q_0)\|_{D^{-1}} = \|q_* - q_0\|_D$,
this gives
\begin{equation}\label{eq:cmsv-center-motion}
 \|h' - h^{\rm pred}\|_{J(h^{\rm pred})} \le 2\theta,
 \qquad
 \|q_* - q_0\|_D \le 2\theta,
 \qquad
 Bh' - d_{\rm pred} = -D(q_* - q_0) .
\end{equation}

\emph{4. Summing demand changes over all accepted steps.}
For any vector $w \in \mathbb{R}^N$, Cauchy--Schwarz gives
$\|Dw\|_1 = \sum_v \sqrt{D_{vv}}(\sqrt{D_{vv}}|w_v|) \le \sqrt{\operatorname{tr} D}\,\|w\|_D$.
Therefore, in one accepted step,
\[
 \|Bh' - Bh\|_1
 \le \|\delta D\phi\|_1 + \|D(q_* - q_0)\|_1
 \le \sqrt{\operatorname{tr} D}\bigl(\delta\|\phi\|_D + 2\theta\bigr)
 \le \sqrt{\operatorname{tr} D}\bigl(\delta\sqrt{\mathcal{E}} + 2\theta\bigr) .
\]
Under total barrier weight $O(M)$, we have $\mathcal{E} = O(M)$ and
$\operatorname{tr} D = O(M/R)$. Since $\mu$ starts at $C$ and
multiplies by $1 - \delta$ on every accepted step until
$\mu \le M^{-12}/100$, the total number of accepted steps is
$O(\delta^{-1}\log(MC)) = O(\ell Q) = O(\ell^5 M^{1/2-\eta})$, and
$\sum_{\rm accepted} \delta = O(\log(MC)) = O(\ell)$. Summing over all
accepted steps and substituting $R = M^{2-12\eta}$ gives
\begin{equation}\label{eq:cmsv-error-budget}
 \sum_{\rm accepted} \|Bh' - Bh\|_1
 \le O\!\left(\ell\sqrt{\frac{M}{R}}\sqrt{M}
       + \ell^5 M^{1/2-\eta}\sqrt{\frac{M}{R}}\right)
 = O\!\left(\ell M^{6\eta} + \ell^5 M^{5\eta}\right)
 = \softO(M^{6\eta}) .
\end{equation}
\end{proof}

\begin{lemma}[Total weight and number of changed legs]\label{lem:energy}
Throughout Algorithm~\ref{alg:flow}, the total barrier weight
$\sum_i \nu_i$ remains at most $6M$, and the total number of selected
leg updates (counted with multiplicity) is $\softO(M^{1/2+3\eta})$.
\end{lemma}

\begin{proof}
We first recall the classical variational (Dirichlet) formula for
electrical energy: for any resistor network with edge resistances
$r_{xy} > 0$, ground fixed at voltage $0$, and vertex demands $b$,
\begin{equation}\label{eq:dirichlet}
 \mathcal{E}(r, b)
 = \max_{\psi:\,\psi_{\mathsf{g}}=0}\left(2b^\top\psi
   - \sum_{xy}\frac{(\psi_x - \psi_y)^2}{r_{xy}}\right),
\end{equation}
attained at the true electrical voltages $\psi^*$ (where
$(\psi^*_x - \psi^*_y)/r_{xy}$ is the electrical current $I^*_{xy}$).
Indeed, setting the gradient of the concave quadratic
$2b^\top\psi - \sum_{xy}(\psi_x - \psi_y)^2/r_{xy}$ to zero gives
precisely the balance equations at every vertex, and at $\psi^*$ we
have $b^\top\psi^* = \sum_{xy} r_{xy}(I^*_{xy})^2 = \mathcal{E}(r, b)$,
so $2b^\top\psi^* - \sum_{xy}(\psi^*_x - \psi^*_y)^2/r_{xy} = \mathcal{E}(r, b)$.

\emph{1. Energy increase on a rejected step that increases weights.}
Let $S$ be the selected legs in~\eqref{eq:cmsv-selection}. Since the
paired weight update leaves every leg flow $f_i$ unchanged, the leg
demands $b$ remain fixed; every resistance $r_i$ increases ($r'_i \ge r_i$),
and every selected leg $i \in S$ has its resistance at least doubled
($r'_i \ge 2 r_i$). Plugging the \emph{old} optimal voltage $\psi^*$
(for which $\psi^*_x - \psi^*_y = r_i \widehat f_i$) into
\eqref{eq:dirichlet} for the new resistances $r'$ immediately yields
the perturbation bound of~\cite[Lemmas~14--15 in the full version]{CMSV}:
\begin{align}
 \Delta := \mathcal{E}(r', b) - \mathcal{E}(r, b)
 &\ge \left(2b^\top\psi^* - \sum_{e}\frac{(r_e\widehat f_e)^2}{r'_e}\right)
      - \left(2b^\top\psi^* - \sum_{e} r_e \widehat f_e^2\right) \notag\\
 &= \sum_{e}\left(1 - \frac{r_e}{r'_e}\right) r_e \widehat f_e^2
  \ge \frac{1}{2}\sum_{i\in S} r_i \widehat f_i^2
  = \frac{1}{2}\sum_{i\in S} \nu_i \rho_i^2 .
 \label{eq:cmsv-perturb-energy}
\end{align}
On every leg $i \in S$, we have $f_i \ge 1/H$ and $\rho_i \ge \ell^8 H$.
Each selected leg adds $(\nu_i/f_i)(f_0 + f_1) = \nu_i/f_i \le H\nu_i$
to the total barrier weight, while contributing at least
$\frac{1}{2}\nu_i \ell^{16} H^2$ to $\Delta$. Hence
\begin{equation}\label{eq:weight-vs-energy}
 \text{weight increase}
 = \sum_{i\in S} \frac{\nu_i}{f_i}
 \le H\sum_{i\in S} \nu_i
 \le \frac{2\Delta}{\ell^{16} H} .
\end{equation}

\emph{2. Energy decrease on an accepted (progress) step.}
Suppose the entering total barrier weight is at most $6M$, so
$\mathcal{E} \le 6M$. An accepted step changes both resistances
($r_i = \nu_i/f_i^2 \to r'_i = \nu_i/(f'_i)^2$) and leg demands
($b \to b'$). Plugging the old optimal voltage $\psi^*$ into
\eqref{eq:dirichlet} for the new network gives
\[
 \mathcal{E}_{\rm new} - \mathcal{E}_{\rm old}
 \ge 2(b' - b)^\top \psi^*
     - \sum_{i\ \text{leg}}\left(\frac{r_i}{r'_i} - 1\right)\nu_i\rho_i^2 .
\]
We bound both terms:
\begin{itemize}[leftmargin=1.5em,nosep]
\item \emph{Resistance change:} Write
$u_i = |f'_i - h_i^{\rm pred}| / h_i^{\rm pred}$, where
$(f'_{e,0}, f'_{e,1}) = (h'_e, 1 - h'_e)$. Then
\[
 \|u\|_{\nu,2}^2
 = \sum_e (h'_e - h_e^{\rm pred})^2
   \left(\frac{a_e}{(h_e^{\rm pred})^2} + \frac{b_e}{(1 - h_e^{\rm pred})^2}\right)
 = \|h' - h^{\rm pred}\|_{J(h^{\rm pred})}^2
 \le (2\theta)^2
\]
by~\eqref{eq:cmsv-center-motion}. Since
$h_i^{\rm pred}/f_i \le 1 + \delta\rho_i \le 1.001$ and
$f'_i / h_i^{\rm pred} \le 1 + u_i \le 1 + 2\theta < 1.001$, squaring
gives
\[
 \frac{r_i}{r'_i} = \left(\frac{f'_i}{f_i}\right)^2
 \le (1 + \delta\rho_i)^2(1 + u_i)^2
 \le 1 + 4\delta\rho_i + 4u_i .
\]
Hence, by Cauchy--Schwarz, acceptance ($\|\rho\|_{\nu,4} \le \|\rho\|_{\nu,3} \le Q$),
and $\delta = (1000 Q)^{-1}$,
\[
 \sum_i \left(\frac{r_i}{r'_i} - 1\right)\nu_i\rho_i^2
 \le 4\delta\sum_i \nu_i\rho_i^3 + 4\sum_i \nu_i u_i \rho_i^2
 \le 4\delta\|\rho\|_{\nu,3}^3 + 4\|u\|_{\nu,2}\|\rho\|_{\nu,4}^2
 = O(Q^2) .
\]
\item \emph{Demand change:} At every private vertex $w_e$, the demand
remains $1$ (change $0$). At every network vertex $v$, note that
$d_v^{\rm leg} = \sum_{e=(v,w)} h_e + \sum_{e=(u,v)} (1 - h_e) = \deg^-_E(v) + (Bh)_v$,
so $(b' - b)_v = (Bh' - Bh)_v = -\delta(D\phi)_v - (D(q_* - q_0))_v$.
Since $\psi^*_v = \phi_v$, Cauchy--Schwarz gives
\[
 2(b' - b)^\top \psi^*
 = -2\delta\,\phi^\top D\phi - 2\phi^\top D(q_* - q_0)
 \ge -2\delta\mathcal{E} - 2\|\phi\|_D\|q_* - q_0\|_D
 \ge -2\delta\mathcal{E} - 4\theta\sqrt{\mathcal{E}} .
\]
Under $\mathcal{E} = O(M)$ and $0 \le \eta \le 1/14$, we have
$\delta M = O(M^{1/2+\eta}/\ell^4) \le O(M^{1-2\eta}) = O(Q^2)$ (since
$3\eta < 1/2$) and $\sqrt{M} \le O(Q^2)$.
\end{itemize}
Combining both bounds, each accepted step decreases electrical energy
by at most $c_0 Q^2$ for a universal constant $c_0$.

\emph{3. Telescoping within a phase and closing the weight induction.}
Suppose for contradiction that the total barrier weight ever exceeds
$6M$, and stop at the first update where this happens. Every accepted
step before this point starts with total weight $\le 6M$. Within any
single phase (at most $\lceil M^{2\eta} \rceil$ accepted steps, with
$D$ held fixed), let $U$ be the sum of all rejection energy increases
$\Delta$ up to the stopping point. Because the phase's ending energy is
at most its ending total weight, which by~\eqref{eq:weight-vs-energy}
is at most the phase's starting weight $\mathcal{W}_{\rm start} \le 6M$
plus $2U/(\ell^{16} H)$, telescoping energy across the phase gives
\[
 U - c_0\lceil M^{2\eta}\rceil Q^2
 \le \mathcal{E}_{\rm end} - \mathcal{E}_{\rm start}
 \le \mathcal{W}_{\rm start} + \frac{2U}{\ell^{16} H} .
\]
Since $2/(\ell^{16} H) \le 1/2$ and
$\lceil M^{2\eta}\rceil Q^2 = O(\ell^8 M)$, rearranging gives
$U = O(\ell^8 M)$ per phase, and hence by~\eqref{eq:weight-vs-energy} a
weight increase of at most
\[
 J_0 \le \frac{2U}{\ell^{16} H} = O\bigl(\ell^{-8} M/H\bigr) = O\bigl(\ell^{-8} M^{1/2+3\eta}\bigr)
\]
per phase. Across all $O(\ell Q / M^{2\eta}) = O(\ell^5 M^{1/2-3\eta})$
phases, the cumulative weight increase is at most
\[
 O\bigl(\ell^5 M^{1/2-3\eta}\bigr) \cdot O\bigl(\ell^{-8} M^{1/2+3\eta}\bigr)
 = O(\ell^{-3} M) < M
\]
for a sufficiently large universal constant in $\ell$. Since the
initial total weight is at most $\frac{9}{2}M$, the total weight never
reaches $\frac{11}{2}M < 6M$, contradicting the assumed crossing.

Therefore, throughout the entire run, the total barrier weight stays at
most $6M$, and the total energy increase across all phases is
$O(\ell^5 M^{1/2-3\eta}) \cdot O(\ell^8 M) = O(\ell^{13} M^{3/2-3\eta})$.
Because every selected leg has $\nu_i \ge 1$ and $\rho_i \ge \ell^8 H$,
it contributes at least $\frac{1}{2}\ell^{16} H^2$ to
\eqref{eq:cmsv-perturb-energy}. Dividing the total energy increase by
$\Omega(\ell^{16} H^2)$ bounds the total number of selected leg
occurrences (and hence the weight dictionary size) by
\begin{equation}\label{eq:cmsv-exceptions}
 O\!\left(\frac{\ell^{13} M^{3/2-3\eta}}{\ell^{16} H^2}\right)
 = O\bigl(\ell^{-3} M^{1/2+3\eta}\bigr)
 = \softO(M^{1/2+3\eta}) .
\end{equation}
\end{proof}

To bound the number of rejected \emph{rounds} (which determines the
pass complexity), we must show that whenever $S_3 > Q^3$, the
unselected legs cannot account for most of $S_3$. The key tool is an
elementary tail bound on voltage drops in grounded networks (originating
in~\cite[Lemma~32 in the full version]{CMSV}); we include a short
self-contained proof by voltage truncation so the reader does not need
to consult external proofs.

\begin{corollary}[Voltage tail bound for grounded networks]\label{thm:voltage}
In the reduced network of~\eqref{eq:cmsv-kron}, let $J_0$ be the
increase in total barrier weight $\sum_e(a_e + b_e)$ since the start of
the current phase. Then for every threshold $V > 0$,
\[
 \sum_{e:\,|(B^\top\phi)_e| \ge V} g_e (B^\top\phi)_e^2
 \le \frac{32 R}{V^2}\sum_{e\in E}(a_e + b_e) + 2 J_0 .
\]
\end{corollary}

\begin{proof}
Write $\mu_e = a_e + b_e$ for the current edge measure and $\mu_e^{(0)}$
for its value at the start of the phase (so $\mu_e \ge \mu_e^{(0)}$,
$\sum_e(\mu_e - \mu_e^{(0)}) = J_0$, and $A_v = \sum_{e\ni v}\mu_e^{(0)}$).
Let $f^*_e = h_e - t_e$. By~\eqref{eq:cmsv-kron}, the reduced Laplacian
$L = B\diag(g)B^\top + D$ satisfies $L\phi = B f^*$. Moreover,
completing the square in the pair energy
$r_{e,0} u^2 + r_{e,1}(1 - u)^2 = \frac{r_{e,0}r_{e,1}}{r_{e,0}+r_{e,1}} + (r_{e,0}+r_{e,1})(u - t_e)^2$
at $u = h_e$ shows that the energy of $f^*$ on arc $e$ in the reduced network
satisfies
\[
 \frac{(f^*_e)^2}{g_e} = (r_{e,0} + r_{e,1})(h_e - t_e)^2 \le r_{e,0} h_e^2 + r_{e,1}(1 - h_e)^2 = \mu_e .
\]
In particular, $\phi^\top D\phi \le \phi^\top L\phi \le \sum_e (f^*_e)^2/g_e \le \sum_e \mu_e$.

Now truncate $\phi$ at threshold $V/4$: define
$\widetilde\phi_v = \max\{-V/4,\, \min\{V/4,\, \phi_v\}\}$ and set
$\psi = \phi - \widetilde\phi$. Write $\Delta_e\phi = (B^\top\phi)_e$
and $\Delta_e\psi = (B^\top\psi)_e$. Notice three elementary facts:
\begin{enumerate}[label=\arabic*.,leftmargin=1.5em,nosep]
\item Because $z \mapsto z - \operatorname{clip}(z, -V/4, V/4)$ is
nondecreasing and $1$-Lipschitz, $\Delta_e\psi$ has the same sign as
$\Delta_e\phi$ and $0 \le |\Delta_e\psi| \le |\Delta_e\phi|$ on every
arc $e$; also $\psi_v \phi_v \ge 0$ at every vertex $v$.
\item On $E_V := \{e : |\Delta_e\phi| \ge V\}$, since
$|\Delta_e\widetilde\phi| \le V/2$, we have
$|\Delta_e\psi| \ge |\Delta_e\phi| - V/2 \ge \frac{1}{2}|\Delta_e\phi|$.
\item On $E_1 := \{e : \Delta_e\psi \ne 0\}$, at least one endpoint $v$
of $e$ must satisfy $|\phi_v| > V/4$.
\end{enumerate}
Take the inner product of $\psi$ with $L\phi = B f^*$:
\[
 \sum_{e\in E} g_e (\Delta_e\psi)(\Delta_e\phi) + \sum_{v} D_{vv}\psi_v\phi_v
 = \psi^\top L\phi
 = \psi^\top B f^*
 = \sum_{e\in E_1} (\Delta_e\psi) f^*_e .
\]
On the right hand side, apply the arithmetic--geometric mean inequality
$(\Delta_e\psi) f^*_e \le \frac{1}{2} g_e (\Delta_e\psi)^2 + \frac{1}{2}(f^*_e)^2/g_e \le \frac{1}{2} g_e (\Delta_e\psi)^2 + \frac{1}{2}\mu_e$.
Subtracting $\frac{1}{2}\sum_e g_e (\Delta_e\psi)^2$ from both sides
and dropping $\sum_v D_{vv}\psi_v\phi_v \ge 0$ yields
\[
 \sum_{e\in E} g_e \Bigl((\Delta_e\psi)(\Delta_e\phi) - \tfrac{1}{2}(\Delta_e\psi)^2\Bigr)
 \le \frac{1}{2}\sum_{e\in E_1} \mu_e .
\]
Writing $x_e = |\Delta_e\psi|/|\Delta_e\phi| \in [0, 1]$ (with $x_e = 0$
if $\Delta_e\phi = 0$), the parenthesis equals $(x_e - \frac{1}{2}x_e^2)(\Delta_e\phi)^2 \ge 0$
on every arc, and on $E_V$ (where $x_e \in [1/2, 1]$) we have
$x_e - \frac{1}{2}x_e^2 \ge \frac{1}{2} - \frac{1}{8} = \frac{3}{8}$.
Therefore
\[
 \frac{3}{8}\sum_{e\in E_V} g_e(\Delta_e\phi)^2
 \le \frac{1}{2}\sum_{e\in E_1} \mu_e .
\]
Finally, by Fact~3,
\[
 \sum_{e\in E_1} \mu_e
 = \sum_{e\in E_1} \mu_e^{(0)} + \sum_{e\in E_1}(\mu_e - \mu_e^{(0)})
 \le \sum_{v:\,|\phi_v| > V/4} A_v + J_0 .
\]
Because $D_{vv} = A_v / R$, Markov's inequality on $\phi^\top D\phi \le \sum_e \mu_e$
gives
\[
 \frac{(V/4)^2}{R}\sum_{v:\,|\phi_v| > V/4} A_v
 \le \sum_v D_{vv}\phi_v^2
 \le \sum_{e\in E}\mu_e
 \implies
 \sum_{v:\,|\phi_v| > V/4} A_v
 \le \frac{16 R}{V^2}\sum_{e\in E}\mu_e .
\]
Multiplying by $4/3$ gives
$\sum_{e\in E_V} g_e(\Delta_e\phi)^2 \le \frac{64}{3}\frac{R}{V^2}\sum_e\mu_e + \frac{4}{3}J_0 \le \frac{32 R}{V^2}\sum_e(a_e+b_e) + 2J_0$.
\end{proof}

\begin{lemma}[Number of rejected directions]\label{lem:rounds}
Algorithm~\ref{alg:flow} executes at most $O(\ell^5 M^{1/2-\eta})$
rejected rounds that increase weights.
\end{lemma}

\begin{proof}
\emph{1. The ratio of the two weights on every arc stays $O(H)$.}
Initially $a_e/b_e \in [3/4, 5/4]$. On any rejected step, each weight
increment added to an arc $(a_e, b_e)$ for a selected leg $i$ (with
partner leg $j$) is proportional to $(f_i, f_j)$. We verify that both
$f_j/f_i$ and $f_i/f_j$ are $O(H)$:
\begin{itemize}[leftmargin=1.5em,nosep]
\item Since $f_i \ge 1/H$ by~\eqref{eq:cmsv-selection} and $f_j \le 1$,
we immediately have $f_j/f_i \le H$.
\item For $f_i/f_j$: if $|\widehat f_i| \ge 2$, then
$|\widehat f_j| = |1 - \widehat f_i| \ge |\widehat f_i|/2$. Using
$\nu_j \rho_j^2 \le \mathcal{E} = O(M)$ (so $\rho_j = O(\sqrt{M})$) and
$\rho_i \ge \ell^8 H$, we get
\[
 \frac{f_i}{f_j}
 = \frac{|\widehat f_i|}{|\widehat f_j|}\cdot\frac{\rho_j}{\rho_i}
 \le \frac{2\rho_j}{\rho_i}
 = O\!\left(\frac{\sqrt{M}}{\ell^8 H}\right)
 = O(H),
\]
because $H^2 = M^{1-6\eta} \ge M^{1/2}$ for $\eta \le 1/14 < 1/12$.
If instead $|\widehat f_i| < 2$, then $\rho_i = |\widehat f_i|/f_i \ge \ell^8 H$
forces $f_i < 2/(\ell^8 H) < 1/2$, so $f_j = 1 - f_i > 1/2$ and
$f_i/f_j < 1 \le H$.
\end{itemize}
Adding pairs with both coordinate ratios bounded by $O(H)$ preserves
$\max\{a_e/b_e, b_e/a_e\} = O(H)$ for every arc throughout the run.

\emph{2. Decomposing the electrical current into base and voltage parts.}
By~\eqref{eq:cmsv-kron}, the pair current on arc $e$ splits into the part present at equal endpoint voltages
and the part driven by their difference:
\[
 \widehat f^{\rm base}_e = (t_e, 1 - t_e),
 \qquad
 \widehat f^{\rm volt}_e = \bigl(g_e(B^\top\phi)_e,\; -g_e(B^\top\phi)_e\bigr) .
\]
First bound the cubic contribution of $\widehat f^{\rm base}$. Write
$f_0 = h$, $f_1 = 1 - h$. From $t_e = \frac{b_e h^2}{a_e(1-h)^2 + b_e h^2}$,
we have $t_e/h = \frac{b_e h}{a_e(1-h)^2 + b_e h^2}$. If $h \ge 1/2$,
then $t_e/h \le 1/h \le 2$. If $h < 1/2$, then $1 - h > 1/2$, and by
AM--GM the denominator satisfies
$a_e(1-h)^2 + b_e h^2 \ge 2\sqrt{a_e b_e}\,h(1-h) > \sqrt{a_e b_e}\,h$,
so $t_e/h \le \sqrt{b_e/a_e} = O(\sqrt{H})$. By symmetry, the same
$O(\sqrt{H})$ bound holds for $(1 - t_e)/(1 - h)$. Because
$\widehat f^{\rm base}_e$ minimizes the pair's energy subject to unit
sum, its quadratic energy is at most that of $(h_e, 1 - h_e)$, namely
$a_e + b_e$. Multiplying by the maximum ratio $O(\sqrt{H})$ gives
\begin{equation}\label{eq:base-cubic}
 \sum_i \nu_i \left|\frac{\widehat f^{\rm base}_i}{f_i}\right|^3
 \le O(\sqrt{H})\sum_e(a_e + b_e)
 = O(M\sqrt{H}) .
\end{equation}

\emph{3. Bounding the cubic contribution of unselected legs.}
Partition the unselected legs (those failing~\eqref{eq:cmsv-selection})
into two sets:
\begin{itemize}[leftmargin=1.5em,nosep]
\item Unselected legs with $|\widehat f^{\rm volt}_i| < |\widehat f_i|/2$:
here $|\widehat f_i| \le 2|\widehat f^{\rm base}_i|$, so by
\eqref{eq:base-cubic} their total cubic sum is at most $O(M\sqrt{H})$.
\item Unselected legs with $|\widehat f^{\rm volt}_i| \ge |\widehat f_i|/2$,
which we collect in a set $I$. Consider any threshold $t \ge 2\ell^8 H$.
Any leg $i \in I$ with $\rho_i \ge t$ fails~\eqref{eq:cmsv-selection}
despite high congestion, so it must have $f_i \le 2/H$. Its current driven by the voltage difference
satisfies
$|\widehat f^{\rm volt}_i| \ge \frac{1}{2}|\widehat f_i| = \frac{1}{2}\rho_i f_i$,
so its leg voltage drop is at least
\[
 r_i |\widehat f^{\rm volt}_i|
 \ge \frac{\nu_i}{f_i^2}\cdot\frac{\rho_i f_i}{2}
 \ge \frac{1 \cdot t}{2 \cdot (2/H)}
 = \frac{H t}{4} .
\]
The endpoint voltage drop on arc $e$ is
$|(B^\top\phi)_e| = (r_{e,0} + r_{e,1})|\widehat f^{\rm volt}_i| \ge r_i|\widehat f^{\rm volt}_i| \ge Ht/4$.
Also, on each leg $i \in I$, its actual energy $\nu_i\rho_i^2 = r_i \widehat f_i^2$
is at most $4 r_i (\widehat f^{\rm volt}_i)^2$, and the energies due to the voltage difference on
the two legs of arc $e$ sum to
$(r_{e,0} + r_{e,1})(g_e(B^\top\phi)_e)^2 = g_e(B^\top\phi)_e^2$.
Applying Corollary~\ref{thm:voltage} with $V = Ht/4$, together with
$\sum_e(a_e + b_e) = O(M)$ and $J_0 = O(\ell^{-8} M^{1/2+3\eta})$ from
Lemma~\ref{lem:energy}, gives
\[
 E(t) := \sum_{i\in I:\,\rho_i \ge t} \nu_i \rho_i^2
 \le 4\sum_{e:\,|(B^\top\phi)_e| \ge Ht/4} g_e(B^\top\phi)_e^2
 \le O\!\left(\frac{RM}{H^2 t^2} + J_0\right) .
\]
\end{itemize}
Now sum $\nu_i \rho_i^3$ over $I$ by dyadic bucketing. Set
$T = 2\ell^8 H$ and $w_i = \nu_i \rho_i^2$. Legs with $\rho_i < T$
contribute at most $T\sum_i w_i = O(\ell^8 M H)$. Since every leg has
$\rho_i \le \sqrt{\mathcal{E}} = O(\sqrt{M})$, let $Z = O(\sqrt{M})$
be the smallest number above $\max_{i\in I}\rho_i$ whose ratio to $T$ is a power of two.
In each bucket $u \le \rho_i < 2u$ ($u = T, 2T, \ldots, Z/2$), the
contribution is at most $2u E(u) \le O(\frac{RM}{H^2 u} + J_0 u)$.
Summing the two geometric series over $u$ gives at most
$O(\frac{RM}{H^2 T} + J_0 Z) = O(\frac{RM}{H^3} + J_0\sqrt{M})$.
Putting the pieces together and substituting $R = H^4$,
$H = M^{1/2-3\eta}$, and $J_0 = O(\ell^{-8} M^{1/2+3\eta})$:
\[
 \sum_{i\in I} \nu_i \rho_i^3
 \le O\!\left(\ell^8 M H + \frac{RM}{H^3} + J_0\sqrt{M}\right)
 = O\bigl(\ell^8 M^{3/2-3\eta} + M^{3/2-3\eta} + \ell^{-8} M^{1+3\eta}\bigr)
 = O\bigl(\ell^8 M^{3/2-3\eta}\bigr),
\]
where the last step uses $1 + 3\eta \le 3/2 - 3\eta$ (since
$\eta \le 1/14 < 1/12$).

\emph{4. Charging each rejected round to the energy budget.}
Since $Q^3 = \ell^{12} M^{3/2-3\eta}$, the total cubic sum of all
unselected legs is $O(\ell^8 M^{3/2-3\eta}) \le (Q/2)^3$ for a
sufficiently large universal constant in $\ell$. Thus on any rejected
round ($\|\rho\|_{\nu,3} > Q$), the triangle inequality gives
$\|\rho_S\|_{\nu,3} \ge \|\rho\|_{\nu,3} - \|\rho_{\rm unsel}\|_{\nu,3} \ge Q/2$.
Because $\nu_i \ge 1$ for every leg,
$\|\rho_S\|_{\nu,3}^3 \le (\max_{i\in S}\rho_i)\|\rho_S\|_{\nu,2}^2 \le \|\rho_S\|_{\nu,2}^3$,
so $\|\rho_S\|_{\nu,2} \ge \|\rho_S\|_{\nu,3} \ge Q/2$. By
\eqref{eq:cmsv-perturb-energy}, every rejected round increases
electrical energy by at least $\frac{1}{2}\|\rho_S\|_{\nu,2}^2 \ge Q^2/8$.
Dividing the total energy budget $O(\ell^{13} M^{3/2-3\eta})$ from
Lemma~\ref{lem:energy} by $\Omega(Q^2) = \Omega(\ell^8 M^{1-2\eta})$
bounds the total number of rejected rounds by
$O(\ell^5 M^{1/2-\eta})$.
\end{proof}

\begin{proof}[Proof of Theorem~\ref{thm:flow} (exact arithmetic)]
Algorithm~\ref{alg:flow} executes $O(\ell Q) = O(\ell^5 M^{1/2-\eta})$
accepted steps and $O(\ell^5 M^{1/2-\eta})$ rejected rounds
(Lemma~\ref{lem:rounds}). Each direction test runs
Algorithm~\ref{alg:linear} in $\softO(1)$ passes. Each accepted step
also runs Newton's method on the dual centering objective
$\Psi(q)$ of~\eqref{eq:cmsv-dual-center}: as verified in
Appendix~\ref{app:flow-precision}, the starting Newton decrement at
$q_0$ is at most $2\theta/(1-2\theta) < 1/20$, so by
Lemma~\ref{lem:curv}(b) and Corollary~\ref{cor:barrier-grad-rem} Newton
steps converge in $O(\log(MC))$ solves of $\softO(1)$ passes each.
Thus the entire run uses $\softO(M^{1/2-\eta})$ deterministic passes.
The weight dictionary stores at most $\softO(M^{1/2+3\eta})$ entries
(Lemma~\ref{lem:energy}), and all vertex arrays and preconditioners fit
in $\softO(N)$ space, giving $\softO(N + M^{1/2+3\eta})$ total space.

At termination, $\|Bh - d^0\|_1 = \softO(M^{6\eta})$ by
Lemma~\ref{lem:drift}, and $\Gamma(h, \pi) \le \mu\sum_e(a_e + b_e) \le (M^{-12}/100)\cdot 6M < M^{-10}$
by~\eqref{eq:cmsv-gamma-mu} and Lemma~\ref{lem:energy}. To achieve any
larger fixed exponent $a > 10$ in~\eqref{eq:cmsv-final-c}, simply scale
all costs by the least power of two $L \ge M^{a-10}$, run the same
algorithm, and divide the returned potentials by $L$: this leaves the
flow $h$ unchanged and divides $\Gamma(h, \pi)$ by $L$.
Appendix~\ref{app:flow-precision} proves that all these guarantees hold
under bounded precision arithmetic in $\softO(N + M^{1/2+3\eta})$ space.
\end{proof}

\section{Integral Rounding of the Sparse Flow}
\label{app:rounding}

This appendix proves Lemma~\ref{lem:repair}, converting the fractional
flow $(h, \pi)$ returned by Theorem~\ref{thm:flow} into an integral
flow $\bar h$ and feasible integer potentials $\bar\pi$ with small
demand error and small support.

\subsection{Rounding along a forest}

We use the incremental costed cycle cancellation routine of Kang and
Payor~\cite{KP15} (similar to the forest compression of
Theorem~\ref{thm:forest}, but for directed flows with arbitrary integer
floor/ceiling bounds and arc costs).

\begin{lemma}[Cycle cancellation in one pass, after Kang and Payor]\label{lem:cycle-grid}
Let $f^{\rm in}$ be a flow on a directed multigraph with $k$ vertices,
where each arc arrives in a stream with its flow value $f_e^{\rm in}$
and an integer cost $a_e$. A single deterministic insertion pass using
$O(k)$ records for fractional arcs produces a flow $f^{\rm out}$ such
that:
\begin{enumerate}[label=\arabic*.,leftmargin=1.5em,nosep]
\item After processing every prefix of arcs, the current flow has the
exact same divergence at every vertex as the input on that prefix, its
total cost is at most the input cost, and every processed arc satisfies
$\lfloor f_e^{\rm in} \rfloor \le f_e \le \lceil f_e^{\rm in} \rceil$.
\item The arcs carrying nonintegral flow always form an undirected
forest (at most $k - 1$ arcs). In particular, if the full input flow
has integer divergence at every vertex, then every final arc flow is an
integer.
\end{enumerate}
\end{lemma}

\begin{proof}
Apply the incremental cycle cancellation procedure of Kang and
Payor~\cite[\S~4]{KP15} with lower bound $\lfloor f_e^{\rm in} \rfloor$
and upper bound $\lceil f_e^{\rm in} \rceil$ on each arc. Integral arcs
are frozen immediately. Each arriving fractional arc is inserted into
the maintained forest of fractional arcs. Whenever an undirected cycle
forms, traverse it in the direction of nonincreasing cost (adding flow
on arcs traversed forward and subtracting the same amount on arcs
traversed backward) until at least one arc hits its floor or ceiling
bound. Every push adds zero net outflow at every vertex (preserving all
divergences), does not increase total cost, and freezes at least one
arc, restoring the forest property.

Finally, suppose the full input has integer divergence at every vertex,
yet some fractional arc remained at the end. Since the fractional arcs
form a nonempty forest, it would have a leaf vertex $v$ incident to
\emph{exactly one} fractional arc. All other arcs incident to $v$ are
integral, so the divergence at $v$ would be nonintegral, a
contradiction. Hence every final flow value is an integer.
\end{proof}

\subsection{Demand error and occupied arcs}

\begin{proof}[Proof of Lemma~\ref{lem:repair}]
We analyze the four steps of \textsc{RoundFlow}
(Algorithm~\ref{alg:roundflow}) in order.

\emph{1. Shifting and rounding the potentials.}
Set $\gamma = 1/(8N)$. For each vertex $v$, the shifts $\theta \in [0, 1)$
for which $\pi_v + \theta$ lies at distance strictly less than $\gamma$
from an integer form an open interval modulo $1$ of length
$2\gamma = 1/(4N)$. The $N + 1$ candidate shifts $\theta_j = j/(2N)$
($0 \le j \le N$) lie in $[0, 1/2]$ and are spaced at least $1/(2N)$
apart modulo $1$ (even between $1/2$ and $0$). Since $1/(4N) < 1/(2N)$,
each of the $N$ vertices excludes at most one candidate, so by the
pigeonhole principle at least one candidate $\theta$ survives.

Set $\bar\pi_v = \lfloor \pi_v + \theta \rfloor$ and let
$\alpha_v = \pi_v + \theta - \bar\pi_v$ be the discarded fractional
part, so $\gamma \le \alpha_v \le 1 - \gamma$ for every $v$. On any arc
$e = (u, v)$, the common shift $\theta$ cancels in the potential
difference:
\[
 r_e = c_e + \pi_u - \pi_v
     = c_e + (\bar\pi_u + \alpha_u) - (\bar\pi_v + \alpha_v)
     = \bar r_e + (\alpha_u - \alpha_v) .
\]
Because $|\alpha_u - \alpha_v| \le (1 - \gamma) - \gamma = 1 - 2\gamma$
and $\bar r_e$ is an integer:
\begin{itemize}[leftmargin=1.5em,nosep]
\item If $\bar r_e > 0$, then $\bar r_e \ge 1$, so
$r_e \ge 1 - (1 - 2\gamma) = 2\gamma = 1/(4N)$. Setting $h_e^0 = 0$
changes $h_e$ by $h_e$, while arc $e$ contributed
$r_e h_e \ge 2\gamma h_e$ to $\Gamma(h, \pi)$.
\item If $\bar r_e < 0$, then $\bar r_e \le -1$, so
$r_e \le -1 + (1 - 2\gamma) = -2\gamma = -1/(4N)$. Setting $h_e^0 = 1$
changes $h_e$ by $1 - h_e$, while arc $e$ contributed
$(-r_e)(1 - h_e) \ge 2\gamma(1 - h_e)$ to $\Gamma(h, \pi)$.
\end{itemize}
Summing over all arcs with $\bar r_e \ne 0$ (and keeping $h_e^0 = h_e$
when $\bar r_e = 0$) gives
\[
 \sum_{e\in E} |h_e^0 - h_e|
 = \sum_{e:\,\bar r_e \ne 0} |h_e^0 - h_e|
 \le \frac{\Gamma(h, \pi)}{2\gamma}
 = 4N\,\Gamma(h, \pi) .
\]
Since each column of $B$ has $\ell_1$ norm $2$, the demand error of
$h^0$ satisfies
\[
 D_0 := \|\sigma - B h^0\|_1
 \le \|\sigma - Bh\|_1 + 2\sum_{e\in E} |h_e^0 - h_e|
 \le D + 8N\,\Gamma(h, \pi)
 = O(D)
\]
(using $N \le 2M$ and $\Gamma(h, \pi) \le M^{-10}$).

\emph{2. Restoring integer divergences while rounding.}
In the first scan, compute $d = \sigma - B h^0$. In the second scan,
stream $h^0$ again and append one temporary arc per vertex $v$ incident
to a new vertex $t$: $v \to t$ with flow $d_v$ if $d_v > 0$, or
$t \to v$ with flow $-d_v$ if $d_v < 0$. The temporary arc adds $d_v$
to the divergence at $v$ (raising it to $\sigma_v \in \mathbb{Z}$), and
the net outflow at $t$ is $-\sum_v d_v = -\sum_v(\sigma_v - (B h^0)_v) = 0 \in \mathbb{Z}$.

Assign cost $1$ to every temporary arc and cost $0$ to every original
arc, and run Lemma~\ref{lem:cycle-grid}. Because every vertex has
integer divergence, the resulting flow is completely integral; moreover
every temporary arc stays non-negative (between $\lfloor |d_v| \rfloor$
and $\lceil |d_v| \rceil$) and every original arc stays in $\{0, 1\}$.
Deleting $t$ leaves an integral unit capacity flow $\bar h$. Writing
$d'_v$ for the signed final flow on the temporary arc at $v$ (positive
if $v \to t$, negative if $t \to v$), we have $\sigma_v - (B\bar h)_v = d'_v$,
and the guarantee in Lemma~\ref{lem:cycle-grid} that cost cannot increase gives
\[
 \|\sigma - B\bar h\|_1
 = \sum_v |d'_v|
 \le \sum_v |d_v|
 = D_0
 = O(D) .
\]
Now check residual feasibility under $\bar\pi$: any arc fixed at $0$
had $\bar r_e > 0$ (so its forward residual arc has reduced cost
$\bar r_e > 0$); any arc fixed at $1$ had $\bar r_e < 0$ (so its
reverse residual arc has reduced cost $-\bar r_e > 0$); and every
other arc had $\bar r_e = 0$ (so whichever residual direction survives
has reduced cost $0$). Hence $\bar\pi$ is residually feasible for
$\bar h$.

\emph{3. Bounding the number of occupied arcs.}
We prove a general bound that applies to \emph{any} integral flow $h$
on the augmented network admitting feasible residual potentials (both
$\bar h$ after rounding and every intermediate flow during repair in
Algorithm~\ref{alg:repair}). Let $\Delta = \sigma - Bh$, and compare
$h$ with the assignment $h^\star$ consisting of private edges (which has
$B h^\star = \sigma$ and uses zero penalty arcs). By Part~1 of
Lemma~\ref{lem:residual-decomposition}, the residual arcs changing $h$
into $h^\star$ partition into $\|\Delta\|_1 / 2$ simple directed paths
and a collection of simple directed cycles.

Every penalty arc occupied in $h$ is empty in $h^\star$, so it appears
in \emph{reverse} in this decomposition with residual cost $-C_z$;
moreover, no forward penalty arc ever appears in the decomposition
(since $h^\star$ puts zero flow on all penalty arcs). Can any cycle in
the decomposition contain a reverse penalty arc? No: all ordinary arcs
in a simple cycle have total cost at most $\sum_{e\in E_0} |c_e| < C_z$,
so any cycle containing even one reverse penalty arc would have
strictly negative total cost, contradicting residual feasibility.
Therefore every occupied penalty arc must lie on one of the
$\|\Delta\|_1 / 2$ simple paths. Because all penalty arcs are incident
to the single vertex $z$, a simple path visits $z$ at most once and
thus uses at most $2$ penalty arcs. Letting $p$ be the number of
occupied penalty arcs, we obtain
\[
 p \le 2 \cdot \frac{\|\Delta\|_1}{2} = \|\Delta\|_1 .
\]
Next, let $q$ be the number of occupied assignment arcs in $E_0$. Since
every arc of $E_0$ leaves the left side $L$ (of size $|L| = n$) and
enters $R$, summing $(Bh)_v = \sigma_v - \Delta_v$ over $v \in L$
counts every occupied assignment arc $+1$, while the $p$ occupied
penalty arcs contribute at least $-p$:
\[
 q - p \le \sum_{v\in L} (Bh)_v = |L| - \sum_{v\in L} \Delta_v \le |L| + \|\Delta\|_1 .
\]
Combining the two bounds gives $p + q \le |L| + 2p + \|\Delta\|_1 \le |L| + 3\|\Delta\|_1 \le N + 3\|\Delta\|_1 = O(N + D)$.

During Step~3 of Algorithm~\ref{alg:roundflow}, every nontemporary arc
frozen at $1$ remains occupied in the final flow $\bar h$, so the
stored occupied list never exceeds $|L| + 3\|\sigma - B\bar h\|_1$, the
fractional forest uses at most $N$ records, and temporary arcs use at
most $N$ records. Thus the entire rounding step uses two passes and
$O(N + D)$ records. (Appendix~\ref{app:sparse-handoff} verifies the
bit precision handoff from Theorem~\ref{thm:flow}.)
\end{proof}

\section{Finite Precision Implementation and Bit Complexity}
\label{app:precision}

\S\S~\ref{sec:random}--\ref{sec:det} and
Appendices~\ref{sec:linear}--\ref{app:rounding} presented all numerical
algorithms in exact real arithmetic so that the core ideas remain
transparent. This appendix collects the complete finite precision
implementations showing that every stored number, intermediate product,
and streaming accumulator uses only $O(\log(n+m))$ (or polylogarithmic)
bits, establishing the exact $\softO(n)$ space bounds of
Theorems~\ref{thm:fast} and~\ref{thm:det}.
After the shared routines in Appendix~\ref{app:prec-linalg}, we give the
implementations for the dense and sparse branches in
Appendices~\ref{app:dense-model}--\ref{app:sparse-handoff}, followed by
deterministic matching in Appendix~\ref{app:det-precision}.

\begin{definition}[Binary grids and numerical accuracy]
A \emph{binary (dyadic) grid} of spacing $2^{-b}$ consists of all
rationals of the form $j/2^b$ with $j \in \mathbb{Z}$. Rounding a
non-negative number down to this grid changes it by less than $2^{-b}$.
Any number of magnitude polynomial in $n + m$ on a grid of
inverse-polynomial spacing fits in $O(\log(n + m))$ bits.
\end{definition}

\subsection{Shared routines in bounded precision}
\label{app:prec-linalg}

We supply the bit complexity details for Lemma~\ref{lem:det-sparsify}
and Lemma~\ref{lem:grounded} in Appendix~\ref{sec:linear}, assuming all
input conductances $g_e$, diagonal entries $D_{vv}$, and coordinates of
$b$ are dyadic rationals whose numerators and denominators are
polynomially bounded in $n + m$.

\subsubsection{Bit bounds for merges in Lemma~\ref{lem:det-sparsify}}
Let $L = \lceil \log_2(2 + m) \rceil$ and $\gamma = \epsilon/(4L)$.
From the promised denominator bound, choose a power of two $2^b$
divisible by every input denominator, and set $w_0 = 2^{-b}$ (so every
positive input conductance is at least $w_0$). Let $\Delta$ be the
largest power of two satisfying $\Delta \le \gamma w_0 / 4$. Every
input weight is already an integer multiple of $\Delta$.

At each merge of two blocks at the same level, divide all conductances
in each resident connected component by $\Delta$ to obtain an
input with integer weights to Theorem~\ref{thm:dmvz}, apply
Theorem~\ref{thm:dmvz} with relative error $\gamma/4$, and restore the
original units. The construction of~\cite[Figure~1 and \S~5.3]{DMVZ}
assigns each retained edge of weight $w$ a new weight $w' = w/p$ for
some sampling probability $0 < p \le 1$. We store the rounded weight
$\Delta \lceil w' / \Delta \rceil$. By induction $w' \ge w \ge w_0$, so
rounding up adds at most $\Delta \le \gamma w_0 / 4 \le (\gamma/4) w'$,
multiplying each retained weight by at most $1 + \gamma/4$. Since every
edge contributes a positive semidefinite matrix, the rounded summary
approximates the union within factors $1 - \gamma/4$ and
$(1 + \gamma/4)^2$, both inside $[1 - \gamma, 1 + \gamma]$. Moreover,
all retained pairs are input pairs, so bipartiteness is preserved.

At every level, the trace bound ensures that the total stored
conductance is at most $(1 + \gamma)^L$ times the input conductance of
the block, keeping all integer weights supplied to Theorem~\ref{thm:dmvz}
polynomial in $n + m$. On such inputs, the sampling probabilities $p$
use $O(\log(n + m))$ bits~\cite[\S~5.3]{DMVZ}, so each rounded
weight is computed and stored in $O(\log(n + m))$ bits. Together
with the $O(n L^2 \log(2n)/\epsilon^2)$ edge count across all $L$
levels, the preconditioner fits in $\softO(n)$ space.

\subsubsection{Local correction precision in Lemma~\ref{lem:grounded}}
In Algorithm~\ref{alg:linear}, Step~1 sums the conductances in the same
pass as the sparsifier and sets $\Lambda = 2\sum_e g_e + \max_v D_{vv}$
(so $\|L\|_2 \le \Lambda$, since each edge $ij$ contributes a matrix of rank one and norm $2 g_e$). In Step~3, instead of solving $Pu = s$
exactly, we compute in memory a dyadic vector $u$ with
$\|u - P^{-1}s\|_2 \le \epsilon/(4\Lambda)$.

To compute $u$, choose known dyadic spectral bounds
$0 < \alpha I \preceq P \preceq \beta I$ with $\beta$ a power of two
(using $\min_v D_{vv}$ for $\alpha$ and $\operatorname{tr} P$ for
$\beta$). Starting from $z = 0$, iterate the Richardson update
$z \gets z + (s - Pz)/\beta$, rounding each coordinate to a common
dyadic mesh of spacing $\Delta$. The exact map contracts Euclidean
error by $1 - \alpha/\beta$ per step, while coordinate rounding adds at
most $\sqrt{n}\,\Delta$ per step and therefore at most
$\beta\sqrt{n}\,\Delta/\alpha$ in total across all steps. Choose
$\Delta$ (a power of two) so that $\beta\sqrt{n}\,\Delta/\alpha \le \epsilon/(8\Lambda)$,
and run enough local iterations to drive
$(1 - \alpha/\beta)^j \|s\|_2 / \alpha \le \epsilon/(8\Lambda)$.
This guarantees $\|u - P^{-1}s\|_2 \le \epsilon/(4\Lambda)$ using the
same grid spacing $\Delta$ on every outer iteration.

In the outer contraction of Lemma~\ref{lem:grounded}, including this
local solve error yields
\[
 \|e_{\rm next}\|_L
 \le \tfrac{1}{9}\|e\|_L + \|L^{1/2}(u - P^{-1}s)\|_2
 \le \tfrac{1}{9}\|e\|_L + \sqrt{\Lambda}\cdot\frac{\epsilon}{4\Lambda}
 = \tfrac{1}{9}\|e\|_L + \frac{\epsilon}{4\sqrt{\Lambda}} .
\]
After $j$ outer iterations, the initial error contributes at most
$9^{-j}\|v^\star\|_L$ and the accumulated additive error is at most
$\frac{1}{1-1/9}\cdot\frac{\epsilon}{4\sqrt{\Lambda}} = \frac{9\epsilon}{32\sqrt{\Lambda}}$.
Since $\|b - Lv\|_2 \le \sqrt{\Lambda}\|e\|_L$, the stopping test
$\|s\|_2 \le \epsilon$ succeeds after
$O(\log(n + m)) = \softO(1)$
passes. All outer and inner iterates stay polynomially bounded on a
common dyadic grid, so every residual scan accumulates $s = b - Lv$
exactly in $O(\log(n + m))$ bits per coordinate, and the entire
solver uses $\softO(n)$ space.

\subsubsection{Forest compression with a common denominator}
\label{app:forest-precision}

When supplying fractions to Theorem~\ref{thm:forest}
(\cite[Proposition~4.2]{AJJST}), we represent every
entry as $k_e / Q$ for a common power of two $Q$ and run forest
compression directly on the integer numerators $k_e \in [0, Q]$.
Because cycle updates push by the minimum numerator along decreasing
edges while preserving vertex sums $\le Q$, every numerator stays an
integer in $[0, Q]$. With $b$-bit integer rewards, path reward sums and
tree DP values use $O(b + \log n)$ bits, so the entire compression and
recovery fit in $O(n(\log n + \log Q + b))$ space.

\subsection{Dense cost scaling: scalar evaluation, quadratic minimization, and recovery}
\label{app:dense-model}

We now give the finite precision implementation of Algorithm~\ref{alg:center}
(Lemma~\ref{lem:center-dense}) and Algorithm~\ref{alg:roundmatch}
(Lemma~\ref{lem:dense-partial}) in $\softO(n)$ space.

\paragraph{Accounting for additive model tolerance $\epsilon$ in Lemma~\ref{lem:dense-iterations}.}
In finite precision, Algorithm~\ref{alg:center} computes an approximate
gradient $\widetilde g$ with $\|\widetilde g - g\|_\infty \le \eta_c/8$
(accepting if $\|\widetilde g\|_\infty \le \eta_c/2$, which guarantees
$\|g\|_\infty < \eta_c$) and an approximate sparse Hessian $\widetilde H$
such that, throughout $\mathcal{D}(\widehat x)$,
\begin{equation}\label{eq:dense-model-prec}
 q_\ell(d) - \epsilon \le F(\widehat x + d) - F(\widehat x) \le q_h(d) + \epsilon,
\end{equation}
where $q_j(d) = \widetilde g^\top d + j\,d^\top\widetilde H d$
($\ell = 1/8, h = 2$). It then finds $w \in \mathcal{D}(\widehat x)$
with $q_h(w) \le \min_{d\in\mathcal{D}(\widehat x)} q_h(d) + \epsilon$.
Set $A = m' + 2n$, $L = 100A/\tau$, $\beta = r/(16U)$, and
\begin{equation}\label{eq:dense-accuracy}
 G_{\rm stop} = \frac{\eta_c^2}{64L},
 \qquad
 \epsilon = \frac{\beta G_{\rm stop}}{16} .
\end{equation}
Let us check the two adjustments to Lemma~\ref{lem:dense-iterations}:
(i) Repeating the comparison step $t d_0$ ($t = 1/16$) with
\eqref{eq:dense-model-prec} gives $q_\ell(d_0) \le -\lambda G + \epsilon$,
$q_h(t d_0) = t q_\ell(d_0) \le -\beta G + t\epsilon$,
$q_h(w) \le -\beta G + (1 + t)\epsilon$, and thus
$G_{\rm next} \le (1 - \beta)G + (2 + t)\epsilon \le (1 - \beta)G + 3\epsilon$.
(ii) If any $|g_v| \ge \eta_c/4$, moving coordinate $v$ downhill by
$\eta_c/(4L) \le r$ reduces $F$ by at least $\eta_c^2/(32L) > G_{\rm stop}$.
Thus whenever $G \le G_{\rm stop}$, every true gradient coordinate has
$|g_v| < \eta_c/4$, so $\|\widetilde g\|_\infty \le \eta_c/4 + \eta_c/8 < \eta_c/2$
and the test accepts. Conversely, on every failed test $G > G_{\rm stop}$,
so $3\epsilon = \frac{3}{16}\beta G_{\rm stop} < \frac{1}{2}\beta G$,
giving $G_{\rm next} \le (1 - \beta/2)G$. Hence the exact same
$O((U/\tau)\log n) = \softO(K)$ iteration bound holds.

\begin{lemma}[Finite precision gradient and quadratic step]\label{lem:dense-model-solve}
With $\epsilon$ as in~\eqref{eq:dense-accuracy}, at each test of
Algorithm~\ref{alg:center} we can compute $\widetilde g$ with
$\|\widetilde g - g\|_\infty \le \eta_c/8$, and if the test fails,
construct a sparse $\widetilde H$ satisfying~\eqref{eq:dense-model-prec}
and a grid displacement $w \in \mathcal{D}(\widehat x)$ with
$q_h(w) \le \min_{d\in\mathcal{D}(\widehat x)} q_h(d) + \epsilon$, in a
constant number of deterministic passes and $\softO(n)$ space.
\end{lemma}

\begin{proof}
\emph{Scalar evaluation of $f(s)$ and $\phi_\tau''(s)$.}
Choose the largest power of two $\xi \le 1$ satisfying
$A\xi \le \eta_c/8$ and $16 A\xi(r + r^2) \le \epsilon$. For any slack
$s \ge 3\tau/8$, set $z = s/\tau \ge 3/8$ and pick the least integer
$b' \ge 0$ with $2^{-b'} \le \tau\xi / 1000$. If $z \ge b' + 2$,
approximate $e^{-z}$ by $0$ (error $< 2^{-b'}$). Otherwise evaluate the
degree-$(k-1)$ Taylor polynomial of $e^z$ with $k = 16(b' + 3)$: its
tail is at most $2(ez/k)^k < 2^{-b'}$, and because the polynomial is at
least $1$, its reciprocal approximates $e^{-z}$ to error $< 2^{-b'}$.
Clip the approximation $u$ to $[0, 3/4]$ (which contains $e^{-3/8}$).
On $[0, 3/4]$, the functions $u/(1-u)$ and $u/(\tau(1-u)^2)$ have
derivatives bounded by $200/\tau$, so evaluating them at $u$ and
rounding to multiples of $\xi/2$ approximates $f(s)$ and $\phi_\tau''(s)$
to absolute error at most $\xi$, using $k = O(\log n)$ and
polylogarithmically many temporary bits. Summing at most $A$ rounded
contributions to $1$ in one scan gives $\|\widetilde g - g\|_\infty \le A\xi \le \eta_c/8$.

\emph{Sparse quadratic bounds.}
Let $\bar H$ have the rounded scalar curvatures. Applying the
finite precision sparsifier of Appendix~\ref{app:prec-linalg} with
relative error $1/10$ to the edge Laplacian after the sign flip (omitting zero
coefficients) and restoring the vertex diagonal yields
$0.9\bar H \preceq \widetilde H \preceq 1.1\bar H$. Since each slack
changes by at most $2r$ on $\mathcal{D}(\widehat x)$, coefficient
rounding changes the linear form by at most $E_1 = 2A\xi r$ and the
quadratic form by at most $E_2 = 4A\xi r^2$. Putting
$a_\pm = e^{\pm 3/4}/2$, since $1.1\ell \le a_-$ and $a_+ \le 0.9h$,
\[
 \ell\,d^\top\widetilde H d \le a_- d^\top H d + 1.1\ell E_2,
 \qquad
 a_+ d^\top H d \le h\,d^\top\widetilde H d + a_+ E_2 .
\]
By choice of $\xi$, $E_1 + \max\{1.1\ell, a_+\}E_2 \le \epsilon$,
proving~\eqref{eq:dense-model-prec}.

\emph{Minimizing $q_h$ on a binary grid.}
At the start of the test $s \ge a$, so $f(s) \le 2$ and each rounded
curvature is at most $7/\tau$, giving $\operatorname{tr}\bar H \le 14A/\tau$.
Let $L_0$ be the least power of two at least $64A/\tau$, so
$2h\|\widetilde H\|_2 \le L_0$. Fix the coordinate grid spacing as the
largest power of two $\Delta \le \min\{1, a, r, \epsilon/(8nL_0r)\}$.
Because $U, a, r, z_{uv}$ all lie on this grid, the initial point,
endpoints of the trial box, and slack repairs all remain on the grid.

Start at $x_0 = 0$. At each local iterate $x$, compute
$v = x - \nabla q_h(x)/L_0$, round each coordinate down to the
$\Delta$-grid to get $\bar v$, and clip $\bar v$ to $\mathcal{D}(\widehat x)$
to get $y$. For any feasible $z \in \mathcal{D}(\widehat x)$,
projection onto the box gives $(y - \bar v)^\top(y - z) \le 0$. Since
$|\bar v_i - v_i| \le \Delta$ and $|y_i - z_i| \le 2r$,
\[
 \nabla q_h(x)^\top(y - z)
 = L_0(x - v)^\top(y - z)
 \le L_0(x - y)^\top(y - z) + 4nL_0 r\Delta .
\]
Combining with $q_h(y) - q_h(z) \le \nabla q_h(x)^\top(y - z) + \frac{L_0}{2}\|x - y\|_2^2$
and $2(x - y)^\top(y - z) + \|x - y\|_2^2 = \|x - z\|_2^2 - \|y - z\|_2^2$
yields
\[
 2\bigl(q_h(y) - q_h(z)\bigr)
 \le L_0\bigl(\|x - z\|_2^2 - \|y - z\|_2^2\bigr) + 8nL_0 r\Delta .
\]
Letting $z$ minimize $q_h$ over $\mathcal{D}(\widehat x)$ and running
$J = \max\{1, \lceil 2L_0 n r^2/\epsilon \rceil\}$ local steps,
telescoping shows that the best iterate $w \in \{x_1, \ldots, x_J\}$
satisfies
\[
 q_h(w) - q_h(z)
 \le \frac{L_0\|x_0 - z\|_2^2}{2J} + 4nL_0 r\Delta
 \le \frac{\epsilon}{2} + \frac{\epsilon}{2} = \epsilon,
\]
since $\|x_0 - z\|_2^2 \le 2nr^2$. Because $L_0, J, 1/\epsilon, 1/\xi, 1/\Delta$
are all polynomial in $n$, all stored numbers use $O(\log n)$ bits
and the total space bound is $\softO(n)$.
\end{proof}

\paragraph{Finite precision forest compression for edges with low slack.}
\label{app:forest-dense}
In Algorithm~\ref{alg:roundmatch}, the stored coordinates $\widehat x_v$
are dyadic rationals and $z_e$ are integers, so membership in
$S = \{e \in E_+ : s_e < 1/4\}$ is tested exactly. Let $Q$ be the least
power of two at least $(2 + m' + n)^4$. For each $e \in S$, use the
scalar Taylor evaluation above to approximate
$u_e = f(s_e)/(1 + \eta_c)$ by $v_e$ with $|v_e - u_e| \le 1/(2Q)$,
and set $k_e = \lfloor Q \max\{0, v_e - 1/(2Q)\} \rfloor$ and
$\widetilde y_e = k_e / Q$ (with $\widetilde y_e = 0$ outside $S$).
Then $0 \le u_e - \widetilde y_e \le 2/Q$, so vertex sums stay feasible
and the total fraction lost relative to $\sum_{e\in E_+} y_e$ is at
most $n^{-3} + n\eta_c + 2m'/Q < 1$ (for $n \ge 2$, $\eta_c = n^{-8}$).
Passing integer numerators $k_e$ with unit rewards to forest
compression as in Appendix~\ref{app:forest-precision} preserves $|M| \ge n - 5n/K - 1 \ge n - 10n/K$ in one scan
and $\softO(n)$ space.

\subsection{Sparse flow IPM in bounded precision}
\label{app:flow-precision}

We now give the bounded precision implementation of Algorithm~\ref{alg:flow}
(Appendix~\ref{app:flow}), establishing the $\softO(N + M^{1/2+3\eta})$
space bound in Theorem~\ref{thm:flow}.

\paragraph{Dyadic parameters.}
Round $\ell$ up to a power of two, and choose powers of two $s, u$ with
$s \le M^\eta < 2s$ and $\sqrt{M} \le u < 2\sqrt{M}$ (for $\eta = 1/42$,
find $s$ by testing $s^{42} \le M < (2s)^{42}$). Set
\[
 H = u/s^3, \qquad R = H^4, \qquad Q = \ell^4 u / s, \qquad \delta = 1/(1024 Q),
\]
and run $s^2$ accepted steps per full phase. These match
\eqref{eq:cmsv-params} up to constant factors, and $H \ge 1$,
$H^2 \ge \sqrt{M}$ hold for all $M \ge 2$ and $0 \le \eta \le 1/14$.
Let $P$ be the least power of two strictly greater than
$2^{20} + M + C + \ell^{16}$. Set the coordinate grid spacing to
$\zeta = P^{-4000}$ and the centering residual threshold to
$\varepsilon = P^{-1000}$.

In Algorithm~\ref{alg:flow}--\ref{alg:progress}, each stored state
consists of dyadic potentials $\pi$, a dyadic parameter $\mu$, and
dyadic weights $(a_e, b_e)$ on the $\zeta$-grid (stored in a dictionary
for changed arcs). On an acceptance, $\mu'$ is $(1 - \delta)\mu$
rounded to the nearest $\zeta$-grid value (with actual step size
$\delta' = 1 - \mu'/\mu$); each linear solve in Algorithms~\ref{alg:electric}
and~\ref{alg:progress} runs Algorithm~\ref{alg:linear} to residual
$\varepsilon^3$; centering stops when $\|s_c\|_2 \le \varepsilon$ and
stores $-\mu' q$ rounded to the $\zeta$-grid. On a rejection, each
weight increment is enclosed in an interval of width at most $\zeta$
and its upper endpoint is rounded up to the $\zeta$-grid.

A stored state determines two flows: let $h$ denote the \emph{exact}
roots of~\eqref{eq:cmsv-root} for the stored registers, and let
$\widetilde h$ denote the reproducible dyadic midpoints passed to
Algorithm~\ref{alg:roundflow}. Rather than tracking divergence between
a finite precision trajectory and a hypothetical exact trajectory, we
compare each executed update against a \emph{single exact update from
the same entering stored state}, and telescope the resulting tiny
errors at each step.

\paragraph{Eliminated energy and sensitivity.}
For a pair with flows $(h, 1 - h)$ and weights $(a, b)$, set
$w = a(1 - h)^2 + bh^2$. Completing the square gives
$r_0 u^2 + r_1(1 - u)^2 = k + (u - t)^2/g$, where
\[
 k = \frac{ab}{w}, \qquad g = \frac{h^2(1 - h)^2}{w}, \qquad t = \frac{b h^2}{w} .
\]
With $b_0 = B(h - t)$ and $L = B\diag(g)B^\top + D$, substituting
$L\phi = b_0$ expresses the full electrical energy purely in terms of
$(h, a, b, D)$:
\[
 \mathcal{E}(h, \nu, D) = \sum_{e} k_e + b_0^\top L^{-1} b_0 .
\]
For two sets of pair data at the same frozen $D \succeq I/R$, the
identity $L^{-1} - (L')^{-1} = L^{-1}(L' - L)(L')^{-1}$ yields
\[
 |\mathcal{E}' - \mathcal{E}|
 \le \sum_e |k'_e - k_e|
     + R(\|b_0\|_2 + \|b'_0\|_2)\|b'_0 - b_0\|_2
     + R^2 \|b'_0\|_2^2 \|L' - L\|_2 .
\]
Since $a, b \ge 1$ gives $w \ge h^2 + (1-h)^2 \ge 1/2$ on all of
$[0, 1]$, the derivatives of $k, g, t$ are polynomially bounded in
$\max_i \nu_i$, even as $h$ approaches $0$ or $1$. Implicitly
differentiating $a/h - b/(1-h) = s$ also gives
\[
 |\partial_a h| = \frac{1}{h J} \le 1,
 \qquad
 |\partial_b h| = \frac{1}{(1 - h)J} \le 1,
 \qquad
 |\partial_s h| = \frac{1}{J} \le 1,
 \qquad
 J = \frac{a}{h^2} + \frac{b}{(1 - h)^2} .
\]

\begin{lemma}[Accuracy of one update from a stored state]\label{lem:stored-update}
Consider any prefix of Algorithm~\ref{alg:flow} in which the total
barrier weight at the start of every update is at most $6M$, with $D$
frozen for each update. Then:
\begin{enumerate}[label=\arabic*.,leftmargin=1.5em,nosep]
\item On acceptance, let $h'$ be the exact corrected flow from the
entering registers at the rounded $\mu'$, and let $h^{\rm out}$ be the
exact roots of the returned registers. Then
$\|B(h^{\rm out} - h')\|_1 \le P^{-12}$ and
$|\mathcal{E}(h^{\rm out}) - \mathcal{E}(h')| \le P^{-12}$.
\item On rejection, fix the set $S$ selected by the actual threshold
tests. Each stored scalar weight increment exceeds the exact increment
(from the entering roots) by at most $2\zeta$, and the divergence and
energy at the returned registers differ from those after the exact
additions by at most $P^{-12}$ in $\ell_1$ and absolute value.
\item Every update terminates on the prescribed grids with all stored
potentials bounded in magnitude by $P^{10}$. These conclusions include
the last update even if its output weight first exceeds $6M$.
\end{enumerate}
\end{lemma}

\begin{proof}
\emph{Initial dual Newton decrement.}
For the dual centering objective $\Psi(q)$ of~\eqref{eq:cmsv-dual-center},
its gradient at $q$ is $B h(q) - d_{\rm pred} + D(q - q_0)$ and its
Hessian is $B J(h(q))^{-1} B^\top + D$, where $h(q) = \nabla F^*(B^\top q)$.
At $q_0$, unconstrained minimization of $F(v) - q_0^\top B v$ moves $v$
from $h^{\rm pred}$ to $h(q_0)$ by at most $2\theta$ in the
$J(h^{\rm pred})$ norm (by the same argument on a local ball as in
Lemma~\ref{lem:drift}), so by Lemma~\ref{lem:curv}(a),
$\|h(q_0) - h^{\rm pred}\|_{J(h(q_0))} \le 2\theta/(1 - 2\theta)$.
Setting $A = B J(h(q_0))^{-1/2}$, Schur complement gives
$A^\top(A A^\top + D)^{-1} A \preceq I$, so the starting dual Newton
decrement satisfies
\[
 \|B(h(q_0) - h^{\rm pred})\|_{(B J(h(q_0))^{-1} B^\top + D)^{-1}}
 \le \|h(q_0) - h^{\rm pred}\|_{J(h(q_0))}
 \le \frac{2\theta}{1 - 2\theta} .
\]
By Lemma~\ref{lem:curv}(b) and Corollary~\ref{cor:barrier-grad-rem},
approximate Newton steps on $\Psi$ contract this decrement by a
constant factor per step.

\emph{Polynomial ranges of all stored quantities.}
Before termination $\mu > M^{-12}/100$, so rounding $(1-\delta)\mu$ to
the $\zeta$-grid gives $\delta/2 \le \delta' \le 2\delta$. Hence the
prefix has at most $1 + 2\delta^{-1}\log(100 C M^{12}) = O(\ell Q) < P^5$
acceptances. We induct on these acceptances to bound $\|\pi\|_\infty \le P^{10}$
(rejections leave $\pi$ fixed). In one exact correction,
$-\mu' q_* - \pi = -\frac{\mu\delta'}{1-\delta'}\phi - \mu'(q_* - q_0)$,
where $\|\phi\|_\infty \le \sqrt{6MR}$ and
$\|q_* - q_0\|_\infty \le 2\theta\sqrt{R}$. Since $\mu, \mu' \le C$,
together with the centering error below each coordinate of $\pi$
changes by at most $P^4$ per acceptance, staying below $P^{10}$ across
all $< P^5$ acceptances.

Explicitly: $N \le 2M$, $1 \le R = H^4 < 16 M^2 \le P^3$,
$\|D\|_2 \le 6M \le P^2$, $\mu' \ge M^{-12}/400 \ge P^{-13}$, and even
after a crossing perturbation every weight is at most $P^3$. At an
accepted step $|q_{0,v}| \le P^{24}$, and along the local Newton
iterations (whose local step lengths sum to $< 1$, hence Euclidean
change $< \sqrt{R}$) we stay in $|q_v| \le P^{25}$. Using
$a/h \le |c/\mu' - (B^\top q)_e| + 2b$ when $h \le 1/2$ (and
symmetrically for $1-h$), every root satisfies $h, 1 - h \ge P^{-27}$.
Since $g, 1/J \le 1$ and $\|B\|_2^2 \le \operatorname{tr}(BB^\top) = 2M$,
both $L$ and $\nabla^2\Psi$ lie between $I/R$ and $P^3 I$. Moreover, if
$(h, a, b)$ changes by at most $e$ entrywise with weights in $[1, P^3]$,
then each derivative of $k, g, t$ is at most $P^{12}$, giving
$\|b'_0 - b_0\|_2, \|L' - L\|_2 \le P^{15} e$ and thus
$|\mathcal{E}' - \mathcal{E}| \le P^{30} e$.

\emph{Evaluation on each arc and grounded solves.}
Bisect the polynomial $(c + B^\top\pi)h(1-h) - \mu[a(1-h) - bh]$ on
$[0, 1]$ until interval evaluation of each expression needed for that arc
has width at most $\zeta$, then round to the $\zeta$-grid (error at
most $2\zeta$, keeping conductances non-negative). Using the first
interval meeting the width test and breaking ties downward makes every
scan reproduce identical coefficients in $O(\log P)$ bisections and
bits. Applying Lemma~\ref{lem:grounded} (with the local precision of
Appendix~\ref{app:prec-linalg}, $\alpha = P^{-3}/2$, $\beta = 4P^3$,
mesh $\zeta$, and $\Lambda \le 2P^3$) achieves Euclidean residual
$\varepsilon^3$ in $O(\log P)$ scans against the rounded coefficients.

\emph{1. Error on acceptance.}
Errors in the matrix and in the right hand side of~\eqref{eq:cmsv-kron} have norm at
most $P^3\zeta$; with inverse bound $R \le P^3$, the returned voltage
satisfies $\|\widehat\phi - \phi\|_2 \le P^4\varepsilon^3$. Computing
$\widehat q_0, \widehat d_{\rm pred}$ on the $\zeta$-grid gives
$\|\widehat d_{\rm pred} - d_{\rm pred}\|_2 + (\|D\|_2 + 1)\|\widehat q_0 - q_0\|_2 \le P^{10}\varepsilon^3$.

During local centering for targets $(\widehat d_{\rm pred}, \widehat q_0)$,
let $s_c, H_c$ be the true gradient and Hessian. Their rounded errors
have norms at most $P^4\zeta$. While the stopping test $\|s_c^{\rm comp}\|_2 \le \varepsilon$
fails, $\|s_c\|_2 > \varepsilon/2$, so the true decrement satisfies
$\lambda \ge \varepsilon/(2P^2)$. Solving the rounded Newton system to
residual $\varepsilon^3$ and rounding the update to the $\zeta$-grid
gives an actual step $v$ with
$\|H_c v + s_c\|_{H_c^{-1}} \le P^{42}(\zeta + \varepsilon^3) < \lambda/10$
and $u_1 := \|v\|_{H_c} \le 1.1\lambda$. By Lemma~\ref{lem:curv}(b) and
Corollary~\ref{cor:barrier-grad-rem}, the next decrement is at most
$(\lambda/10 + u_1^2/(1 - u_1))/(1 - u_1) \le \lambda/2$ whenever
$\lambda \le 1/20$. Even if the measured congestion test accepts a true
cubic norm up to $2Q$, the bound on $\theta$ with $\delta' \le 2\delta$
keeps the initial decrement at $\widehat q_0$ strictly below $1/20$, so
the total local step length is at most $1.1\sum_{j\ge 0} 2^{-j}/20 < 1$
and centering terminates in $O(\log P)$ steps with true residual at
most $2\varepsilon$.

Let $T(q) = B h(q) + Dq$; its derivative is $BJ^{-1}B^\top + D \succeq I/R$,
so $\|q - q_*\|_2 \le R\|T(q) - T(q_*)\|_2$. At the returned point
$\widehat q$, before rounding $-\mu'\widehat q$ we have
\[
 \|\widehat q - q_*\|_2
 \le R\bigl(2\varepsilon + \|\widehat d_{\rm pred} - d_{\rm pred}\|_2
            + \|D\|_2\|\widehat q_0 - q_0\|_2\bigr) .
\]
Including the final rounding error $\sqrt{N}\zeta/\mu'$ gives
$\|q^{\rm out} - q_*\|_2 \le P^5\varepsilon$. By $|\partial_s h| \le 1$,
each root changes by at most $2P^5\varepsilon$, so
$\|B(h^{\rm out} - h')\|_1 \le 4MP^5\varepsilon < P^{-12}$ and
$|\mathcal{E}(h^{\rm out}) - \mathcal{E}(h')| \le 2P^{35}\varepsilon < P^{-12}$.

\emph{2. Error on rejection.}
Since $f_i \ge P^{-27}$, $g_e \le 1$, and exact congestions are at most
$\sqrt{6M}$, the voltage error $P^4\varepsilon^3$ perturbs the computed
cubic sum $S_3$ by less than $P^{-12}$. Thus any rejection has true
cubic norm at least $0.9Q$, every actually selected leg satisfies
$f_i \ge 1/(2H)$ and $\rho_i \ge \ell^8 H/2$, and every unselected leg
with $\rho_i \ge 2\ell^8 H$ satisfies $f_i \le 2/H$ (matching the exact
thresholds already used in Lemma~\ref{lem:rounds}).

Rounding the upper endpoint of each width-$\zeta$ increment interval up
to the $\zeta$-grid adds an excess in $[0, 2\zeta]$ per leg (at most
$4\zeta$ per weight coordinate when both legs are selected). Since the
exact additions preserve $h$, the bounds $|\partial_a h|, |\partial_b h| \le 1$
give root error at most $8\zeta$, divergence error at most
$16M\zeta < P^{-12}$, and energy error at most $8P^{30}\zeta < P^{-12}$.
Upward rounding also preserves the $O(H)$ bound on the weight ratio on every
arc (since the selected leg's increment is at least $1$ and its
partner's is at least $1/O(H)$).

\emph{3. Termination.}
All bisections, solves, and centering loops terminate within the bounds
above, and the comparison with $q_*$ adds at most $\mu' P^5\varepsilon$
to the change in $\pi$, closing the induction on $\|\pi\|_\infty \le P^{10}$.
\end{proof}

\paragraph{Reproducible dyadic fractions for rounding.}
Because~\eqref{eq:cmsv-root} can have irrational roots even for rational
inputs, the rounding scan of Algorithm~\ref{alg:roundflow} evaluates a
deterministic dyadic midpoint on every pass.

\begin{lemma}[Reproducible fractions from a stored state]\label{lem:rational-step}
Fix a stored state with exact roots $h_e$. Bisect $[0, 1]$ on each arc
for $\log_2(1/\zeta)$ steps using the sign of
$r_e x(1 - x) - \mu[a_e(1 - x) - b_e x]$ (taking the right half on a
tie), and let $\widetilde h_e$ be the midpoint of the final interval.
Then:
\begin{enumerate}[label=\arabic*.,leftmargin=1.5em,nosep]
\item Every scan reproduces the exact same odd numerator over $2/\zeta$
using $O(\log P)$ bits per arc.
\item The changes to demand and complementary slackness errors satisfy
$\|B\widetilde h - Bh\|_1 \le 2M\zeta$ and
$|\Gamma(\widetilde h, \pi) - \Gamma(h, \pi)| \le M\zeta\max_e |r_e|$.
\end{enumerate}
\end{lemma}

\begin{proof}
Since $r_e x(1-x) - \mu[a_e(1-x) - b_e x]$ has the same sign as
$r_e - \mu(a_e/x - b_e/(1-x))$ on $(0, 1)$, it changes from negative to
positive at the unique root $h_e$. Thus the final closed interval
$[k\zeta, (k+1)\zeta]$ always contains $h_e$, its midpoint
$\widetilde h_e = (2k+1)/(2/\zeta)$ satisfies $|\widetilde h_e - h_e| \le \zeta/2$,
and all factors in the sign test have $O(\log P)$ bits. Part~2 follows
immediately because each arc affects two vertices and contributes an
affine function of slope $\pm r_e$ to $\Gamma$.
\end{proof}

\begin{proof}[Completion of Theorem~\ref{thm:flow} in bounded precision]
We apply Lemma~\ref{lem:stored-update} to prefixes whose entering total
weight $\mathcal{W} = \sum_i \nu_i$ is at most $6M$, and telescope the
energy $\mathcal{E}_D$ at the exact root only within each phase (where $D$ is
frozen). Let $\mathcal{W}_b, \mathcal{E}_{D,b}$ be the values at the start of the phase. For any prefix of a phase with $a \le s^2$ acceptances and sum
$U$ of ideal rejection energy gains $\Delta$ (evaluated from the actual
entering state and actual selected set), set $e_0 = P^{-12}$ and
$\alpha = 16/(\ell^{16} H)$. By induction within the phase we maintain
\begin{align}
 \mathcal{W} - \mathcal{W}_b &\le 2\alpha U,
 &\mathcal{E}_D - \mathcal{E}_{D,b} &\ge U/2 - c_0 a Q^2, \label{eq:stored-prefix}\\
 U &\le 4(\mathcal{W}_b + c_0 s^2 Q^2),
 &\mathcal{W} - \mathcal{W}_b &\le c_1 \ell^{-8} M/H, \label{eq:stored-phase}
\end{align}
where $c_0$ bounds the energy loss per accepted step divided by $Q^2$
(including $e_0$), and $c_1$ depends only on $c_0$ (since
$s^2 Q^2 \le 4\ell^8 M$ and $\mathcal{E}_D \le \mathcal{W}$ yields
$(1/2 - 2\alpha)U \le \mathcal{W}_b + c_0 s^2 Q^2$). At each rejection,
using $J_0 = \mathcal{W} - \mathcal{W}_b \le c_1 \ell^{-8} M/H$ from
the preceding prefix keeps the unselected cubic norm below $Q/2$ (for
large $\ell$), so the true cubic norm $\ge 0.9Q$ forces selected norm
$\ge 0.4Q$ and $\Delta \ge Q^2/16$. The ideal weight increase is at
most $2H\sum_{i\in S}\nu_i \le \alpha\Delta$, and rounding adds at most
$8M\zeta \le e_0 \le \min\{\alpha\Delta, \Delta/2\}$ to weight and
energy error, advancing~\eqref{eq:stored-prefix}--\eqref{eq:stored-phase}.

Summing~\eqref{eq:stored-phase} across all
$1 + \lfloor A/s^2 \rfloor = O(\ell^5 H)$ phases gives
$\mathcal{W} - \mathcal{W}_{\rm initial} = O(\ell^{-3} M)$, so starting
from $\mathcal{W}_{\rm initial} \le \frac{9}{2}M$ the total weight
never reaches $6M$. Thus Lemma~\ref{lem:stored-update} holds throughout,
giving $O(\ell^5 u/s) = \softO(M^{1/2-\eta})$ total rounds (hence
$\softO(M^{1/2-\eta})$ passes) and $O(\ell^{-3} M/H) = \softO(M^{1/2+3\eta})$
dictionary entries.

Writing $h^j$ for the exact roots after $j$ updates, on every acceptance
Lemma~\ref{lem:stored-update} gives
\begin{equation}\label{eq:actual-demand-update}
 B h^{j+1} - B h^j = -\delta_j D_j \phi - D_j(q_* - q_0) + e_j,
 \qquad \|e_j\|_1 \le P^{-12},
\end{equation}
and on every rejection $\|B h^{j+1} - B h^j\|_1 \le 16M\zeta \le P^{-12}$.
Summing~\eqref{eq:actual-demand-update} over all acceptances (where
$\sum_j \delta_j = O(\ell)$) and rejections, and applying
Lemma~\ref{lem:rational-step} to pass to $\widetilde h$, yields
\begin{equation}\label{eq:actual-midpoint-demand}
 \|B\widetilde h - d^0\|_1
 \le O\!\left(\ell M/\sqrt{R} + \ell Q\sqrt{M/R} + (\ell^5 u/s)P^{-12}\right) + 2M\zeta
 = O(\ell s^6 + \ell^5 s^5) = \softO(M^{6\eta}) .
\end{equation}
Finally, $\Gamma(\widetilde h, \pi) \le \mu\mathcal{W} + M\zeta(C + 2P^{10}) \le M^{-10}$,
and all stored values use $O(\log P) = O(\log(MC))$ bits, proving
Theorem~\ref{thm:flow} in $\softO(N + M^{1/2+3\eta})$ space.
\end{proof}

\subsection{Sparse flow rounding in bounded precision}
\label{app:sparse-handoff}

We verify the bit precision details of
Algorithm~\ref{alg:roundflow} (Lemma~\ref{lem:repair}) and its handoff
to Algorithm~\ref{alg:repair} (Corollary~\ref{cor:sparse}).

\paragraph{Exact integer test for the potential shift $\theta_j$.}
Each stored potential from Theorem~\ref{thm:flow} is a dyadic rational
$\pi_v = A_v / Q_0$ (with $Q_0 = 1/\zeta$). For candidate shift
$\theta_j = j/(2N)$ ($0 \le j \le N$), we have
$\pi_v + \theta_j = (8N A_v + 4 Q_0 j)/(8N Q_0)$, so
$\operatorname{dist}(\pi_v + \theta_j, \mathbb{Z}) \ge 1/(8N)$ holds if
and only if the non-negative remainder of $8N A_v + 4 Q_0 j$ modulo
$8N Q_0$ lies in $[Q_0,\, 8N Q_0 - Q_0]$. This uses exact integer
arithmetic on resident data in $O(\log P)$ bits.

\paragraph{Cycle cancellation with a common denominator and handoff.}
Lemma~\ref{lem:rational-step} supplies reproducible dyadic fractions
$\widetilde h_e$ with common denominator $D_g = 2/\zeta$. In
Algorithm~\ref{alg:roundflow}, keep $\widetilde h_e$ unchanged on every
arc with $\bar r_e = 0$ (no extra quantization is needed, since
$1/D_g = \zeta/2 \ll (M+N)^{-3}$). Every coordinate of
$D_g(\sigma - B h^0)$ is accumulated exactly as an integer in
$O(\log(M D_g)) = O(\log P)$ bits. Because every cycle push in
Lemma~\ref{lem:cycle-grid} moves by the distance to an integer bound,
all fractional arc values remain integer multiples of $1/D_g$
throughout the scan, fitting in $O(\log P)$ bits per forest record.

The proof of Lemma~\ref{lem:repair} then gives
$\|\sigma - B\bar h\|_1 \le \|\sigma - B\widetilde h\|_1 + 8N\Gamma(\widetilde h, \pi) = \softO(M^{6\eta})$
directly from~\eqref{eq:actual-midpoint-demand} and
$\Gamma(\widetilde h, \pi) \le M^{-10}$, proving the search budget
\eqref{eq:sparse-search-budget} for the actual rounded integer flow.
During Algorithm~\ref{alg:repair}, we reserve space for at most
$N + 6 T_s$ occupied arc labels and $N$ path labels, signaling failure
before exceeding this budget; the support bound of
Appendix~\ref{app:rounding} guarantees that every correct execution
fits inside this reservation.

\subsection{Deterministic matching: initialization, Newton steps, and recovery}
\label{app:det-precision}

We conclude with the finite precision implementation of \S~\ref{sec:det}
(Theorem~\ref{thm:det}).

\paragraph{Initializing the vertex barrier weights.}
Use $M_0 = W + 1$, $x_v^0 = M_0(d_v + 1)$, and $t_0 = 2/M_0$ as in
Algorithm~\ref{alg:det-central-path}. Let $B_0$ be the least power of
two at least $1024(n + m + 1) M_0$, and set the grid spacing
$h_0 = B_0^{-40}$. In one scan, accumulate the vertex weights by
rounding each ratio down to the $h_0$-grid:
\[
 \alpha_v = 2(d_v + 1) - \sum_{e\ni v} h_0\left\lfloor\frac{x_v^0}{h_0 s_e(x^0)}\right\rfloor .
\]
Since each exact ratio lies in $(0, 1)$, each rounded summand lies in
$[0, 1 - h_0]$, giving $d_v + 2 \le \alpha_v \le 2(d_v + 1)$ and
$0 \le \alpha_v - \alpha_v^* \le d_v h_0$ (where
$\alpha_v^* = 2(d_v+1) - \sum_{e\ni v} x_v^0/s_e(x^0)$ is the exact
centering weight). At $x^0$, the $v$th gradient coordinate is
$(\alpha_v^* - \alpha_v)/x_v^0$. Since
$H \succeq \diag(\alpha_v/(x_v^0)^2)$ and $\alpha_v \ge 1$, the initial
Newton decrement satisfies
\[
 \lambda_{t_0}(x^0)^2
 \le \sum_{v} \frac{(\alpha_v - \alpha_v^*)^2}{\alpha_v}
 \le h_0^2 \sum_v d_v^2
 \le (2m h_0)^2 < (1/100)^2 .
\]
Exact integer division computes each rounded summand in $O(\log B_0)$
bits, and $x^0$ lies on the $h_0$-grid. Since $\lambda_{t_0}(x^0) < 1/100 \le 1/20$,
the initialization invariant of Lemma~\ref{lem:det-follow} continues to hold verbatim. Every Newton step constructed
below also lies on the $h_0$-grid, preserving this representation.

\paragraph{Computing a Newton direction in one pass at finite precision.}
\begin{lemma}[Finite precision approximate Newton direction]\label{lem:det-newton-solver}
With the barrier and parameters of Algorithm~\ref{alg:det-central-path},
at any strictly feasible $h_0$-grid iterate $x$ and scheduled parameter
$t$ with $\lambda = \lambda_t(x) \le 1/10$, a deterministic algorithm
returns an $h_0$-grid direction $d$ satisfying
\[
 \|d + H^{-1} g\|_H \le \frac{\lambda}{32} + \frac{\eta_0}{1024},
 \qquad g = \nabla f_t(x),\quad H = \nabla^2 F(x),
\]
using one pass and $\softO(n)$ space.
\end{lemma}

\begin{proof}
\emph{Bounds at the input iterate.}
From~\eqref{eq:qv-sandwich} in Lemma~\ref{lem:cert},
$q_v \le t/(1-\lambda)$ bounds $\alpha_v/x_v$ and every incident
$1/s_e$, so $x_v, s_e \ge (1-\lambda)/t \ge 0.9/T > B_0^{-1}$. From
Lemma~\ref{lem:cert} and $w^\top y \le \OPT$,
$\ones^\top x \le (1+\lambda)(\OPT/(1-\lambda) + \nu/t) < B_0$. Since
$w_e \ge 0$, every $x_v$ and $s_e$ lies in $[B_0^{-1}, B_0]$. In
particular, $H \succeq B_0^{-2} I$ and $\|H\|_2^{1/2} \le B_0^3$.

\emph{Building the preconditioner in one scan.}
Round each $s_e^{-2}$ and $\alpha_v/x_v^2$ upward to the $h_0$-grid to
form $\bar H$. Each edge matrix $a_e a_e^\top$ has rank one and norm $2$,
so $\|\bar H - H\|_2 \le (2m + 1)h_0$. Using $H \succeq B_0^{-2} I$,
\[
 (1 - \omega) H \preceq \bar H \preceq (1 + \omega) H,
 \qquad \omega = (2m + 1) B_0^2 h_0 < 1/400 .
\]
Conjugating by the sign flip on the right $J$ turns $J\bar H J$ into a
Laplacian with positive polynomially bounded dyadic conductances plus
a diagonal. Applying the finite precision sparsifier of
Appendix~\ref{app:prec-linalg} with error $1/200$, adding the diagonal,
and conjugating back by $J$ produces $P$ satisfying
$(1 - 1/200)\bar H \preceq P \preceq (1 + 1/200)\bar H$, hence
$(1 - 1/100)H \preceq P \preceq (1 + 1/100)H$, with
$B_0^{-6} I \preceq P \preceq B_0^6 I$.

\emph{Solving the stored system on the $h_0$-grid.}
In the same scan, round each gradient summand to the $h_0$-grid to form
$\widetilde g$; the coordinate error at $v$ is at most $(d_v + 2)h_0$,
so $\|\widetilde g - g\|_2 \le B_0^2 h_0$. Run the local Richardson
iteration from Appendix~\ref{app:prec-linalg} on $P$ with right hand
side $-\widetilde g$, spectral bounds $\alpha = B_0^{-6}$,
$\beta = B_0^6$, and grid spacing $h_0$. The accumulated rounding error
is at most $(\beta/\alpha)\sqrt{n}\,h_0 \le B_0^{-27}$. The initial
error is at most $B_0^6 \|\widetilde g\|_2$ (where
$\|g\|_2 \le \|H\|_2^{1/2}\lambda \le B_0^3$), so after
$80 B_0^{12}\lceil \log_2 B_0 \rceil$ local steps, contraction by
$1 - B_0^{-12}$ reduces it below $B_0^{-27}$. Thus the returned
$h_0$-grid vector $d$ satisfies
$\|d + P^{-1}\widetilde g\|_2 \le 2 B_0^{-27}$. Passing to the $H$-norm
(factor $\|H\|_2^{1/2} \le B_0^3$) and adding the gradient rounding
error $\|P^{-1}(\widetilde g - g)\|_H \le B_0^3 \cdot B_0^6 \cdot B_0^2 h_0$
gives
\[
 \|d + P^{-1} g\|_H
 \le B_0^3\bigl(2 B_0^{-27} + B_0^8 h_0\bigr) < \frac{\eta_0}{1024} .
\]
Combining this with $\|(P^{-1} - H^{-1})g\|_H \le \lambda/99$ (as in
Lemma~\ref{lem:det-newton-exact}) proves
$\|d + H^{-1} g\|_H \le \lambda/32 + \eta_0/1024$ in one pass and
$\softO(n)$ space.
\end{proof}

\paragraph{Finite precision inputs to forest compression (deterministic recovery).}
\label{app:forest-det}
We use the integer implementation of forest compression from
Appendix~\ref{app:forest-precision} with the original edge weights.

For Corollary~\ref{cor:det-round}, let $Q$ be the least power of two at
least $16m(W + 1)$. For each arriving edge $e$, compute
$y_e = (1 - \eta_0)/(T s_e(x))$ and $k_e = \lfloor Q y_e \rfloor$.
Since $s_e(x)$ is a positive multiple of $h_0$, exact integer division
computes $k_e$ in $O(\log B_0)$ bits. Rounding downward preserves
feasibility and loses less than $1/Q$ per edge, so total weight loss is
at most $\sum_e w_e / Q \le mW/Q \le 1/16$. Combined with
\eqref{eq:det-fraction-weight}, the supplied weight is at least
$\OPT - 1/8 - 1/16 > \OPT - 1$, ensuring exact integral recovery in one
pass and $\softO(n)$ space.

\bibliographystyle{alpha}
\bibliography{main}
\end{document}